\documentclass[aps, prl, reprint, superscriptaddress, nofootinbib, longbibliography, amsmath, amssymb]{revtex4-2}
\usepackage{graphicx, xcolor, url}
\graphicspath{{figg_main/}}
\usepackage[nopatch=footnote]{microtype}
\newcommand{\panel}[1]{\textcolor[HTML]{162C38}{\textsf{\textbf{#1}}}}
\newcommand{\ket}[1]{\lvert#1\rangle}
\newcommand{\Ptwo}{\mathcal{P}_2}
\DeclareMathOperator{\Var}{Var}

\usepackage[colorlinks=true,breaklinks=true,allcolors=blue,bookmarks=true]{hyperref}
\hypersetup{pdfcreator={},pdfproducer={}}
\pdftrailerid{}
\usepackage{lipsum}
\usepackage{dsfont}

\begin{document}
\lefthyphenmin=2
\righthyphenmin=3
\setcounter{secnumdepth}{1}
\title{The Interaction Geometry of Many-Body Quantum Magic}
\author{Karun Gadge}
\email{k.gadge@rptu.de}
\affiliation{Physics Department and Research Center OPTIMAS, RPTU University Kaiserslautern-Landau, 67663 Kaiserslautern, Germany}
\author{Rishabh Jha}
\email{rishabh.jha@usc.edu}
\affiliation{Department of Physics and Astronomy, University of Southern California, Los Angeles, California 90089-0484, USA}

\begin{abstract}
Entanglement tracks how quantum correlations spread. Stabilizer states are uniquely fixed by the eigenvalues of a complete set of commuting Pauli products and admit efficient classical descriptions even when highly entangled. Magic measures departure from this family and is a resource for universal quantum computation. For any pure stabilizer state evolving under commuting many-body Ising-type interactions, the magic at all times is fixed by the identities among the interactions on basis configurations with nonzero initial amplitude and by the accumulated phases. This holds in any dimension, for disordered, long-range or time-dependent couplings and multispin terms. On the configurations occupied by the initial state, distinct interactions can act identically, and some can contribute only a global phase. At the same evolution time, one ladder Hamiltonian can generate extensive magic from transversely polarized spins and zero magic from Bell pairs on its rungs. Magic per spin can differ between chains and ladders with equal bulk densities of bonds and independent loops. In a chain of vertex-sharing squares with antiferromagnetic bonds, reversing one bond per square makes it impossible to minimize all four bond energies at once. This frustration changes the magic while the entanglement across a chosen cut stays the same. A weak transverse field detects triangle frustration that zero-field magic misses, and another initial state can turn the quadratic field response into a quartic one. Interaction geometry, filtered by the initial state, shapes how many-body systems leave the stabilizer world.
\end{abstract}

\maketitle
\raggedbottom

\section{Introduction}
\label{sec:introduction}

After a change of Hamiltonian, entanglement tracks how correlations build up across a partition. Quasiparticle theories and solvable circuits give controlled descriptions of this growth~\cite{CalabreseCardy2005, AlbaCalabrese2017, BertiniKosProsen2019}, and entanglement spectra resolve temporal structure beyond the entropy in both unitary and dissipative evolution~\cite{JhaManmanaKehrein2025, LiKehreinGopalakrishnan2025, ChowdharyChirameHaasJha2026}. Other quantities can behave quite differently. The entropy of particle-number fluctuations, for example, can grow much more slowly than the entanglement~\cite{NaikAgarwallaKulkarni2026}. In a Kitaev chain, a single local density measurement can give density and bond-energy fronts with different decay exponents~\cite{MusatHaasJha2026}.

Entanglement alone does not fix the computational resources of a state~\cite{LiuWinter2022, FrauEtAl2024, FuxEtAl2024, IannottiEtAl2025, SzombathyEtAl2025, WeiEtAl2026}. Clifford gates map Pauli products to Pauli products up to a sign under conjugation. The evolution of stabilizer states under these gates can be simulated efficiently on a classical computer, even when the states are highly entangled~\cite{Gottesman1998, AaronsonGottesman2004}. The departure from this family, known as magic or nonstabilizerness, is a resource for universal fault-tolerant quantum computation and limits classical simulation strategies~\cite{BravyiKitaev2005, Veitch2014, Howard2014, BravyiGosset2016, HowardCampbell2017, BravyiEtAl2019, Seddon2021}. Stabilizer R\'enyi entropies measure this departure through moments of Pauli expectation values~\cite{Leone2022, HaugPiroliMonotones2023, LeoneBittel2024}. They address a question that entanglement does not answer, namely how far an evolving state moves beyond the structure that Clifford gates preserve.

A matrix product state (MPS) expresses each amplitude through a product of local matrices, one per spin. For these states, stabilizer entropies can be computed by deterministic contraction, by Pauli sampling or directly in the Pauli basis, including for nonequilibrium evolution and for densities in the thermodynamic limit~\cite{HaugPiroli2023, LamiCollura2023, Tarabunga2024, Liu2026, TarabungaHaug2025, HallamSmithPapic2026}. State-vector sampling and quantum Monte Carlo provide further estimators~\cite{XiaoRyuSampling2026, LiuClark2025, DingWangYan2025}. On the analytical side, closed formulas are known for conventional hypergraph states, whose controlled-phase gates contribute signs~\cite{Chen2024, KagamiharaTsuchiya2026}, and quantum weight enumerators give tensor-network expressions for stabilizer entropies~\cite{Cao2024}. Related partition-function mappings connect classical spin models to stabilizer states, commuting circuits, Ising return amplitudes and stabilizer entropies of Rokhsar--Kivelson states~\cite{VanDenNestDurBriegel2007, FujiiMorimae2017, Heyl2015, TarabungaCastelnovo2024}.

The dynamics of magic has been studied after sudden Hamiltonian changes in integrable and nonintegrable systems and under thermalizing Hamiltonians~\cite{Rattacaso2023, RussomannoEtAl2025, HaugAolitaKim2025, TirritoTurkeshiSierant2025, YassenEtAl2026}, and in solvable, random and monitored circuits~\cite{MontanaLopezKos2024, TurkeshiTirritoSierant2025, NiroulaEtAl2024, PaviglianitiEtAl2025, ScoccoEtAl2026}. Critical and localized spin systems show how interactions, disorder and kinetic constraints enter~\cite{Oliviero2022, HoshinoOshikawaAshida2026, Falcao2025, LiEtAlStark2026}. More recent work considers magic that survives local changes of basis~\cite{QianWang2025, AdityaSierantTurkeshi2026} or shallow local circuits~\cite{KorbanyGullansPiroli2025}, as well as the spatial spread of a conserved magic resource~\cite{BejanClaeysYao2026}. In this work we ask how identities among the interaction operators of a Hamiltonian organize the phases that these operators accumulate in time, and how the initial state decides which interactions it can still tell apart.

Diagonal commuting interactions are the natural setting for this question, with exact results for entanglement and spin correlations~\cite{Dur2005, FossFeig2013}. They preserve probabilities in the computational basis, the product basis of Pauli $Z$ eigenstates, while changing relative phases. They can produce extensive magic even on a tree. Exact results for forests and the quadratic expansion about a stabilizer state provide baselines for this dynamics and for its response to perturbations~\cite{JhaGadge2026}. Once the interaction graph contains loops, the interactions obey identities, but their number alone does not determine the magic. How the identities overlap matters, and the initial state can make distinct physical interactions act identically or as constants.

We first derive an exact expression for product states with arbitrary local probabilities and phases. For any pure stabilizer initial state, a set of independent bits describes the computational-basis configurations with nonzero amplitude. On these configurations, some interactions act identically and others are constant. For commuting evolution, the identities among the remaining interactions and their accumulated signed angles fix the magic at all times. When the identities are organized locally they lead to small transfer matrices, and two geometries with the same numbers of bonds and identities can still have different bulk magic densities, the magic per spin of large systems. For spins initially along $+x$, the exact calculation takes at most linear time in the number of spins on next-nearest-neighbor chains, two-leg ladders and graphs whose loops share no bonds. A direct evaluation takes exponential time. With uniform couplings, the bulk magic per spin of the chain or ladder follows from one eigenvalue of a fixed-size matrix at generic times (Tables~\ref{tab:cost} and~\ref{tab:transfercost}). Bond signs can change the magic while the entanglement across a chosen cut stays the same. A weak transverse field detects frustration that the magic at zero field does not see, on a single triangle, in the next-nearest-neighbor chain and on periodic triangular, kagome and pyrochlore lattices\footnote{\label{footnote}In the \textit{triangular lattice}, triangles meet along their edges. In the \textit{kagome lattice}, triangles form a flat pattern and meet only at their corners. The \textit{pyrochlore lattice} is a three-dimensional pattern of triangular pyramids that meet at their corners. In all three lattices, spins sit at the corners and interact along the edges.}. The initial state can also change the leading field response from quadratic to quartic.

\begin{figure*}[t]
\centering
\includegraphics[width=\textwidth]{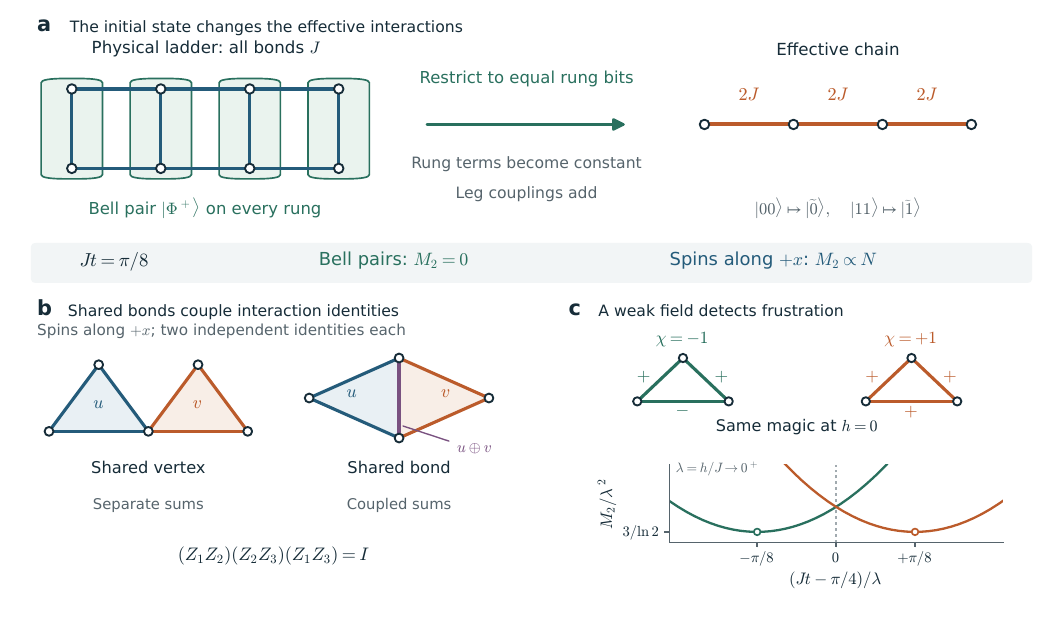}
\caption{\textbf{How preparation, shared bonds and weak fields shape magic.} \textbf{a}, In a ladder with equal positive couplings $J$, a Bell pair $\ket{\Phi^+}=(\ket{00}+\ket{11})/\sqrt2$ on each rung leaves two allowed rung states, $\ket{00}$ and $\ket{11}$. They act as the two states of one effective spin. The rung bonds give an overall phase, and the two leg couplings between neighboring rungs add to $2J$. At time $t$ with $Jt=\pi/8$, Bell pairs give zero magic. On the same ladder with spins initially along $+x$, the magic grows in proportion to the number of spins $N$. \textbf{b}, Neighboring triangles share a spin in the sawtooth chain (left) and a bond in the chain with nearest- and next-nearest-neighbor bonds (right). The three bond operators around a triangle multiply to the identity, as must the operators in each of the four selections in equation~\eqref{eq:kernel}. For spins initially along $+x$, give the two triangles four-bit labels $u$ and $v$. Bit $r$ of a label is $1$ if that triangle is used to build the $r$th selection, and $0$ otherwise. The sums separate on the left. On the right, the shared bond couples them through $u\oplus v$, the bitwise sum modulo two. \textbf{c}, For spins initially along $+x$, the two triangles have the same magic at zero field. Here $\chi$ is the product of the three bond signs and $J$ is their common coupling magnitude. A weak uniform transverse field $h$ along $+x$ shifts the local minimum near $Jt=\pi/4$ to a later time for the frustrated triangle ($\chi=+1$) and an earlier time for the unfrustrated one ($\chi=-1$). With $\lambda=h/J$ and scaled time $x=(Jt-\pi/4)/\lambda$, the second stabilizer R\'enyi entropy $M_2$ obeys $M_2/\lambda^2\to[3+12(x-\chi\pi/8)^2]/\ln 2$ as $\lambda\to0^+$ at fixed $x$ (Supplementary Eq.~(S99)).}
\label{fig:schematic}
\end{figure*}

\section{Initial state and interaction identities}
\label{sec:framework}
We describe each interaction by its support, the set of spins on which it acts. For $N$ qubits a support is a binary column $s_a$, and $Z^{s_a}$ is the product of the $Z_i$ for which the $i$th entry is one. With $m$ distinct supports and real couplings the model is
\begin{equation}
\label{eq:model}
\begin{aligned}
H(t)&=\sum_{a=1}^{m}J_a(t)Z^{s_a}, \\
\theta_a(t)&=\int_0^t J_a(u)\,du.
\end{aligned}
\end{equation}
Because all terms commute, the angles carry the full history of the couplings. We set $\hbar=1$. Longitudinal fields along $z$, bonds and multispin terms are all described by supports in the same way, and Methods Sec.~\ref{meth:models} relates the model to common physical Hamiltonians.

In the evolved state $\ket{\psi(t)}$, the expectation of a Pauli product $P$ is $\langle P\rangle=\langle\psi(t)|P|\psi(t)\rangle$. We quantify magic by the second stabilizer R\'enyi entropy~\cite{Leone2022}, built from the fourth moment of these expectations,
\begin{equation}
\label{eq:measure}
\begin{aligned}
M_2&=-\log_2\Ptwo, \\
\Ptwo&=2^{-N}\sum_{P\in\{I, X, Y, Z\}^{\otimes N}}\bigl|\langle P\rangle\bigr|^4.
\end{aligned}
\end{equation}
We call $\Ptwo$ the \textit{stabilizer purity}. A pure stabilizer state is a simultaneous eigenstate of $N$ independent commuting Pauli products. Independence means that no nonempty subset multiplies to $\pm I$. Such a state has $\Ptwo=1$ and $M_2=0$. Since Clifford gates map Pauli products to Pauli products up to a sign, they only permute the terms in equation~\eqref{eq:measure} and leave the fourth moment unchanged.

The initial state determines which interactions can be told apart on its occupied configurations, that is, on the computational-basis states with nonzero amplitude (Fig.~\ref{fig:schematic}a). Consider Bell pairs prepared on the rungs of a ladder with equal couplings $J$. Since the two bits on each rung are always equal, the rung terms are constant and each pair of leg terms acts as a single bond of strength $2J$. As far as magic is concerned, the ladder is then a chain, or a ring if both legs are closed. At $Jt=\pi/8$, each merged bond has angle $2Jt=\pi/4$ and acts as a Clifford gate, so this state has zero magic (Supplementary Section S2.G). On the same ladder with all spins initially along $+x$, the magic per spin approaches a positive constant as the ladder grows.

The support matrix $S=(s_1\ \cdots\ s_m)$ has one row per spin and one column per interaction. Its entry $s_{ia}$ is $1$ if interaction $a$ acts on spin $i$, and $0$ otherwise. A column $g$ selects interactions, with $g_a=1$ for a selected term and $g_a=0$ otherwise. The entry $(Sg)_i$ counts the selected $Z_i$ factors modulo two, giving $0$ for an even count and $1$ for an odd count. Since $Z_i^2=I$, the selected operators multiply to $I$ exactly when $Sg=0$. We call each such selection $g$ an \textit{interaction identity}.

For a triangle, take the bond columns in the order $Z_1Z_2$, $Z_2Z_3$ and $Z_1Z_3$. Selecting all three counts each spin twice and gives
\begin{equation*}
	Sg =
	\begin{pmatrix}
		1 & 0 & 1\\
		1 & 1 & 0\\
		0 & 1 & 1
	\end{pmatrix}
	\begin{pmatrix}1\\1\\1\end{pmatrix}
	=
	\begin{pmatrix}0\\0\\0\end{pmatrix}.
\end{equation*}
All selections with $Sg=0$ form the nullspace $\mathcal C=\ker S$. For spins initially along $+x$, the purity sum below uses these selections with weights that depend on the interaction angles $\theta_a$. Figure~\ref{fig:schematic}b shows how two identities can share a bond.

For any pure product state, the exact purity combines a preparation weight for each spin with a phase weight for each interaction. Spin $i$ starts in $\sqrt{\pi_i(0)}\ket0+e^{\mathrm{i}\phi_i}\sqrt{\pi_i(1)}\ket1$, where $\pi_i(0)+\pi_i(1)=1$ and $\phi_i$ is the relative phase.

For a Pauli expectation $A$, each factor in $|A|^4=AA^*AA^*$ has its own configuration sum. Up to a phase that drops out of $|A|^4$, the Pauli string first applies the flips and then the factors $I$ or $Z_i$. Let $p_i$ be $1$ if spin $i$ flips and $0$ otherwise. In factor $r=1,\ldots,4$, let $x_i^{(r)}$ be the bit at spin $i$ after the flip. At fixed flips, summing the two $Z$ choices gives $\tfrac12[1+(-1)^{x_i^{(1)}+\cdots+x_i^{(4)}}]$, including the $1/2$ per spin from $2^{-N}$ in $\Ptwo$. This factor is $1$ for an even bit sum and $0$ for an odd one. The fourth bit must therefore make the sum even, so $x_i^{(4)}=x_i^{(1)}\oplus x_i^{(2)}\oplus x_i^{(3)}$, where $\oplus$ adds bits modulo two. The free bits form $\sigma_i=(p_i,x_i^{(1)},x_i^{(2)},x_i^{(3)})$.

The support in $S$ tells us which spin labels to add for interaction $a$, giving $\eta_a=\bigoplus_{i:s_{ia}=1}\sigma_i$. Its first bit is the parity of the flips on that support. Let $z_r=\pm1$ be the eigenvalue of $Z^{s_a}$ on configuration $r$. An even number of flips on the support preserves this eigenvalue, so the two paired configurations acquire the same phase. An odd number reverses it, giving a total phase angle $2\theta_a(z_1-z_2+z_3-z_4)$, with the minus signs from conjugating factors $2$ and $4$. The parity rule above gives $z_1z_2z_3z_4=1$, so the four contributions cancel in pairs or add to $\pm8\theta_a$. The phase weight for label $\eta$ at angle $\theta$ is therefore
\begin{equation}
w_\theta(\eta)=
\begin{cases}
	e^{8\mathrm{i}\theta}, & \eta=1010,\\
	e^{-8\mathrm{i}\theta}, & \eta=1101,\\
	1, & \text{otherwise}.
\end{cases}
\end{equation}

The preparation weight $V_i$ pairs the amplitude magnitudes before and after the flip. The initial relative phase comes from $e^{-\mathrm{i}\phi_i Z_i/2}$, so it enters through $w_{\phi_i/2}$. Summing over the sixteen labels at each spin gives
\begin{equation}
	\label{eq:product}
	\begin{aligned}
		\Ptwo&=\sum_{\{\sigma_i\}}\prod_i V_i(\sigma_i)\prod_a w_{\theta_a}(\eta_a),\\
		V_i(\sigma_i)&=w_{\phi_i/2}(\sigma_i)
		\prod_{r=1}^{4}\sqrt{\pi_i(x_i^{(r)})\pi_i(x_i^{(r)}\oplus p_i)}.
	\end{aligned}
\end{equation}
See Methods Sec.~\ref{meth:weights} and Supplementary Fig.~S1a.

This sum simplifies when every spin points along $+x$, in the state $\ket+=(\ket0+\ket1)/\sqrt2$. Both probabilities are $1/2$ and $\phi_i=0$, so $w_0(\sigma_i)=1$ and each square root is $1/2$. The four factors give $V_i(\sigma_i)=(1/2)^4=1/16$ for every label. This uniform weight lets us sum out the spin labels by expanding the phase weights in signs~\cite{Forney2011}. Write $\mathbb F_2=\{0,1\}$ with arithmetic modulo two. For four-bit strings $k$ and $\eta$, the dot product $k\cdot\eta$ counts the positions where both have a $1$, using that arithmetic. The Fourier expansion is
\begin{equation}
\begin{aligned}
	w_\theta(\eta)&=\sum_{k\in\mathbb F_2^4}\widehat w_k(\theta)(-1)^{k\cdot\eta},\\
	\widehat w_k(\theta)&=\frac{1}{16}\sum_{\eta\in\mathbb F_2^4}
	w_\theta(\eta)(-1)^{k\cdot\eta}.
\end{aligned}
\end{equation}

Each interaction now carries a label $k_a$. Since $\eta_a$ adds the spin labels on its support, the sign at any spin depends on the sum of the $k_a$ on its interactions. If that sum is nonzero, the sixteen spin labels give eight plus and eight minus signs, which cancel. If the sum is zero, all sixteen signs are $+1$.

Reading this condition at bit position $r$ brings us back to the support matrix. Bit $r$ of each $k_a$ gives the entry $g_a^{(r)}$ of a selection column $g^{(r)}$, just like $g$ above. The signs survive only when $Sg^{(r)}=0$ for every $r=1,\ldots,4$, so each column is chosen from $\mathcal C=\{g:Sg=0\}$. The label $k_a=(g_a^{(1)},\ldots,g_a^{(4)})$ records whether interaction $a$ is included in each of the four selections. The exact purity is now a sum over interaction identities
\begin{equation}
	\label{eq:kernel}
	\Ptwo=\sum_{g^{(1)}, \ldots, g^{(4)}\in\mathcal C}
	\prod_{a=1}^{m}\widehat w_{k_a}(\theta_a).
\end{equation}
For the triangle above, each selection includes either all three bonds or none, so every bond gets the same four-bit label. In general, $\nu=m-\operatorname{rank}_{\mathbb F_2}S$ independent identities give $2^\nu$ choices per column and $16^\nu$ terms. The four choices may repeat. See Supplementary Section S2 and Fig.~S1b.

A pure stabilizer state has equal-magnitude amplitudes on configurations $x=x_0\oplus Ry$~\cite{Dehaene2003}. The free bits $y$ choose which independent columns of $R$ to add to one occupied configuration $x_0$.

A Clifford change of coordinates maps each configuration to its free bits $y$ with all other qubits fixed at $\ket0$. The interactions stay diagonal, so the diagonal Clifford that gives the preparation phases commutes with the evolution. Clifford invariance lets us remove the preparation phases. Every free-bit string $y$ then has the same amplitude, giving a product of $\ket+$ states.

Substituting $x=x_0\oplus Ry$ into the interaction eigenvalue $(-1)^{s_a\cdot x}$ gives
\begin{equation}
	\label{eq:restriction}
	Z^{s_a}\longmapsto(-1)^{s_a\cdot x_0}\widetilde Z^{R^Ts_a},
\end{equation}
where $\widetilde Z$ acts on the free bits. The column $R^Ts_a$ marks the free bits on which interaction $a$ acts. If it is zero, the interaction has the same eigenvalue for every $y$ and contributes only a global phase. Terms with the same nonzero column act by the same product of $\widetilde Z$ operators, so their angles add with the signs in equation~\eqref{eq:restriction}. The fixed $\ket0$ qubits contribute a factor of $1$ to the purity, so equation~\eqref{eq:kernel} applies directly to the resulting interactions on the free qubits. This is the \textit{stabilizer reduction} (Methods Sec.~\ref{meth:stabilizer}).

\begin{table*}[t]
\caption{\textbf{Exact results and their cost at one time.} In the first row, a common Clifford change of basis takes the interactions to signed products of $Z$ operators and transforms the initial state into the same basis (Methods Sec.~\ref{meth:models}). We then use equation~\eqref{eq:restriction} and combine equal supports, leaving one column of $S$ for each of the $m$ distinct nonzero supports. The number of independent identities is $\nu=m-\operatorname{rank}_{\mathbb F_2}S$. In the graph rows, $m$ counts bonds and $d$ is the largest number of neighbors. Finding the identities takes polynomial time in general and linear time in the second and third rows. Given the evolved state vector at the chosen time and field value, the direct calculation uses one fast binary Fourier transform per flip pattern to obtain all $4^N$ Pauli expectations on the original $N$ spins. The weak-field rows use distinct bonds between different spins. Their costs are for the listed time shift and leading coefficients, with the quartic coefficient obtained directly from $N$. The last two rows include two- and three-dimensional lattices, such as the triangular, kagome and pyrochlore lattices of Sec.~\ref{sec:fields} and the square and kagome lattices\footnote{See footnote~\ref{footnote}.} of Sec.~\ref{sec:initialstates}.}
\label{tab:cost}
\begin{ruledtabular}
\begin{tabular}{lp{0.34\textwidth}p{0.27\textwidth}l}
Initial state & Interactions & Exact result & Cost (direct: $O(N4^N)$)\\
\hline
Pure stabilizer & Commuting Pauli products & Kernel sum, \eqref{eq:kernel}, \eqref{eq:restriction} & $O(m16^\nu)$\\
$\ket{+}^{\otimes N}$ & \raggedright Forests, and graphs with at most one loop per bond, any dimension & \raggedright Products, \eqref{eq:independent}, and ring sums, Supplementary Section S3 & $O(m)$\\
$\ket{+}^{\otimes N}$ & \raggedright Next-nearest-neighbor chains and ladders, any angles & Transfer matrices, \eqref{eq:transfer}, \eqref{eq:m:openmatrices}--\eqref{eq:m:periodicproducts} & $O(N)$\\
$\ket{+}^{\otimes N}$ & \raggedright Equal-magnitude bonds on a graph with at least one bond, weak uniform transverse field near $Jt=\pi/4$ & \raggedright Time shift and quadratic coefficient, \eqref{eq:trianglelaw}, \eqref{eq:m:star} & $O(Nd\,2^d)$\\
$\ket0^{\otimes N}$ & \raggedright Equal positive bonds, four distinct neighbors per spin, weak uniform transverse field at $Jt=\pi/4$ & Quartic coefficient, \eqref{eq:quartic} & $O(1)$\\
\end{tabular}
\end{ruledtabular}
\end{table*}

\section{Overlapping identities and bulk magic}
\label{sec:bulk}

\begin{figure*}[t]
	\centering
	\begin{minipage}[t]{0.347\textwidth}\raggedright\panel{a}\\[-0.3ex]\includegraphics[width=\linewidth]{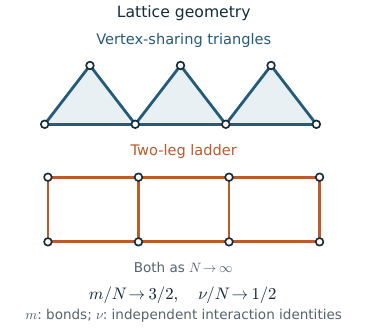}\end{minipage}\hspace{0.04\textwidth}\begin{minipage}[t]{0.347\textwidth}\raggedright\panel{b}\\[-0.3ex]\includegraphics[width=\linewidth]{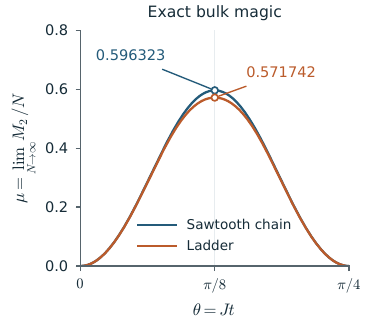}\end{minipage}\\[1.5ex]
	\begin{minipage}[t]{0.347\textwidth}\raggedright\panel{c}\\[-0.3ex]\includegraphics[width=\linewidth]{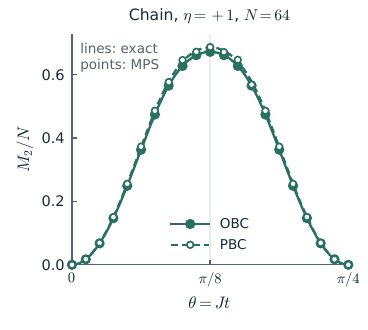}\end{minipage}\hspace{0.04\textwidth}\begin{minipage}[t]{0.347\textwidth}\raggedright\panel{d}\\[-0.3ex]\includegraphics[width=\linewidth]{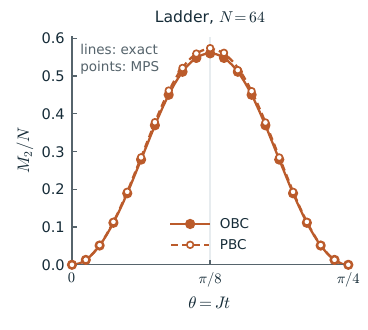}\end{minipage}
	\caption{\textbf{Equal bond and loop densities can give different magic per spin.} \textbf{a}, Neighboring triangles in the sawtooth chain share a spin, and neighboring squares in the two-leg ladder share a rung. Both geometries approach three bonds and one independent loop per two spins. \textbf{b}, Exact magic per spin in the infinite sawtooth chain and ladder at $\theta=Jt$, where $J$ is the common bond strength. The markers at $\theta=\pi/8$ show the values in equation~\eqref{eq:densities}. \textbf{c}, \textbf{d}, Magic per spin of the next-nearest-neighbor chain (\textbf{c}) and of the ladder (\textbf{d}) at $N=64$, with open (solid lines, full circles) and periodic (dashed lines, open circles) boundaries. The lines are the exact transfer-matrix results and the circles are independent MPS calculations (Methods Sec.~\ref{meth:validation}). Open-boundary values come from a deterministic replica contraction~\cite{Tarabunga2024} and periodic ones from perfect Pauli sampling~\cite{LamiCollura2023}. For both geometries, the sampled points agree closely with the exact transfer-matrix curves. Error bars show the sampling standard-error estimates described in Methods Sec.~\ref{meth:validation}. All panels use equal positive couplings and spins initially along $+x$.}
	\label{fig:bulk}
\end{figure*}

For spins initially along $+x$, independent supports force all four selections in equation~\eqref{eq:kernel} to be zero. The purity then factors as
\begin{equation}
\label{eq:independent}
\Ptwo=\prod_a q(\theta_a), \qquad
q(\theta)=1-\frac14\sin^2(4\theta).
\end{equation}
On a graph without loops, each bond contributes one factor $q(\theta_a)$~\cite{JhaGadge2026}. Since $q(\pi/8)=3/4$, the two bonds of a three-spin path give $\Ptwo=(3/4)^2=9/16$. Closing a path into a ring adds one identity. Each selection $g^{(r)}$ includes the whole ring or none of it, so every bond carries the same label $k$ and $\Ptwo=\sum_{k\in\mathbb F_2^4}\prod_a\widehat w_k(\theta_a)$. For the triangle at $\pi/8$, the zero label gives $(3/4)^3$. Four weights of $1/4$ and three of $-1/4$ give a net contribution of $(1/4)^3$, so $\Ptwo=7/16$ (Supplementary Section S3.A). Figure~\ref{fig:schematic}b shows how two such triangles can meet.

Give the two triangles four-bit labels $u,v\in\mathbb F_2^4$. Bit $r$ of each label is $1$ if its triangle is used in selection $g^{(r)}$ of equation~\eqref{eq:kernel}. A bond $a$ in just one triangle takes that triangle's label as $k_a$. When the triangles share only a spin, every bond has this form and the sums over $u$ and $v$ factorize. A shared bond takes $k_a=u\oplus v$. For example, $u=1000$ and $v=1100$ give $k_a=0100$. The shared bond is counted twice in the first selection and cancels there, so it appears only in the second. Its weight $\widehat w_{u\oplus v}(\theta_a)$ couples the two sums. The sums can factorize even when the spins are entangled.

Figure~\ref{fig:bulk}a compares the sawtooth chain and the two-leg ladder. Neighboring sawtooth triangles share a spin (Fig.~\ref{fig:schematic}b, left), and neighboring ladder squares share a rung. Each extra loop brings two spins, three bonds and one independent identity. The bond selection $g$ around the loop satisfies $Sg=0$, with three selected bonds for a triangle and four for a square.

At $Jt=\pi/8$, each sawtooth triangle multiplies the purity by the factor $7/16$ found above because the triangles share no bonds. For a long ladder, the purity factor per rung is $(3+3\sqrt2)/16$. It comes from the leading eigenvalue that contributes to the ladder matrix product below (Supplementary Section S3.F). With two spins per triangle or rung, taking the negative base-two logarithm of each factor and dividing by two gives the limiting magic per spin $\mu=\lim_{N\to\infty}M_2/N$. We write $\mu_{\triangle}$ for the sawtooth chain and $\mu_{\mathrm{lad}}$ for the ladder,
\begin{equation}
	\label{eq:densities}
	\begin{aligned}
		\mu_{\triangle}&=\frac12\log_2\frac{16}{7}\approx 0.596323, \\
		\mu_{\mathrm{lad}}&=\frac12\log_2\frac{16}{3+3\sqrt2}\approx 0.571742.
	\end{aligned}
\end{equation}

Loop length also matters. To separate its effect from that of shared rungs, replace each shared-rung weight $\widehat w_{u\oplus v}$ by $\widehat w_u\widehat w_v/q$ in the ladder sum. This makes the square labels independent and preserves the all-zero contribution $q^m$. At $Jt=\pi/8$, an isolated square has purity $q^4+7(1/4)^4=11/32$. An open ladder with $L$ rungs has $L-1$ squares and $L-2$ shared rungs, so the reference purity is $(11/32)^{L-1}/q^{L-2}$. With $q=3/4$, this gives a bulk factor of $11/24$ per rung. Each rung contains two spins, so the reference magic per spin is $\frac12\log_2(24/11)\approx 0.56277$. This is about $0.034$ bits per spin below the sawtooth value in equation~\eqref{eq:densities}. Restoring the shared-rung weights raises the ladder density by about $0.009$ bits per spin.

The two densities give lower bounds for circuits built from Clifford gates and the single-qubit gate $\mathrm T=\mathrm{diag}(1, e^{\mathrm{i}\pi/4})$. Clifford gates and a Pauli measurement can apply one $\mathrm T$ gate using one copy of the one-qubit state $\mathrm T\ket{+}$~\cite{BeverlandEtAl2020}. This state's stabilizer purity is $\Ptwo=3/4$, giving magic $\log_2(4/3)$. Consider a circuit of Clifford gates and $n_{\mathrm T}$ $\mathrm T$ gates acting on $\ket{+}^{\otimes N}$. The same state can be prepared from $n_{\mathrm T}$ copies of $\mathrm T\ket{+}$ using Clifford gates, Pauli measurements and Clifford corrections conditioned on the measurement outcomes. The copies start with total magic $n_{\mathrm T}\log_2(4/3)$ by additivity. Deterministic stabilizer operations between pure states can only preserve or lower $M_2$~\cite{LeoneBittel2024}, so the circuit needs $n_{\mathrm T}\ge M_2/\log_2(4/3)$.

At $Jt=\pi/8$, the lower bound per spin tends to $\mu/\log_2(4/3)$, about $1.437$ for the sawtooth chain and $1.378$ for the ladder. A controlled-NOT (CNOT) flips the target bit when the control bit is $1$. Applying the same CNOT before and after a $\mathrm T$ gate on the target implements one positive bond rotation at this time up to a global phase~\cite{AmyMosca2019}. The open sawtooth chain has $3(N-1)/2$ bonds, and the open ladder has $3N/2-2$. With one $\mathrm T$ gate per bond, both constructions approach $3/2$ gates per spin. These bounds leave open whether the optimal counts per spin differ.

The shared-bond rule also gives a way to calculate the magic of a long chain or ladder one loop at a time.

For the $X$-polarized state, we benchmark the Ising $J_1$--$J_2$ chain and the two-leg ladder. The chain repeats the bond-sharing triangles in Fig.~\ref{fig:schematic}b (right), with nearest-neighbor coupling $J_1=J>0$ and next-nearest-neighbor coupling $J_2=\eta J$, where $\eta=J_2/J_1=\pm1$. The ladder has $L$ rungs and $N=2L$ spins, with $Z_{r, \ell}$ acting on leg $\ell$ of rung $r$. We use $\mathrm{ch}$ for the chain, $\mathrm{lad}$ for the ladder and $\mathrm{O}$ for open boundaries. The physical Hamiltonian is $JH_Z$, with the following dimensionless terms for open ends
\begin{equation}
\label{eq:benchmarks}
\begin{aligned}
H_{Z, \eta}^{\mathrm O}&=\sum_{j=1}^{N-1}Z_jZ_{j+1}
+\eta\sum_{j=1}^{N-2}Z_jZ_{j+2}, \\
H_{Z, \mathrm{lad}}^{\mathrm O}&=\sum_{r=1}^{L}Z_{r, 1}Z_{r, 2}+\sum_{r=1}^{L-1}\sum_{\ell=1}^{2}Z_{r, \ell}Z_{r+1, \ell}.
\end{aligned}
\end{equation}
For the periodic chain both sums run up to $N$ with indices taken modulo $N$, and we take $N\ge5$ so that all bonds are distinct. For the periodic ladder the leg sum runs up to $L$ and rung $L+1$ is identified with rung $1$, with $L\ge3$ to avoid repeated bonds.

For the open chain ($N\ge2$) and the open ladder, take all bond couplings to be $+J$, set $\theta=Jt$ and move from left to right. Let $u$ and $v$ be the four-bit labels of the previous and current loops, as in the two-triangle example. Each bond with label $k$ contributes one weight $\widehat w_k(\theta)$.

A step on the chain counts the left nearest-neighbor bond with label $u\oplus v$ and the next-nearest-neighbor bond with label $v$. A step on the ladder counts the left rung with label $u\oplus v$ and both leg bonds with label $v$. The right bond or rung is counted in the next step (Supplementary Fig.~S2). The product of the weights in a step is the entry in row $u$ and column $v$ of the transfer matrix. Multiplying the matrices sums over the intermediate labels.

A missing loop at an open end has label $0000$. The starting row $e_0^T$ has a $1$ at that label and zeros elsewhere. The final column $f$ supplies the last nearest-neighbor bond or rung, using the loop label on its left. With $N-2$ triangle steps in the chain and $L-1$ square steps in the ladder, the weights and purities are
\begin{equation}
	\label{eq:transfer}
	\begin{aligned}
		T_{uv}^{\mathrm{ch}}&=\widehat w_{u\oplus v}(\theta)\widehat w_v(\theta), \\
		T_{uv}^{\mathrm{lad}}&=\widehat w_{u\oplus v}(\theta)\widehat w_v(\theta)^2, \\
		f_u&=\widehat w_u(\theta), \\
		\Ptwo^{\mathrm{ch}}&=e_0^T(T^{\mathrm{ch}})^{N-2}f, \\
		\Ptwo^{\mathrm{lad}}&=e_0^T(T^{\mathrm{lad}})^{L-1}f.
	\end{aligned}
\end{equation}

Methods Sec.~\ref{meth:transfers} and Supplementary Section S3 give the derivation and extend it to unequal angles and periodic boundaries. Each label has sixteen possible values, so the matrices stay the same size as the system grows. For uniform couplings and open ends, the matrix dimension reduces to five for the chain and three for the ladder. Periodic boundaries use a finite set of sixteen-dimensional matrices. Table~\ref{tab:transfercost} compares the costs, and matrix product state methods offer an independent calculation~\cite{HaugPiroli2023, LamiCollura2023, Tarabunga2024, Liu2026}.

Closing the next-nearest-neighbor chain adds three bonds, and closing the ladder adds two. Since a single Pauli rotation changes $M_2$ by at most one bit (Methods Sec.~\ref{meth:transfers}), the magic with open boundaries (OBC) and with periodic boundaries (PBC) differs by at most three bits for the chain and two bits for the ladder. Per spin, this difference vanishes as the system grows, so the boundary condition changes the finite-size curves but not the bulk density of either family. Figure~\ref{fig:bulk} shows the exact bulk and finite-size curves. Independent MPS calculations at $N=64$ reproduce the finite-size curves for both boundary conditions (Fig.~\ref{fig:bulk}c and d). The deterministic open-boundary values fall on the exact curves, and the sampled periodic values stay within two percent of them (Methods Sec.~\ref{meth:validation}). For equal couplings the magic is also exactly periodic in time, and the densities refer to a single period rather than to relaxation at late times.

\section{Frustration and entanglement}
\label{sec:frustration}

\begin{figure*}[t]
\centering
\includegraphics[width=\textwidth]{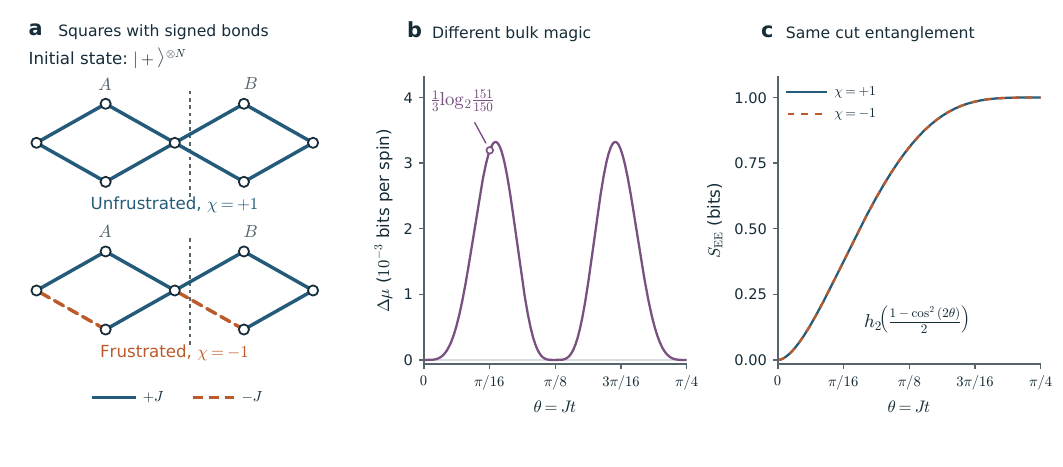}
\caption{\textbf{Different bulk magic at equal cut entanglement.} \textbf{a}, Both chains start with spins along $+x$. Solid blue bonds have coupling $+J$, and dashed orange bonds have coupling $-J$. The dashed cut divides the spins into $A$ and $B$ and puts the shared spin in $A$. \textbf{b}, Bulk magic per spin of the frustrated chain minus that of the unfrustrated chain [equation~\eqref{eq:frustrationdensity}]. The marker is at $\theta=Jt=\pi/16$. \textbf{c}, The two entropy curves across the cut coincide [equation~\eqref{eq:frustration}]. Both plots are analytical.}
\label{fig:signs}
\end{figure*}

The support of an interaction does not record its sign. For a signed bond we write $J_{ij}=J\epsilon_{ij}$ with $\epsilon_{ij}=\pm1$, so that positive bonds favor opposite $Z$ values and negative bonds favor equal ones. A local $X$ conjugation flips the signs of the bonds attached to that site and leaves the $X$-polarized initial state unchanged. Because magic is invariant under these Clifford operations, only sign combinations that they preserve can affect the magic. For a loop of $L$ bonds, write $\epsilon_e=\epsilon_{ij}$ for the sign of bond $e=\{i, j\}$. All bond energies can be minimized in the same spin configuration exactly when the sign product $\chi=\prod_e\epsilon_e$ satisfies $\chi=(-1)^L$.

A loop is \textit{frustrated} when $\chi=-1$ for even $L$ or $\chi=+1$ for odd $L$. Frustration can affect ground-state magic~\cite{Odavic2023, CatalanoEtAl2025}. For spins initially along $+x$, the single-ring sum in Section~\ref{sec:bulk} assigns the same label to all $L$ bonds. Take the angle on bond $e$ to be $\epsilon_e\theta$, with $\theta=Jt$. Use $q=q(\theta)$ from equation~\eqref{eq:independent}, $a=1-q$ and $b=\sin(8\theta)/8$. The sixteen weights on bond $e$ are one $q$, three $-a$, four $a$, and four each of $\pm\mathrm{i}\epsilon_e b$. Only the imaginary weights carry the signs, so their products around the ring acquire $\chi$. Multiplying the weights for each label and summing gives
\begin{equation}
	\label{eq:signed}
	\begin{aligned}
		\Ptwo&=q^L+[4+3(-1)^L]a^L+8\chi\cos(\pi L/2)b^L.
	\end{aligned}
\end{equation}
See Methods Sec.~\ref{meth:signs} and Supplementary Section S4.A.

For an odd number of bonds, the cosine vanishes and both sign products give the same magic. For even $L$, frustration means $\chi=-1$. When $b\ne0$, the sign term lowers the purity and raises the magic of a frustrated ring at $L=4, 8, \ldots$. It raises the purity and lowers the magic at $L=6, 10, \ldots$. The two sign choices agree whenever $b=0$.

Figure~\ref{fig:signs}a shows how neighboring squares meet at a single spin. The top chain is unfrustrated, with $\chi=+1$ on each square. Reversing one bond per square gives the frustrated chain with $\chi=-1$. The first square has four spins, and each additional square brings three, so $n_{\mathrm{sq}}$ squares have $N=3n_{\mathrm{sq}}+1$ spins.

Putting $L=4$ in equation~\eqref{eq:signed} gives the single-square purity $P_\chi=q^4+7a^4+8\chi b^4$. The squares share no bonds, so the label sums separate as in the sawtooth chain. The chain purity is $\Ptwo=P_\chi^{n_{\mathrm{sq}}}$, giving bulk magic per spin $\mu_\chi=-\frac13\log_2 P_\chi$. Write $\mu_{\mathrm{fr}}$ and $\mu_{\mathrm{unfr}}$ for these bulk values at $\chi=-1$ and $\chi=+1$, respectively. Their difference is
\begin{equation}
	\label{eq:frustrationdensity}
	\begin{aligned}
		\Delta\mu(\theta)&=\mu_{\mathrm{fr}}-\mu_{\mathrm{unfr}}\\
		&=\frac13\log_2\frac{q^4+7a^4+8b^4}{q^4+7a^4-8b^4}.
	\end{aligned}
\end{equation}
Figure~\ref{fig:signs}b plots the difference. At $\theta=\pi/16$, $q=7/8$ and $a=b=1/8$, giving $P_{+1}=151/256$ and $P_{-1}=150/256$. Thus $\Delta\mu(\pi/16)=\frac13\log_2(151/150)\approx 0.00319535$ bits per spin (Supplementary Section S4.A). The total magic difference is exactly $\Delta M_2=(N-1)\Delta\mu(\theta)$, so it grows linearly with $N$ at a fixed angle with $b\ne0$.

In Fig.~\ref{fig:signs}a, the cut puts the shared spin in $A$ and crosses its two bonds to distinct spins in $B$. All bond gates commute, so gates within either side can be applied last and leave the cut entanglement unchanged. The two $Z$ states of the shared spin produce opposite rotations on each of the two spins in $B$. Each spin contributes an overlap $\cos(2\theta)$ for either bond sign, and the two overlaps multiply to $\cos^2(2\theta)$. The shared spin starts with equal amplitudes, so the two eigenvalues of the reduced state of $A$ that enter the entropy are $(1\pm\cos^2(2\theta))/2$ (Methods Sec.~\ref{meth:signs} and Supplementary Section S4.B).

Write $h_2(p)=-p\log_2p-(1-p)\log_2(1-p)$ for the binary entropy. The von Neumann entanglement entropies $S_{\mathrm{EE}}$ across the cut, in bits, are
\begin{equation}
	\label{eq:frustration}
	\begin{aligned}
		S_{\mathrm{EE}}^{\mathrm{fr}}(\theta)&=S_{\mathrm{EE}}^{\mathrm{unfr}}(\theta)\\
		&=h_2\!\left(\frac{1-\cos^2(2\theta)}{2}\right)\le 1,\\
		\Delta S_{\mathrm{EE}}(\theta)&=S_{\mathrm{EE}}^{\mathrm{fr}}(\theta)-S_{\mathrm{EE}}^{\mathrm{unfr}}(\theta)=0.
	\end{aligned}
\end{equation}
Figure~\ref{fig:signs}c shows the coincident entropy curves. At $Jt=\pi/4$, both chains have zero magic and one bit of entanglement across this cut. The next section shows how a weak transverse field distinguishes the two sign products of a triangle.

\section{Weak fields detect frustration}
\label{sec:fields}
Take a finite graph with a set $E$ of distinct bonds between different spins. Every bond has magnitude $J>0$ and sign $\epsilon_{ij}=\pm1$. Specializing equation~\eqref{eq:model} to two-spin bonds gives $Z^{s_a}=Z_iZ_j$ on bond $\{i, j\}$. The zero-field Hamiltonian is $JH_Z$, with $H_Z=\sum_{\{i, j\}\in E}\epsilon_{ij}Z_iZ_j$. The chain and ladder examples are given in equation~\eqref{eq:benchmarks}. A constant field $h$ along $x$ gives $H=JH_Z+hV_X$, where $V_X=\sum_iX_i$. Write $\tau=Jt$ and $\lambda=h/J$.

At zero field and $\tau_0=\pi/4$, the evolution is a product of commuting bond gates. For each bond, write $P=Z_iZ_j$ and $U=e^{-\mathrm{i}\epsilon_{ij}\pi P/4}$. For a Pauli $Q$, $UQU^\dagger$ equals $Q$ if $Q$ commutes with $P$ and equals the signed Pauli $-\mathrm{i}\epsilon_{ij}PQ$ if it anticommutes. Each factor is therefore Clifford. Their product takes any initial stabilizer state $\ket{s}$ to a stabilizer state, giving $M_2(\tau_0, 0)=0$.

A weak field can shift the local minimum near $\tau_0$ and raise its value. We look at $\tau=\tau_0+\beta\lambda$ with fixed real $\beta$, so the field and the change in observation time both enter at first order in $\lambda$.

Write $U_0(u)=e^{-\mathrm{i}uH_Z}$ for the bond evolution to dimensionless time $u$. A first-order field action at time $u$ is preceded by $U_0(u)$ and followed by $U_0(\tau_0-u)$. Removing $U_0(\tau_0)$ leaves $U_0(u)^\dagger V_X U_0(u)$ for that action. Integrating over $u$ gives $K$. Applying the inverse of the fixed Clifford $U_0(\tau_0)$ to the shifted evolution leaves the first-order state change $-\mathrm{i}\lambda(K+\beta H_Z)\ket{s}$. The extra time $\beta\lambda$ contributes $\beta H_Z$ to the generator. The field acting during that interval contributes only at second order, since both the field and the interval are of order $\lambda$. This calculation uses the full $H_Z$ because the field can flip spins into configurations absent from the initial state.

After removing the fixed Clifford, the first-order change perpendicular to $\ket{s}$ is $-\mathrm{i}\lambda(A-\langle A\rangle_s)\ket{s}$, with $A=K+\beta H_Z$. At fixed $N$, squaring its norm gives the leading probability outside $\ket{s}$, $p=\lambda^2\Var_s A+O_N(\lambda^3)$. The subscript in $O_N$ allows the constant in the error bound to depend on $N$. The variance $\Var_s A=\langle A^2\rangle_s-\langle A\rangle_s^2$, with $\langle A\rangle_s=\langle s|A|s\rangle$, drops the phase change parallel to $\ket{s}$.

A Clifford maps $\ket{s}$ to $\ket0^{\otimes N}$. For a computational-basis state with a $1$ at site $i$, multiplying a diagonal Pauli string by $Z_i$ reverses its eigenvalue. The all-zero state gives $+1$ for every diagonal string. Each other basis state gives $-1$ for half the strings, so it contributes half its probability to the average. Those probabilities sum to $p$, giving an average probability of $p/2$ for a $-1$ outcome. A Pauli string with minus-sign probability $r$ contributes $(1-2r)^4=1-8r+O(r^2)$. The other Pauli fourth powers are of order $p^2$ or smaller. This gives $\Ptwo=1-4p+O_N(p^2)$ and hence
\begin{equation}
	\label{eq:field}
	\begin{aligned}
		K&=\int_0^{\tau_0}U_0(u)^\dagger V_X U_0(u)\,du, \\
		M_2(\tau_0+\beta\lambda,\lambda)&=\frac{4\lambda^2}{\ln 2}\Var_s(K+\beta H_Z)\\
		&\quad+O_N(\lambda^3).
	\end{aligned}
\end{equation}
Theorem~1 of Ref.~\cite{JhaGadge2026} states that a small rotation $e^{-\mathrm{i}\lambda A}$ of a pure stabilizer state $\ket{s}$ gives the quadratic magic coefficient $4\Var_s A/\ln 2$ for any Hermitian $A$. The shifted evolution has the same first-order state change with $A=K+\beta H_Z$ after undoing the zero-field Clifford. Methods Sec.~\ref{meth:fields} and Supplementary Section S5.A derive it for the field and time shift used here.

At fixed nonzero $\lambda$, the prefactor $4\lambda^2/\ln 2$ in equation~\eqref{eq:field} is positive and independent of $\beta$. To leading order, minimizing the magic therefore amounts to minimizing the variance $\Var_s K+2\beta\gamma+\beta^2v_H$. Here $v_H=\Var_s H_Z$ and $\gamma=\operatorname{Re}(\langle H_ZK\rangle_s-\langle H_Z\rangle_s\langle K\rangle_s)$. At zero field, the curvature of $M_2$ with respect to $\tau$ at $\tau_0$ is $8v_H/\ln 2$. For $v_H>0$ this gives a nearby minimum whose position is smooth in $\lambda$. The quadratic is minimized at $\beta_*=-\gamma/v_H$. The minimum occurs at $\tau_0+\beta_*\lambda+O_N(\lambda^2)$ and the quadratic term in its height is $4\lambda^2(\Var_s K-\gamma^2/v_H)/\ln 2$. If $v_H=0$, the initial state is an eigenstate of $H_Z$. Then $\gamma=0$ and the quadratic coefficient is the same for every $\beta$.

For the $X$-polarized input $\ket{+}^{\otimes N}$ with $m=|E|>0$ bonds, each term in $H_Z$ flips a distinct pair of spins in the $X$ basis. These pair states are orthogonal, so $v_H=m$. The covariance uses the real amplitudes in $K$ for these same pair flips.

In the conjugated $X_i$, each bond from $i$ supplies a cosine term or a sine term. On $\ket{+}^{\otimes N}$, a sine term from bond $\{i,j\}$ flips $i$ and $j$ with a factor $\mathrm{i}\epsilon_{ij}$. One sine gives an imaginary pair amplitude. Two sines at $i$ flip $i$ twice and the chosen neighbors $j$ and $k$ once, giving the real amplitude $-\epsilon_{ij}\epsilon_{ik} I_{d_i,2}$. Here $d_i$ counts the neighbors of $i$, and $I_{d_i,2}$ integrates the two sine factors and the $d_i-2$ remaining cosine factors. When $j$ and $k$ are linked by a bond, its sign in $H_Z$ completes the triangle sign product $\chi_{ijk}=\epsilon_{ij}\epsilon_{jk}\epsilon_{ki}$. Using $\beta_*=-\gamma/m$ gives
\begin{equation}
	\label{eq:trianglelaw}
	\begin{aligned}
		\beta_*&=\frac1m\sum_{\triangle(i, j, k)}\chi_{ijk}
		\bigl(I_{d_i,2}+I_{d_j,2}+I_{d_k,2}\bigr), \\
		I_{d,2}&=\int_0^{\pi/4}\cos^{d-2}(2u)\sin^2(2u)\,du .
	\end{aligned}
\end{equation}
Each triangle is counted once, with one term for each choice of central spin (Methods Sec.~\ref{meth:fields} and Supplementary Section S5.B). On a triangle-free graph the sum is empty and $\beta_*=0$. Contributions from triangles of opposite signs can also cancel. The height of the minimum still depends on the full variance of $K+\beta_*H_Z$.

On a single triangle, all degrees are two and $I_{2,2}=\pi/8$, so $\beta_*=\chi\pi/8$. For a positive field, the minimum moves to a later time for the frustrated triangle ($\chi=+1$) and to an earlier time for the unfrustrated one (Fig.~\ref{fig:schematic}c). The two triangles have the same magic at zero field by equation~\eqref{eq:signed}, and both minima have leading height $3\lambda^2/\ln 2$ (Supplementary Section S5.C).

In the $J_1$--$J_2$ chain of equation~\eqref{eq:benchmarks}, the nearest-neighbor bonds are positive and $\eta=\pm1$ sets the sign of the next-nearest-neighbor bonds. For open chains or even periodic chains, an $X$ gate on every other spin reverses just the nearest-neighbor signs and leaves the initial state unchanged. Complex conjugation of the evolved state in the computational basis then reverses all bond phases, connecting the $\eta=+1$ and $\eta=-1$ states at zero field. Both operations preserve magic, so the two curves coincide at all times (Supplementary Section S4.C). A periodic $J_1$--$J_2$ chain with $N\ge7$ has $N$ triangles with sign product $\eta$ and $2N$ bonds. With four neighbors per spin and $I_{4,2}=\pi/32$, the shift is $\beta_*=\eta\,3\pi/64$. Near the ends of an open $J_1$--$J_2$ chain, spins have fewer neighbors and belong to fewer triangles. The exact finite-size shift is given in Supplementary Section S5.E. The open ladder and the periodic ladder with $L\ge4$ rungs have no triangles, so their linear shift vanishes.

At zero field, reversing all bond signs replaces each computational-basis amplitude of the state evolved from $\ket{+}^{\otimes N}$ by its complex conjugate. The magnitudes of the Pauli expectations are unchanged, so the magic is the same. Take periodic cells that keep the bulk number of distinct neighbors and introduce no extra triangles through periodic identification. Equation~\eqref{eq:trianglelaw} gives $\beta_*=\pi/32$ for all-positive bonds and $-\pi/32$ for all-negative bonds on the triangular, kagome and pyrochlore lattices with nearest-neighbor couplings. The shift distinguishes the frustrated positive-bond case from the negative-bond case. The nearest-neighbor square and simple cubic lattices have no triangles under the same size condition, giving $\beta_*=0$ for either sign (Supplementary Section S5.D).

For the $X$-polarized input, the nearby minimum has a strictly positive $\lambda^2$ coefficient on every graph in this section with at least one bond. For the two spins on a bond, a single sine at either endpoint gives an imaginary pair amplitude with the same sign. A change of time adds a real amplitude from $\beta H_Z$, leaving the imaginary part and its positive contribution to the variance. Methods Sec.~\ref{meth:fields} gives the bound. All expansions are at fixed $N$.

\section{Initial states change the leading response}
\label{sec:initialstates}
The initial state can also change the form of the field response. A dependence on the initial state is known from entanglement dynamics and magic generation~\cite{GadgePremJha2026, XiaoZhangLiu2026, RayDharKulkarni2025, HouCaoYang2026, LiEtAlStark2026}. Here it changes the power of the field in the leading term. We compare the two preparations at $Jt=\tau_0=\pi/4$, when the bond evolution alone returns the $X$-polarized state to zero magic. Start instead from $\ket0^{\otimes N}$ with all bonds $+J$ and four distinct neighbors per spin, as in the periodic $J_1$--$J_2$ chain with $J_1=J_2=J$ and sufficiently large periodic square and kagome lattices. At first order the field flips one spin. This lowers the eigenvalue of $H_Z$ by $8$, two per reversed bond, so equation~\eqref{eq:field} gives the coefficient $\int_0^{\tau_0}e^{-8\mathrm{i}u}\,du=0$ in $K\ket0^{\otimes N}$. The phase completes one full cycle (Supplementary Fig.~S3a), and the derivative of the evolved state with respect to $\lambda$ vanishes at zero field (Supplementary Section S6.A).

The quantum Fisher information $F_Q^{(\lambda)}$ measures how well states produced at nearby values of $\lambda$ can be distinguished at fixed $\tau$~\cite{BraunsteinCaves1994, Pezze2018}. It vanishes at $\tau=\tau_0$ and $\lambda=0$. At second order, after factoring out the zero-field phase of $\ket{0}^{\otimes N}$, the evolved state has amplitude $-\lambda^2/12$ for each adjacent pair of flips. The nonadjacent pair amplitudes cancel. Since the magic is quadratic in the first nonzero change of the state about a stabilizer state, this second-order amplitude produces a fourth-order response. Summing over the $2N$ edges of the graph (Methods Sec.~\ref{meth:quartic}) gives
\begin{equation}
\label{eq:quartic}
\begin{aligned}
M_2(\tau_0, \lambda)&=\frac{N}{18\ln2}\lambda^4+O_N(\lambda^6), \\
F_Q^{(\lambda)}\big|_{\tau_0, 0}&=0.
\end{aligned}
\end{equation}
At $\tau_0$, the periodic $J_1$--$J_2$ chain with $J_1=J_2=J$ responds quadratically from $\ket{+}^{\otimes N}$ and quartically from $\ket0^{\otimes N}$. At zero field, $\ket0^{\otimes N}$ is an eigenstate of $H_Z$ and has zero magic at every time. Equation~\eqref{eq:quartic} gives the leading magic created by the field at $\tau_0$.

In the periodic $J_1$--$J_2$ chain with $J_1=J$ and $J_2=-J$, a single flip reverses two bonds of each sign. Its energy change is zero, so its phase stays constant and the first-order amplitude gives a quadratic magic response. In the open $J_1$--$J_2$ chain with $J_1=J_2=J$ and $N\ge4$, only the two spins nearest each end have fewer than four neighbors. Their first-order amplitudes give a quadratic coefficient independent of $N$, so the coefficient per spin vanishes as $N$ grows (Supplementary Section S6.B). Nonstabilizer product states can respond linearly, while a two-spin singlet is stationary under a $ZZ$ bond and a uniform transverse field and never acquires magic. The leading response is fixed only once both the coupling pattern and the initial state are given.

\begin{figure*}[t]
	\centering
	\begin{minipage}{\textwidth}\raggedright\panel{a}\\[-0.3ex]\includegraphics[width=\linewidth]{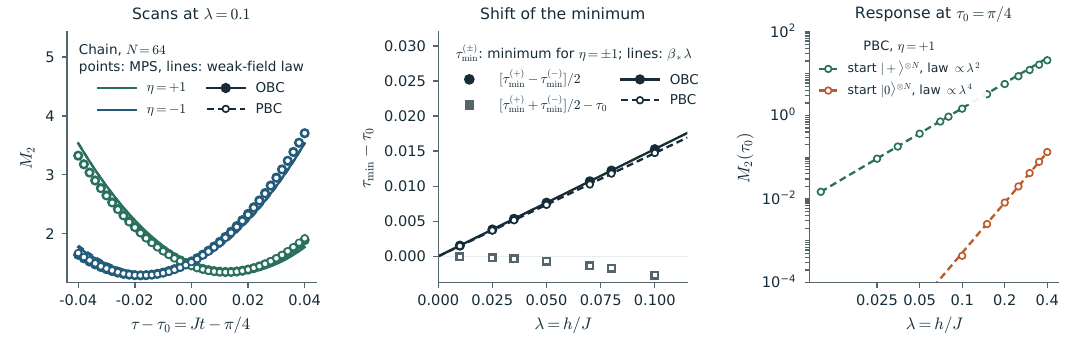}\\[1.5ex]\panel{b}\\[-0.3ex]\includegraphics[width=\linewidth]{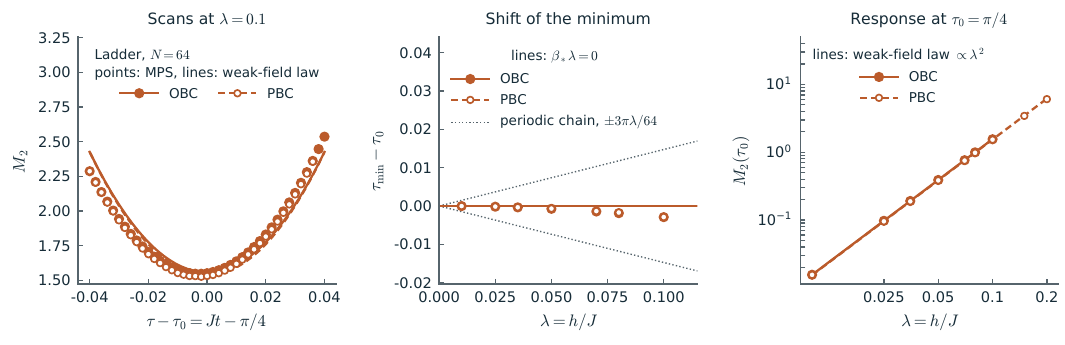}\end{minipage}
	\caption{\textbf{Weak fields detect frustration, and the leading power of the field depends on the initial state.} MPS calculations at $N=64$ (points) are compared with the weak-field laws (lines) for open (filled markers, solid lines) and periodic (open markers, dashed lines) boundaries. Open-boundary values are deterministic, and periodic ones carry sampling standard errors (Methods Sec.~\ref{meth:validation}). \textbf{a}, $J_1$--$J_2$ chains. Left, at $\lambda=0.1$ the magic near $\tau_0=\pi/4$ has its minimum on opposite sides of $\tau_0$ for $\eta=+1$ and $\eta=-1$. Middle, circles show half the difference between the minimum times for $\eta=+1$ and $\eta=-1$. This half-difference changes sign under field reversal and follows $\beta_*\lambda$ from equation~\eqref{eq:trianglelaw} for $\eta=+1$. Squares show the mean of the two minimum times minus $\tau_0$. This shift is unchanged under field reversal and has no linear term. Right, at $\tau_0$ the periodic chain with $\eta=+1$ responds quadratically from $\ket{+}^{\otimes N}$ and quartically from $\ket{0}^{\otimes N}$. The quartic series starts at larger fields because its magic grows as $\lambda^4$ (equation~\eqref{eq:quartic}), and both lines extend the leading laws to $\lambda=0.4$. \textbf{b}, Two-leg ladder, a control without triangles. Left, the minimum stays close to $\tau_0$. Middle, the minimum has no shift that is linear in the field, and the dotted lines show the linear shift of the periodic chain for scale. Right, the response at $\tau_0$ is quadratic.}
	\label{fig:response}
\end{figure*}

Figure~\ref{fig:response} tests the predictions of this and the preceding section with MPS calculations at $N=64$ (Methods Sec.~\ref{meth:validation}). For positive fields the fitted minima for $\eta=+1$ and $\eta=-1$ lie on opposite sides of $\tau_0$. Half the difference between their times agrees with $\beta_*\lambda$ for $\eta=+1$ to within two percent for both boundary conditions. The $32$-rung ladders in Fig.~\ref{fig:response}b are \textit{bipartite}, meaning the spins divide into two sets with every bond joining different sets. For the $X$-polarized input, applying $X$ to all spins in one set flips the bond signs and leaves the field term and initial state unchanged. Complex conjugation restores the bond signs and reverses the field. Both operations preserve magic, so $M_2(\tau,\lambda)=M_2(\tau,-\lambda)$ and the nearby minimum has no linear time shift (Supplementary Section S5.E).

At $\tau_0$, the periodic $J_1$--$J_2$ chain with $J_1=J_2=J$ gives a $\lambda^2$ response from $\ket{+}^{\otimes N}$ and a $\lambda^4$ response from $\ket0^{\otimes N}$ (Fig.~\ref{fig:response}a, right). The quartic data agree with equation~\eqref{eq:quartic} to within a few percent for $\lambda\ge0.15$. At $\lambda=0.1$, where $M_2$ is only about $5\times10^{-4}$, the sampled value falls below it, whereas exact evolution of periodic chains with $N=8$, $10$ and $12$ lies only about $0.1\%$ above the law at that field.

\section{Summary and outlook}
\label{sec:outlook}
At $Jt=\pi/8$, the same Ising ladder generates extensive magic from $X$-polarized spins and zero magic from Bell pairs on its rungs (Fig.~\ref{fig:schematic}a). The initial state determines which interactions can be distinguished, and shared bonds couple the contributions from neighboring loops (Fig.~\ref{fig:schematic}b). At this same angle, the sawtooth chain and ladder have different magic per spin and hence different lower bounds on the number of $\mathrm T$ gates per spin for exact state preparation, despite equal bulk bond and loop densities (Fig.~\ref{fig:bulk}). Changing one coupling sign per square changes the bulk magic of a chain while leaving the entanglement across the chosen cut unchanged (Fig.~\ref{fig:signs}). A weak transverse field exposes frustration hidden at zero field by shifting the local magic minimum near $Jt=\pi/4$ in opposite directions for opposite triangle sign products (Figs.~\ref{fig:schematic}c and~\ref{fig:response}a). The triangle-free ladder has no linear time shift. In the periodic $J_1$--$J_2$ chain with $J_1=J_2=J$, changing the initial state switches the field response from quadratic to quartic at $Jt=\tau_0=\pi/4$ (Fig.~\ref{fig:response}).

At zero field, our formulas apply to any pure product or stabilizer preparation and arbitrary accumulated angles, including unequal and time-dependent couplings. For $X$-polarized spins, the chain and ladder transfer matrices stay fixed in size with unequal angles. In an infinite uniform chain or ladder, one eigenvalue determines the magic per spin when its magnitude exceeds that of every other contributing eigenvalue (Tables~\ref{tab:cost} and~\ref{tab:transfercost}). On an odd ring with this preparation, the zero-field magic also stays independent of bond signs at unequal strengths (Supplementary Section S3.A). For $\ket0^{\otimes N}$ and static bonds, the first-order field amplitudes cancel if each single-spin flip phase completes a nonzero whole number of turns by $\tau_0$ (Supplementary Section S6.B).

Diagonal phase circuits and collective Ising interactions fall within the construction~\cite{Bremner2011, Farhi2014, KitagawaUeda1993} (Supplementary Section S1.D). For stabilizer initial states the construction also applies to commuting Pauli products after a Clifford change of basis (Methods Sec.~\ref{meth:models}). Permutation symmetry gives complementary reductions for collective spin models~\cite{PassarelliFazioLucignano2024, HernandezYanesEtAl2026}. Long-range Ising interactions have been engineered among hundreds of trapped ions~\cite{Britton2012}. On a gate-based processor, applying one two-qubit rotation $e^{-\mathrm{i}J_{ij}tZ_iZ_j}$ per selected bond gives the exact zero-field evolution for the static benchmarks. Alternating short layers of bond rotations and single-spin $X$ rotations approximates the simultaneous evolution with a transverse field. Stabilizer R\'enyi entropies can then be measured with randomized measurements or multi-copy protocols~\cite{OlivieroLeoneHammaLloyd2022, HaugKim2023, HaugLeeKim2024}.

For a pure stabilizer input at fixed $\tau=\tau_0$, the coefficient of $\lambda^2$ in $M_2$ is the zero-field quantum Fisher information $F_Q^{(\lambda)}$ divided by $\ln 2$ (equations~\eqref{eq:field} and~\eqref{eq:m:fisher})~\cite{JhaGadge2026}. An experiment could estimate it by undoing the zero-field evolution and the state preparation after a weak-field run, then counting all-zero outcomes. On the periodic $J_1$--$J_2$ chain with $J_1=J_2=J$, the leading loss of return probability scales as $\lambda^2$ for $X$-polarized spins and as $\lambda^4$ for $\ket0^{\otimes N}$.

The binary construction suggests an extension to qudits with a prime number of levels, based on generalized Pauli operators and finite Fourier sums~\cite{HostensDehaeneDeMoor2005}, for which the phase weights and revival conditions still have to be derived. Dissipative extensions would require a mixed-state magic measure or witness~\cite{LeoneBittel2024, HaugTarabungaMixed2026} while tracking entropy production separately from quantum correlations~\cite{JhaHaasPrem2026}. The next challenges are to identify which other patterns of shared bonds permit efficient exact calculations and to test how noncommuting terms change the predicted time shifts and cancellations.

\section*{Data availability}
The data shown in the figures are available on Zenodo~\cite{zenodo_code}.

\section*{Code availability}
The code used to generate the data and figures is available on Zenodo~\cite{zenodo_code}.

\section*{Acknowledgments}
R.J. acknowledges partial support by the U.S. Department of Energy, Office of Science, Office of Advanced Scientific Computing Research via the Exploratory Research for Extreme Scale Science (EXPRESS) program under Award Number DE-SC0026337.
K.G. acknowledges partial support by the Deutsche Forschungsgemeinschaft (DFG, German Research Foundation)-Project No. 277625399-TRR 185 OSCAR (A4, A5).

The authors used Claude Opus 5.5 and Claude Fable 5.2 (Anthropic) to assist with developing and checking the numerical code and results, selected steps in the proofs, and parts of the literature search. The authors directed this work, verified the affected calculations and derivations, and take full responsibility for the results and conclusions.


\section*{Competing interests}
The authors declare no competing interests.

\bibliography{refs}

\appendix

\section{Methods}
\label{sec:methods}
\setcounter{secnumdepth}{2}

\subsection{Models, conventions and physical scope}
\label{meth:models}
The Pauli matrices $X_i$, $Y_i$ and $Z_i$ have eigenvalues $\pm1$. With $S_i^x=X_i/2$ and $S_i^z=Z_i/2$, a coupling $gS_i^zS_j^z$ corresponds to $J_{ij}=g/4$ and a field $g_xS_i^x$ to $h=g_x/2$. Magic and entanglement are measured with base-two logarithms. The couplings in equation~\eqref{eq:model} carry units of energy, while $H_Z$ in equation~\eqref{eq:benchmarks} is dimensionless.

Let $\mathcal P$ list the groups of at least three spins that appear as single interaction terms. Write $b_i(t)$ for the field along $z$ on spin $i$, $J_{ij}(t)$ for the bond coupling between spins $i$ and $j$, and $K_p(t)$ for the coupling on group $p\in\mathcal P$. Equation~\eqref{eq:model} then takes the form
\begin{equation}
	\label{eq:m:families}
	\begin{aligned}
		H(t)={}&\sum_i b_i(t)Z_i+\sum_{i<j}J_{ij}(t)Z_iZ_j+\sum_{p\in\mathcal P}K_p(t)\prod_{i\in p}Z_i.
	\end{aligned}
\end{equation}
The model permits unequal bond couplings and can couple every pair. For four spins along $+x$ and a constant coupling $K$, the single interaction $KZ_1Z_2Z_3Z_4$ gives one column of $S$ and $\Ptwo=1-\frac14\sin^2(4Kt)$ by equation~\eqref{eq:independent}. Four bonds of equal magnitude around the same spins give four columns with one identity, as in the squares of Fig.~\ref{fig:signs}a. Their purity is the $L=4$ case of equation~\eqref{eq:signed}.

For spins along $+x$ on a connected graph of $m$ pair bonds, attach spins one at a time to build a tree of $N-1$ bonds. Each remaining bond closes a loop along the unique tree path between its ends. These loops are independent because each uses a different bond outside the tree. In any identity, adding the loop for each selected bond outside the tree cancels those bonds modulo two. A longest path in any remaining selection would have an end spin with an uncanceled $Z_i$. Thus the loops generate all identities. Each loop can be included or omitted in each of the four selections in equation~\eqref{eq:kernel}, so
\begin{equation}
	\label{eq:m:loopcount}
	\nu=m-N+1,\qquad |\ker S|^4=(2^\nu)^4=16^\nu.
\end{equation}
If each spin of a connected periodic lattice has $d$ neighbors, counting both ends of each bond gives $m=dN/2$, so $\nu=(d/2-1)N+1$. For fixed $d>2$ this grows linearly with $N$. With every pair coupled, $m=N(N-1)/2$ and $\nu=(N-1)(N-2)/2$. The uncontracted sum can contain more terms than the $4^N$ Pauli expectations in a direct calculation.

An open square strip of width $W$ and length $L$ has $WL$ spins and $L(W-1)+W(L-1)$ bonds. Equation~\eqref{eq:m:loopcount} gives $(W-1)(L-1)$ independent loops. The elementary squares form a basis because the left edge of a square in the leftmost selected column occurs once in any nonempty selection. Each square carries four bits, one for its inclusion in each selection of equation~\eqref{eq:kernel}. On a shared bond the labels add modulo two, as in Fig.~\ref{fig:schematic}b. One transfer step weights a column of squares and the bonds it shares with the previous column. Its row and column list the two sets of $W-1$ labels, so the matrix has $16^{W-1}$ rows and columns. Matrix multiplication sums the intermediate labels. There is one step per column, giving work linear in $L$ at fixed $W$. Supplementary Fig.~S2b shows the $W=2$ step (Methods Sec.~\ref{meth:transfers}).

For a pure stabilizer preparation, a common Clifford change of basis maps commuting Pauli products to products of $Z$ operators~\cite{Dehaene2003}. It preserves $M_2$ and the stabilizer property, and the signs of the transformed products enter their angles. For example, Hadamard gates exchange $X$ and $Z$ and take $\ket0$ to $\ket+$ on each spin. This maps commuting $X$ rotations to the evolution in equation~\eqref{eq:model}~\cite{Bremner2011}.

In the benchmarks of equation~\eqref{eq:benchmarks}, distinct bonds require $N\ge5$ in the periodic $J_1$--$J_2$ chain and $L\ge3$ in the periodic ladder. Three rungs close a triangle along each leg, so the triangle-free periodic ladder has $L\ge4$.

\subsection{From Pauli expectations to local weights}
\label{meth:weights}
We calculate $\Ptwo$ first, then use $M_2=-\log_2\Ptwo$ (equation~\eqref{eq:measure}). Expanding the state projector $\rho=\ket{\psi}\langle\psi|$ in the orthogonal Pauli basis fixes the second moment, $2^{-N}\sum_P|\langle P\rangle|^2=\operatorname{Tr}\rho^2=1$. Taking fourth powers gives less weight to expectations below unit magnitude. For a stabilizer state all nonzero magnitudes equal one, so $\Ptwo=1$ and $M_2=0$.

In the initial product state, configuration $x$ has probability $\pi(x)=\prod_i\pi_i(x_i)$ and amplitude phase $\sum_i\phi_i x_i$. A dot product of bit strings counts their common ones modulo two. Diagonal evolution preserves $\pi(x)$ and adds $-\theta_a(-1)^{s_a\cdot x}$ for each interaction $a$. Let $\psi_x=\langle x|\psi(t)\rangle$ be the evolved amplitude. Substituting $x_i=[1-(-1)^{x_i}]/2$ into the initial phase gives, up to a common phase,
\begin{equation}
	\label{eq:m:amplitudes}
	\begin{aligned}
		\psi_x&=\sqrt{\pi(x)}e^{-\mathrm{i}\Phi(x)},\\
		\Phi(x)&=\sum_a\theta_a(-1)^{s_a\cdot x}
		+\frac12\sum_i\phi_i(-1)^{x_i}.
	\end{aligned}
\end{equation}

To evaluate a Pauli expectation, let the bits $p_i$ and $q_i$ select $X_i$ and $Z_i$, respectively, with $1$ including the factor and $0$ omitting it. The four choices at a spin are
\begin{equation*}
	\begin{array}{c|cc}
		Z_i^{q_i}X_i^{p_i} & q_i=0 & q_i=1\\
		\hline
		p_i=0 & I & Z_i\\
		p_i=1 & X_i & \mathrm{i}Y_i
	\end{array}
\end{equation*}
Collect the flip bits in $p=(p_i)$ and the sign bits in $q=(q_i)$. Write $X^p=\prod_i X_i^{p_i}$ and $Z^q=\prod_i Z_i^{q_i}$. Taking $x$ as the configuration after the flip gives
\begin{equation*}
	A_{pq}=\langle Z^qX^p\rangle
	=\sum_x(-1)^{q\cdot x}\psi_x^*\psi_{x\oplus p}.
\end{equation*}

The phase $\mathrm{i}$ in $Z_iX_i=\mathrm{i}Y_i$ has unit magnitude, so $\Ptwo=2^{-N}\sum_{p,q}|A_{pq}|^4$. Each factor of $A_{pq}A_{pq}^*A_{pq}A_{pq}^*$ has its own configuration $x^{(r)}$. The phase difference $\Phi(x^{(r)})-\Phi(x^{(r)}\oplus p)$ enters with a minus sign in the conjugate factors $2$ and $4$. The $Z$ signs are real, so summing the two $q_i$ choices with the local $1/2$ from $2^{-N}$ gives
\begin{equation*}
	\frac12\sum_{q_i=0}^1(-1)^{q_i\sum_r x_i^{(r)}}
	=\frac{1+(-1)^{\sum_r x_i^{(r)}}}{2}.
\end{equation*}
This keeps only the even sums. Hence $x_i^{(4)}=x_i^{(1)}\oplus x_i^{(2)}\oplus x_i^{(3)}$, and the four free bits give $\sigma_i=(p_i,x_i^{(1)},x_i^{(2)},x_i^{(3)})$ (Supplementary Fig.~S1a).

The spin labels on interaction $a$ add modulo two to give $\eta_a$. Its first bit is the flip parity $\alpha_a=s_a\cdot p$. The eigenvalue $z_r=(-1)^{s_a\cdot x^{(r)}}$ changes to $(-1)^{\alpha_a}z_r$ under the flip. Subtracting the two phases in each factor gives the interaction weight
\begin{equation*}
	\exp\!\left[\mathrm{i}\theta_a\bigl(1-(-1)^{\alpha_a}\bigr)
	(z_1-z_2+z_3-z_4)\right].
\end{equation*}
An even flip parity gives unit weight. For odd flip parity, the parity constraint gives $z_1z_2z_3z_4=1$. The four signed terms therefore contain an even number of minus signs and sum to $0$ or $\pm4$. The eigenvalues $(z_1,z_2,z_3,z_4)=(1,-1,1,-1)$ give label $1010$ and weight $e^{8\mathrm{i}\theta_a}$. Reversing the eigenvalues gives $1101$ and $e^{-8\mathrm{i}\theta_a}$.

The initial phase on spin $i$ is a one-spin term in $\Phi$, so it contributes $w_{\phi_i/2}(\sigma_i)$. The magnitude of each amplitude pair splits into factors $\sqrt{\pi_i(x_i^{(r)})\pi_i(x_i^{(r)}\oplus p_i)}$. The four factors and the initial phase weight form $V_i$ in equation~\eqref{eq:product} (Supplementary Section S1).

For spins along $+x$, the four amplitude pairs at a spin give $(1/2)^4$ and $\phi_i=0$, so $V_i=1/16$. We use the Fourier expansion of $w_\theta$ from Sec.~\ref{sec:framework}. Since $\eta_a$ sums the spin labels on its support, the Fourier sign $(-1)^{k_a\cdot\eta_a}$ splits into one sign $(-1)^{k_a\cdot\sigma_i}$ per spin on that support. The transform of the constant weight $1$ is $\delta_{k,0}$, which is one at the zero label and zero elsewhere. The two exceptional weights give
\begin{equation}
	\label{eq:m:fourier}
	\begin{aligned}
		\widehat w_k(\theta)=\delta_{k, 0}+\frac1{16}\Bigl[&
		(e^{8\mathrm{i}\theta}-1)(-1)^{k\cdot1010}\\
		&+(e^{-8\mathrm{i}\theta}-1)(-1)^{k\cdot1101}\Bigr].
	\end{aligned}
\end{equation}
At each spin the signs combine by adding the labels $k_a$ of the interactions on it. The uniform average gives one if the total is zero. Otherwise, flipping a bit where the total has a $1$ pairs opposite signs and gives zero. At bit position $r$ this condition is $Sg^{(r)}=0$, with $g_a^{(r)}$ the $r$th bit of $k_a$. This gives equation~\eqref{eq:kernel}. Row reduction gives a basis of $\ker S$, whose sums modulo two give all selections. Supplementary Fig.~S1b shows how two basis identities label a shared interaction.

\subsection{Free bits of a stabilizer state}
\label{meth:stabilizer}
To use equation~\eqref{eq:restriction}, we need one occupied configuration $x_0$ and the matrix $R$ of allowed flips. For a pure $N$-spin stabilizer state $\ket{s}$, choose $N$ independent commuting Pauli generators with signs such that each has eigenvalue $+1$ on $\ket{s}$~\cite{Dehaene2003, AaronsonGottesman2004}. Each generator flips the bits at its $X$ and $Y$ positions. Binary row reduction on the flip patterns gives $r$ independent patterns, which form the columns of $R$.

The map from choices of generators to their total flip pattern has rank $r$, so $N-r$ independent products have no flips. For product $j$, let $b_j$ be its sign bit and $q_j$ the binary column marking its $Z$ positions. The product $(-1)^{b_j}Z^{q_j}$ imposes $q_j\cdot x=b_j$ modulo two on each occupied configuration $x$. For instance, $X_1X_2$ and $Y_1Y_2$ multiply to $-Z_1Z_2$. If both fix the state, then $x_1\oplus x_2=1$.

The constraints are independent because a dependence among the $q_j$ would give a product proportional to the identity, and fixing $\ket{s}$ forces that product to be $+I$. The constraints therefore leave $2^r$ solutions. From any occupied configuration the $r$ independent flips reach $2^r$ occupied configurations with equal amplitude magnitudes. Thus every solution is occupied. Choose one as $x_0$ and write the solutions as $x_0\oplus Ry$, where the $r$ bits of $y$ choose the flips.

A shift by $x_0$ followed by an invertible binary change of coordinates maps $\ket{x_0\oplus Ry}$ to $\ket{y}\ket{0}^{\otimes(N-r)}$. Bit flips, controlled bit flips and swaps implement this Clifford change. On the free qubits we can choose generators that flip one bit each. In a fixed order, each flip gives a fixed Pauli phase and a sign set by the bits already flipped. The single-bit phases come from powers of a phase gate that multiplies the amplitude by $\mathrm{i}$ when the bit is $1$. A controlled-$Z$ gate gives a minus sign when both bits are $1$ (Supplementary Section S2). These diagonal gates commute with the transformed evolution, so Clifford invariance lets us remove them. The free qubits start in $\ket{+}^{\otimes r}$, and the fixed qubits contribute unit purity.

Equation~\eqref{eq:restriction} gives the new column $R^Ts_a$ of each interaction and its sign from $x_0$. A zero column gives only a global phase. For each distinct nonzero column $\xi_b$, the angles combine as
\begin{equation}
	\label{eq:m:merge}
	\theta'_b=\sum_{a:R^Ts_a=\xi_b}(-1)^{s_a\cdot x_0}\theta_a.
\end{equation}
With the Bell-pair preparation in Fig.~\ref{fig:schematic}a, the two spins on each rung share one free bit. The rung term is then constant, and the two leg bonds to the next rung act on the same pair of free bits. We use the resulting columns $\xi_b$ and angles $\theta'_b$ in equation~\eqref{eq:kernel}. If no interaction remains, the purity is one. Supplementary Section S2 gives worked examples. Related reductions appear in studies of evolution from stabilizer states after a sudden Hamiltonian change and in circuit simulations~\cite{GuOlivieroLeone2024, WangGuMagna2026}.

\subsection{Transfer matrices for chains and ladders}
\label{meth:transfers}
Equation~\eqref{eq:transfer} adds one triangle of the $J_1$--$J_2$ chain or one square of the ladder at each step. The same construction works for spins along $+x$ with unequal bond angles. After stabilizer reduction, these formulas apply when the remaining interactions are all two-spin bonds and form one of these two geometries. In the reduced formulas, $N$ counts spins of the effective chain and $L$ counts rungs of the effective ladder. To obtain the magic per physical spin, divide the resulting $M_2$ by the original number of spins.

For the open $J_1$--$J_2$ chain, each next-nearest-neighbor bond closes a triangle with the nearest-neighbor path. For the open ladder, the rungs and leg 1 form a tree, and each bond on leg 2 closes a square. These loops form bases by the tree argument in Methods Sec.~\ref{meth:models}. Let $u, v\in\mathbb F_2^4$ label the previous and current loops. Each bit records whether that loop is included in one of the four selections of equation~\eqref{eq:kernel}. The bond shared by the loops takes $u\oplus v$. The new next-nearest-neighbor bond or the two new leg bonds take $v$, as shown in Supplementary Fig.~S2.

Write $\theta_{ij}$ for a chain bond angle, $\theta_r^\perp$ for the angle on rung $r$, and $\theta_{r, \ell}^\parallel$ for the angle on leg $\ell$ from rung $r$ to rung $r+1$. The entry in row $u$ and column $v$ multiplies the weights of the bonds assigned to that step,
\begin{equation}
	\label{eq:m:openmatrices}
	\begin{aligned}
		(T_j)_{uv}&=\widehat w_{u\oplus v}(\theta_{j, j+1})
		\widehat w_v(\theta_{j, j+2}),\\
		(U_r)_{uv}&=\widehat w_{u\oplus v}(\theta_r^\perp)
		\prod_{\ell=1}^2\widehat w_v(\theta_{r, \ell}^\parallel).
	\end{aligned}
\end{equation}
Matrix multiplication sums the labels between steps. The starting row $e_0^T$ selects the all-zero label $0000$ because there is no previous loop at the left end. The final column $f$ supplies the last nearest-neighbor bond or rung, which carries only the last loop's label. The open-chain formula therefore requires $N\ge2$. For $N=1$ there are no bonds and $\Ptwo=1$. The superscripts $\mathrm{ch}$ and $\mathrm{lad}$ mark the chain and ladder, and $\mathrm{O}$ and $\mathrm{P}$ mark open and periodic boundaries. For open ends,
\begin{equation}
	\label{eq:m:openproducts}
	\begin{aligned}
		\Ptwo^{\mathrm{ch, O}}&=e_0^TT_1\cdots T_{N-2}f^{\mathrm{ch}},\\
		f_u^{\mathrm{ch}}&=\widehat w_u(\theta_{N-1, N}),\\
		\Ptwo^{\mathrm{lad, O}}&=e_0^TU_1\cdots U_{L-1}f^{\mathrm{lad}},\\
		f_u^{\mathrm{lad}}&=\widehat w_u(\theta_L^\perp).
	\end{aligned}
\end{equation}
For four spins, the contribution with triangle labels $u$ and $v$ is $(T_1)_{0u}(T_2)_{uv}f_v^{\mathrm{ch}}$. The second step weights the shared bond $(2, 3)$ with $u\oplus v$, and the final column gives bond $(3, 4)$ the label $v$.

With periodic boundaries, denoted by the superscript $\mathrm{P}$, the chain has $2N$ bonds and the ladder has $3L$. Equation~\eqref{eq:m:loopcount} gives $N+1$ independent loops for the chain and $L+1$ for the ladder. Take the $N$ consecutive triangles plus the nearest-neighbor ring, or the $L$ squares plus the ring along leg 1. Each triangle has its own longer bond and each square its own leg-2 bond. The extra ring contains none of those bonds, so all the chosen loops are independent. Let $\omega\in\mathbb F_2^4$ label the extra ring. It adds to the label of each bond on that ring. With indices wrapped as in equation~\eqref{eq:benchmarks}, the steps are
\begin{equation}
	\label{eq:m:periodicmatrices}
	\begin{aligned}
		(T_{\omega, j})_{uv}
		&=\widehat w_{\omega\oplus u\oplus v}(\theta_{j, j+1})
		\widehat w_v(\theta_{j, j+2}),\\
		(V_{\omega, r})_{uv}
		&=\widehat w_{u\oplus v}(\theta_r^\perp)
		\widehat w_{\omega\oplus v}(\theta_{r, 1}^\parallel)\widehat w_v(\theta_{r, 2}^\parallel).
	\end{aligned}
\end{equation}
The loop before the first step is now the last loop. For fixed $\omega$, the first row and last column therefore have the same label. Summing over that label gives the trace of the matrix product. We then sum over the sixteen choices of $\omega$,
\begin{equation}
	\label{eq:m:periodicproducts}
	\begin{aligned}
		\Ptwo^{\mathrm{ch, P}}&=\sum_{\omega\in\mathbb F_2^4}
		\operatorname{Tr}(T_{\omega, 1}\cdots T_{\omega, N}),\\
		\Ptwo^{\mathrm{lad, P}}&=\sum_{\omega\in\mathbb F_2^4}
		\operatorname{Tr}(V_{\omega, 1}\cdots V_{\omega, L}).
	\end{aligned}
\end{equation}
When the angles repeat at every step, as in equation~\eqref{eq:benchmarks}, the products become matrix powers. The signed chain has angles $Jt$ and $\eta Jt$ on its nearest- and next-nearest-neighbor bonds, respectively. The open chain and ladder matrices reduce to dimensions five and three (Supplementary Sections S3.D and S3.E). Table~\ref{tab:transfercost} compares costs.

Across each cut in the chosen spin order, arrange the amplitudes in a matrix with the left configurations as rows and the right configurations as columns. The largest rank over cuts gives the minimum bond dimension $D$ of an exact matrix product state with open tensor boundaries. The direct fourth-moment transfer matrix uses one bra and one ket bond index for each of the four Pauli expectations, giving a maximum dimension of $D^8$~\cite{Tarabunga2024}. At generic times in zero-field evolution from $+x$ polarization, $D=4$ for the open benchmark chain in site order ($N\ge4$) and the open benchmark ladder ordered by successive rungs ($L\ge2$), with both spins on each rung together. This gives $D^8=65\,536$. Consider the open strip of width $W$ from Methods Sec.~\ref{meth:models}, with equal bond angles and at least two columns. For spins initially along $+x$ and ordered column by column, $D=2^W$ at generic times. The corresponding dimensions are $16^{2W}$ for the fourth-moment matrix and $16^{W-1}$ for the loop calculation.

\begin{table*}[t]
\caption{\textbf{Cost of the benchmark models at one time.} The table uses the models of equation~\eqref{eq:benchmarks} with initial state $\ket{+}^{\otimes N}$ and bond angles that repeat from step to step. The ladder has $N=2L$ spins. We compute each matrix power by successively squaring the step matrix and multiplying the powers selected by the binary digits of the exponent. The magic per spin for $N\to\infty$ follows, at generic times, from one eigenvalue of the open-boundary matrix and is the same for both boundary conditions (Supplementary Section S3).}
\label{tab:transfercost}
\begin{ruledtabular}
\begin{tabular}{llllll}
Model & $\nu$ & Direct & Kernel sum, \eqref{eq:kernel} & Transfer matrices & Magic per spin, $N\to\infty$\\
\hline
Chain, OBC ($N\ge2$) & $N-2$ & $O(N4^N)$ & $O(N16^{N-2})$ & $5\times5$, $O(\log N)$ & One eigenvalue, $O(1)$\\
Chain, PBC & $N+1$ & $O(N4^N)$ & $O(N16^{N+1})$ & $16\times16$, $O(\log N)$ & Equal to OBC\\
Ladder, OBC & $L-1$ & $O(L16^L)$ & $O(L16^{L-1})$ & $3\times3$, $O(\log L)$ & One eigenvalue, $O(1)$\\
Ladder, PBC & $L+1$ & $O(L16^L)$ & $O(L16^{L+1})$ & $16\times16$, $O(\log L)$ & Equal to OBC\\
\end{tabular}
\end{ruledtabular}
\end{table*}

For the open benchmarks of equation~\eqref{eq:benchmarks}, the two end vectors select which eigenvalues contribute. For a diagonalizable step matrix, the coefficient of each power combines the overlap of the starting row with the right eigenvector and of the final column with the left eigenvector. If one contributing eigenvalue $\Lambda$ has strictly largest magnitude, the magic per step approaches $-\log_2|\Lambda|$. A step adds one spin in the chain and two in the ladder, giving densities $-\log_2|\Lambda|$ and $-\frac12\log_2|\Lambda|$. If the leading magnitudes tie or the eigenvectors do not form a basis, we use the finite-size products and the density limit below (Supplementary Section S3.F).

For the open ladder with $\theta=\pi/8$ on every bond, equation~\eqref{eq:m:fourier} gives nonzero weights only on the eight labels with $k\cdot1010=k\cdot1101$. They are closed under addition modulo two, so the end vector and subsequent products stay on these labels. Multiply each row and column by the sign $(-1)^{k\cdot1010}$ of its label $k$, with the same change on the end vectors. The row and column signs multiply to $(-1)^{(u\oplus v)\cdot1010}$. The rung and terminal weights then become $3/4$ at zero and $-1/4$ at all seven other labels. The squared leg weight is unchanged.

In this basis, a step sends any column vector with a common entry on the seven nonzero labels to another with that property. In row $u=0$, the entries in the seven corresponding matrix columns sum to $7(-1/4)^3=-7/64$. For each $u\ne0$, the column $v=u$ uses the zero rung label, and the other six use nonzero rung labels. With one component for the zero label and one for the other labels, the starting row $e^T$, final column $f$, step matrix $B$ and its eigenvalues $\Lambda_\pm$ are
\begin{equation*}
	\begin{aligned}
		e^T&=(1, 0),\qquad f=\begin{pmatrix}3/4\\-1/4\end{pmatrix},\\
		B&=\frac1{64}\begin{pmatrix}27&-7\\-9&-3\end{pmatrix},
		\qquad \Lambda_\pm=\frac{3\pm3\sqrt2}{16}.
	\end{aligned}
\end{equation*}
With coefficients $C_\pm$ fixed by the two end vectors, the purity is $e^TB^{L-1}f=C_+\Lambda_+^{L-1}+C_-\Lambda_-^{L-1}$. One rung gives $e^Tf=3/4$ and two give $e^TBf=11/32$. Thus $C_+(\Lambda_+-\Lambda_-)=11/32-(3/4)\Lambda_->0$. Since $\Lambda_+>|\Lambda_-|$, the purity decreases by a factor approaching $\Lambda_+$ per rung. This gives $-\frac12\log_2\Lambda_+$ per spin in equation~\eqref{eq:densities} (Supplementary Sections S3.E and S3.F).

To see why closing the ends leaves this density unchanged, consider a single added bond $U=e^{-\mathrm{i}\varphi Q}$ with $Q=Z_iZ_j$ and angle $\varphi$. For a Pauli string $P$ that anticommutes with $Q$, let $x=\langle P\rangle$ and $y=\langle\mathrm{i}QP\rangle$ be the real expectations before the gate. For example, $P=X_i$ gives $y=-\langle Y_iZ_j\rangle$. The identity $U^\dagger P U=P\cos(2\varphi)+\mathrm{i}QP\sin(2\varphi)$ rotates $(x, y)$ and preserves $x^2+y^2$. Their fourth powers satisfy the same bounds before and after the gate,
\begin{equation*}
	\tfrac12(x^2+y^2)^2\le x^4+y^4\le(x^2+y^2)^2.
\end{equation*}
Since $\mathrm{i}Q(\mathrm{i}QP)=-P$, the anticommuting strings split into disjoint pairs up to signs. Summing over those pairs and the unchanged commuting terms gives a factor-of-two bound on the purity change. One added bond therefore changes $M_2$ by at most one bit.

Fix the time and the uniform couplings. Write $A_n$ for the magic of an open block of $n$ spins in the chain or $n$ rungs in the ladder, with $A_0=0$. Magic adds for separate blocks. Let $c=3$ for the chain and $c=2$ for the ladder. Joining blocks of sizes $n$ and $n'$ adds at most $c$ bonds, so $|A_{n+n'}-A_n-A_{n'}|\le c$. Split the system into $k$ blocks of size $n_0$ and a remainder of size $b$, so $n=kn_0+b$ with $0\le b<n_0$. Repeated joining gives $|A_n-kA_{n_0}-A_b|\le kc$. At fixed $n_0$ the remainder contributes zero after dividing by $n$ and taking the limit. The upper and lower limits of $A_n/n$ are both within $c/n_0$ of $A_{n_0}/n_0$. Taking larger blocks brings these limits together. Closing the ends adds the same number of bonds, so its effect per spin also vanishes (Supplementary Section S3.F).

For long products we rescale the intermediate vectors or matrices, accumulate the scale factors as logarithms and check that the final purity is real and positive.

\subsection{Signed loops and the entanglement cut}
\label{meth:signs}
Figure~\ref{fig:signs}a shows squares that share a spin. The magic calculation uses the bonds around each square, while the cut isolates two crossing bonds. For spins initially along $+x$ on a ring of $L$ bonds, each of the four selections in equation~\eqref{eq:kernel} includes the whole ring or none of it. All bonds therefore carry the same four-bit label $k$. Write the angle on bond $e$ as $\epsilon_e\theta$, where $\epsilon_e=\pm1$ is its sign, $J$ is the common bond magnitude and $\theta=Jt$.

Use $q=q(\theta)$ from equation~\eqref{eq:independent}, $a=1-q$ and $b=\sin(8\theta)/8$. The two signs $r_1=(-1)^{k\cdot1010}$ and $r_2=(-1)^{k\cdot1101}$ come from equation~\eqref{eq:m:fourier}. With the first two bits of $k$ chosen freely, the two tests fix the third and fourth, respectively. Each sign pair therefore occurs for four labels. Subtract the zero-label term $\delta_{k, 0}$, which is one only at $k=0$. At angle $\epsilon_e\theta$ the remaining weights are
\begin{equation*}
	\begin{array}{c|cccc}
		(r_1, r_2)&(+, +)&(-, -)&(+, -)&(-, +)\\
		\widehat w_k-\delta_{k, 0}&-a&a&\mathrm{i}\epsilon_e b&-\mathrm{i}\epsilon_e b
	\end{array}
\end{equation*}
Both signs are positive at $k=0$, so restoring the delta term gives one $q$ and three $-a$ for the pair $(+, +)$. Each ring term is a product of $L$ coefficients at the same label. With $\chi=\prod_e\epsilon_e$ the product of signs around the ring, summing the products gives
\begin{equation*}
	\begin{aligned}
		\Ptwo&=q^L+3(-a)^L+4a^L+4\chi b^L\big[\mathrm{i}^L+(-\mathrm{i})^L\big].
	\end{aligned}
\end{equation*}
The bracket is $2\cos(\pi L/2)$, which gives equation~\eqref{eq:signed} and vanishes for odd $L$. The squares in Fig.~\ref{fig:signs}a have disjoint bond sets, so each square's label can be summed independently as in Section~\ref{sec:bulk}. At $\theta=\pi/16$, $q=7/8$ and $a=b=1/8$. With $L=4$, the square factor is $(7^4+7+8\chi)/8^4$, or $151/256$ for $\chi=+1$ and $150/256$ for $\chi=-1$ (Supplementary Section S4.A).

Across the cut in Fig.~\ref{fig:signs}a, the shared spin is in $A$ and its two neighbors across the cut are in $B$. Label those neighbors $j=1, 2$ and their crossing-bond signs $\epsilon_j$. The commuting gates within $A$ and $B$ can be applied last. They are local unitaries on the two sides and preserve the cut entanglement. With those gates removed, only three spins evolve. The conditional states $\ket{b_\pm}$ of the neighbors correspond to the shared spin's $Z$ eigenvalues $\pm1$, so the three-spin state is
\begin{equation*}
	\begin{aligned}
		&\frac{\ket{0}\ket{b_+}+\ket{1}\ket{b_-}}{\sqrt{2}},\\
		&\ket{b_\pm}=\bigotimes_{j=1}^{2} e^{\mp\mathrm{i}\epsilon_j\theta Z_j}\ket{+}_j.
	\end{aligned}
\end{equation*}
Tracing out the neighbors gives the shared spin's density matrix $\rho$ in the $\ket{0}, \ket{1}$ basis. Its off-diagonal entries come from their overlap $c=\langle b_+|b_-\rangle$. Since $\langle+|Z_j|+\rangle=0$,
\begin{equation}
	\label{eq:m:cutoverlap}
	\begin{aligned}
		c&=\prod_{j=1}^2\langle+|e^{2\mathrm{i}\epsilon_j\theta Z_j}|+\rangle
		=\cos^2(2\theta),\\
		\rho&=\tfrac12\begin{pmatrix}1&c\\c&1\end{pmatrix},\qquad
		p_\pm=\tfrac12(1\pm c).
	\end{aligned}
\end{equation}
The eigenvalues $p_\pm$ are the Schmidt probabilities across the cut because all other spins are in product states after the local gates are removed. Each cosine is even in its bond sign, giving the coincident entropy curves of Fig.~\ref{fig:signs}c and equation~\eqref{eq:frustration} (Supplementary Section S4.B).

For the $J_1$--$J_2$ chains of equation~\eqref{eq:benchmarks}, write $H_{Z, \pm}$ for the dimensionless Hamiltonians with next-nearest-neighbor sign $\eta=\pm1$ and $\ket{\psi_\pm}$ for the states evolved from $\ket{+}^{\otimes N}$ at the same time. Let $G=\prod_{i\ \mathrm{even}}X_i$. With open ends or with even $N$ on a ring, nearest-neighbor bonds join sites of opposite parity and next-nearest-neighbor bonds join sites of the same parity. Thus $G$ reverses the nearest-neighbor bond signs and $H_{Z, -}=-GH_{Z, +}G$. Since $G$ fixes the initial state and $H_{Z, +}$ is real in the computational basis, $\ket{\psi_-}=G\ket{\psi_+}^*$, with the star denoting complex conjugation in that basis. Complex conjugation changes only the signs of Pauli strings, so it and the Clifford $G$ preserve the zero-field magic. On an odd ring the closing nearest-neighbor bond joins sites of the same parity, and the equality can fail (Supplementary Section S4.C).

\subsection{Computing the weak-field coefficients}
\label{meth:fields}
Use the finite bond set $E$ of Section~\ref{sec:fields}, with distinct bonds of magnitude $J$ between different spins and a uniform field $h$ along $x$. Write $\tau=Jt$, $\lambda=h/J$ and $\tau_0=\pi/4$. For a pure stabilizer input $\ket{s}$, compare observation times $\tau=\tau_0+\beta\lambda$ with fixed real $\beta$ as $\lambda\to0$ at fixed $N$. Undoing the fixed zero-field Clifford $U_0(\tau_0)=e^{-\mathrm{i}\tau_0 H_Z}$ leaves the first-order state change $-\mathrm{i}\lambda A\ket{s}$ with $A=K+\beta H_Z$ from equation~\eqref{eq:field}. A field flip can enter a configuration absent in $\ket{s}$, so the integral for $K$ uses the full $H_Z$ (Supplementary Section S5.A). Here $\langle\cdot\rangle_s$ and $\Var_s$ denote expectation and variance in $\ket{s}$. Projecting away the component parallel to $\ket{s}$ leaves $-\mathrm{i}\lambda(A-\langle A\rangle_s)\ket{s}$. Its squared norm gives the leading probability outside $\ket{s}$, $p=\lambda^2\Var_s A+O_N(\lambda^3)$.

To see the factor $4/\ln2$ in equation~\eqref{eq:field}, map the reference state to $\ket{0}^{\otimes N}$ by a Clifford. For a diagonal string $P$, let $r_P$ be the probability of its $-1$ outcome. In equation~\eqref{eq:measure}, $\langle P\rangle^4=(1-2r_P)^4=1-8r_P+O(r_P^2)$. Each nonzero configuration contributes to half of the $2^N$ values of $r_P$, since adding or removing $Z$ on a bit equal to $1$ reverses the eigenvalue there. The average $r_P$ is therefore $p/2$. For a string that flips a bit, the reference-state matrix element vanishes and the cross terms with the orthogonal component give an expectation of order $\sqrt p$ or smaller. Its fourth power is $O(p^2)$. The normalized sum gives $\Ptwo=1-4p+O_N(p^2)$ and $M_2=4p/\ln2+O_N(p^2)$, in agreement with Ref.~\cite{JhaGadge2026}.

The time shift that minimizes the leading magic follows from the variance in equation~\eqref{eq:field}. Let $v_K=\Var_s K$, $v_H=\Var_s H_Z$ and $\gamma=\operatorname{Re}\langle H_ZK\rangle_s-\langle H_Z\rangle_s\langle K\rangle_s$. The real part enters because the cross term contains both operator orders. For $v_H>0$, the shift coefficient $\beta_*$ and minimum variance $v_{\min}$ follow by minimizing the quadratic
\begin{equation}
	\label{eq:m:optimization}
	\begin{aligned}
		\Var_s(K+\beta H_Z)&=v_K+2\beta\gamma+\beta^2v_H,\\
		\beta_*&=-\gamma/v_H,\qquad v_{\min}=v_K-\gamma^2/v_H.
	\end{aligned}
\end{equation}
If $v_H=0$, then $\ket{s}$ is an eigenstate of $H_Z$ and $\gamma=0$. The variance is $v_K$ for every $\beta$, so $v_{\min}=v_K$. In either case, the quadratic magic coefficient at the minimum of the variance is $4v_{\min}/\ln2$.

Now take $\ket{s}=\ket{+}^{\otimes N}$. For a set of spins $F$, write $Z_F=\prod_{j\in F}Z_j$. The states $Z_F\ket{s}$ form an orthonormal basis labeled by the set of spins flipped in the $X$ basis. Let $\mathcal N_i$ be the set of neighbors of $i$, $d_i=|\mathcal N_i|$ and $\epsilon_{ij}$ the sign of bond $\{i, j\}$. In the integrand for $K$, a bond attached to $i$ anticommutes with $X_i$, so conjugation by that bond doubles its rotation angle on the left of $X_i$. All other bonds cancel because they commute with $X_i$. Using $X_i\ket{s}=\ket{s}$ gives
\begin{equation*}
	\begin{aligned}
		&U_0(u)^\dagger X_i U_0(u)\ket{s}\\
		&\quad=\prod_{j\in\mathcal N_i}
		\bigl[\cos(2u)I+\mathrm{i}\epsilon_{ij}\sin(2u)Z_iZ_j\bigr]\ket{s}.
	\end{aligned}
\end{equation*}

Choose the sine factors for a subset $T\subseteq\mathcal N_i$. Each chosen factor flips its neighbor and spin $i$. Since $Z_i^2=I$, the resulting flip set $F(i, T)$ is $T$ for even $|T|$ and $T\cup\{i\}$ for odd $|T|$. Let $I_{d, k}$ be the time integral for $k$ sine factors among $d$ bonds, with $u$ the dimensionless time in equation~\eqref{eq:field}. Write $c_F$ for the amplitude of $Z_F\ket{s}$ in $K\ket{s}$, and $m=|E|$ for the number of bonds. Then
\begin{equation}
	\label{eq:m:star}
	\begin{aligned}
		I_{d, k}&=\int_0^{\pi/4}\cos^{d-k}(2u)\sin^k(2u)\,du,\\
		c_F&=\sum_{i, T:F(i, T)=F}\mathrm{i}^{|T|}
		I_{d_i, |T|}\prod_{j\in T}\epsilon_{ij},\\
		v_K&=\sum_{F\ne\varnothing}|c_F|^2,\qquad v_H=m.
	\end{aligned}
\end{equation}
The sum for $c_F$ runs over every site $i$ and its choices of $T$ that give $F$. All these amplitudes add before squaring. The empty set contributes $\langle K\rangle_s$, which the variance removes. Each bond in $H_Z$ flips a distinct pair with amplitude $\epsilon_{ij}$. Hence $\langle H_Z\rangle_s=0$ and $v_H=m$.

Consider a pair $\{i, j\}$ joined by a bond. A single sine at either endpoint gives an imaginary amplitude. Choosing both endpoints at a common neighbor $\ell$ uses two sine factors and flips $\ell$ twice. The two factors of $\mathrm{i}$ give the minus sign in the real contribution,
\begin{equation*}
	\begin{aligned}
		c_{\{i, j\}}&=\mathrm{i}\epsilon_{ij}(I_{d_i, 1}+I_{d_j, 1})\\
		&\quad-\sum_{\ell\in\mathcal N_i\cap\mathcal N_j}
		\epsilon_{i\ell}\epsilon_{j\ell}I_{d_\ell, 2}.
	\end{aligned}
\end{equation*}
Only bond pairs enter the covariance with $H_Z$. All nonempty flip sets still contribute to $v_K$ when their amplitudes are nonzero. Multiplication by $\epsilon_{ij}$ completes the triangle sign product $\chi_{ijk}=\epsilon_{ij}\epsilon_{jk}\epsilon_{ki}$ when the common neighbor is $k$. Grouping the three choices of common neighbor for each triangle gives
\begin{equation}
	\label{eq:m:trianglecovariance}
	\begin{aligned}
		\gamma&=\sum_{\{i, j\}\in E}\epsilon_{ij}\operatorname{Re}c_{\{i, j\}}\\
		&=-\sum_{\triangle(i, j, k)}\chi_{ijk}
		\bigl(I_{d_i, 2}+I_{d_j, 2}+I_{d_k, 2}\bigr),
	\end{aligned}
\end{equation}
where each triangle is counted once. For $m>0$, $\beta_*=-\gamma/m$ gives equation~\eqref{eq:trianglelaw}.

Substituting $\cos(2u)$ as the integration variable gives $I_{d, 1}=1/(2d)$ for $d\ge1$. A real time shift adds only $\beta\epsilon_{ij}$ to the bond-pair amplitude. Its imaginary part survives, so for $m>0$ the leading coefficient after the optimal shift obeys
\begin{equation}
	\label{eq:m:positivebound}
	\frac4{\ln2}v_{\min}\ge
	\frac1{\ln2}\sum_{\{i, j\}\in E}
	\left(\frac1{d_i}+\frac1{d_j}\right)^2>0.
\end{equation}

On the triangle in Fig.~\ref{fig:schematic}c, $I_{2, 1}=1/4$ and $I_{2, 2}=\pi/8$. The shift $\beta_*=\chi_{ijk}\pi/8$ cancels the real part of all three pair amplitudes, leaving $\mathrm{i}\epsilon_{ij}/2$ on each bond. The three pairs exhaust the nonempty flip sets, so $v_{\min}=3/4$ and the local minimum of $M_2$ has leading term $3\lambda^2/\ln2$ for either sign product. On a finite graph, use its actual neighbor sets. These account for open ends and for additional triangles that can occur in short periodic chains. Supplementary Section S5 gives the explicit finite-size and lattice evaluations.

\subsection{The quartic response and vanishing Fisher information}
\label{meth:quartic}

Take the bond set $E$ of Section~\ref{sec:fields}, with $m=|E|$ bonds of strength $+J$ and four distinct neighbors per spin. The initial state $\ket{s}=\ket{0}^{\otimes N}$ has eigenvalue $m$ under the dimensionless bond Hamiltonian $H_Z$. Flipping one spin reverses four bond eigenvalues from $+1$ to $-1$, lowering this energy by $8$. In the integrand of equation~\eqref{eq:field}, $U_0(u)$ supplies the phase before a flip and $U_0(u)^\dagger$ supplies the opposite phase after it. Their product is $e^{\mathrm{i}\Delta E u}$, where $u$ is dimensionless time and $\Delta E$ is the change in the eigenvalue of $H_Z$. By $\tau_0=\pi/4$, the single-flip phase $e^{-8\mathrm{i}u}$ has completed one turn, so its time integral vanishes (Supplementary Fig.~S3a). Thus $K\ket{s}=0$.

At second order, let $u$ and $v$ be the times of the first and second flips, with $0<u<v<\tau_0$. If the flipped spins are nonadjacent, each flip lowers the energy by $8$. The two orders give the same integrand $e^{-8\mathrm{i}v}e^{-8\mathrm{i}u}$. Their integrals add to the square of the vanishing single-flip integral. If the spins are adjacent, their common bond has both ends flipped and keeps its eigenvalue. The six bonds to unflipped spins lower the final energy to $m-12$, so the second step has a gap of $-4$ (Supplementary Fig.~S3b).

Let $a_{ij}^{(2)}$ be the term of order $\lambda^2$ in the amplitude for flipping neighbors $i$ and $j$, after factoring out the zero-field phase $e^{-\mathrm{i}m\tau_0}$ of $\ket{s}$. Either spin can flip first, and each path has two factors of $-\mathrm{i}\lambda$. Restoring the final bond evolution gives $e^{12\mathrm{i}\tau_0}$ relative to the factored phase. The two paths therefore give
\begin{equation}
	\label{eq:m:dyson}
	\begin{aligned}
		a_{ij}^{(2)}
		&=-2\lambda^2e^{12\mathrm{i}\tau_0}
		\int_0^{\tau_0}dv\int_0^vdu\,
		e^{-4\mathrm{i}v}e^{-8\mathrm{i}u}\\
		&=\frac{-2\lambda^2e^{12\mathrm{i}\tau_0}}{8\mathrm{i}}
		\int_0^{\tau_0}\big(e^{-4\mathrm{i}v}-e^{-12\mathrm{i}v}\big)\,dv\\
		&=-\lambda^2/12.
	\end{aligned}
\end{equation}
The last line uses $e^{12\mathrm{i}\tau_0}=-1$ and the integral $-\mathrm{i}/3$ in the preceding line. Flipping the same spin twice returns the state to $\ket{s}$, so only the $m$ orthogonal adjacent-pair states contribute to the leading probability $p$ outside $\ket{s}$. Conjugation by $\prod_iZ_i$ reverses $\lambda$ and fixes $\ket{s}$. This Clifford preserves $p$ and $M_2$ at fixed time, so their expansions have only even powers of $\lambda$. Squaring the pair amplitudes gives $p=m\lambda^4/144+O_N(\lambda^6)$. Using $M_2=4p/\ln2+O_N(p^2)$ from Methods Sec.~\ref{meth:fields} and counting each bond twice among the $4N$ bond ends gives equation~\eqref{eq:quartic}, the quartic curve in Fig.~\ref{fig:response}a (right).

Write $\ket{\psi}=\ket{\psi(\tau, \lambda)}$ for the evolved state and take the derivative $\partial_\lambda$ at fixed $\tau$ and $J$. The pure-state quantum Fisher information for $\lambda=h/J$ is four times the squared norm of the derivative perpendicular to the state~\cite{BraunsteinCaves1994},
\begin{equation}
	\label{eq:m:fisher}
	F_Q^{(\lambda)}
	=4\left(\langle\partial_\lambda\psi|\partial_\lambda\psi\rangle
	-|\langle\psi|\partial_\lambda\psi\rangle|^2\right).
\end{equation}
At $\tau=\tau_0$ and $\lambda=0$, undoing the fixed Clifford $U_0(\tau_0)$ leaves the derivative $-\mathrm{i}K\ket{s}$, as in the first-order calculation for equation~\eqref{eq:field} with $\beta=0$. Substituting gives $F_Q^{(\lambda)}=4\Var_s K=0$ because $K\ket{s}=0$.

The open $J_1$--$J_2$ chain with $J_1=J_2=J$ and $N\ge4$ has two spins with two neighbors and two with three. The gaps $-4$ and $-6$ at these sites give nonzero single-flip integrals and a size-independent quadratic coefficient (Supplementary Section S6.B). Both this result and the extensive quartic coefficient of the periodic chain are expansions at fixed $N$. Taking the large-size limit first requires separate control of the remainders as $N$ grows. Supplementary Section S6 gives the full path expansion and examples with other initial states.

\subsection{Independent checks and numerical comparisons}
\label{meth:validation}
For small systems we checked equation~\eqref{eq:measure} on the evolved state vector. The unnormalized binary Fourier transform of $\psi_x^*\psi_{x\oplus p}$ over $x$ gives $\langle Z^q X^p\rangle$ for fixed flip bits $p$ and all sign bits $q$ (Methods Sec.~\ref{meth:weights})~\cite{SierantEtAlStateVectors2026, HuangEtAlXor2026}. The checks cover random product and stabilizer inputs through four spins, chains and ladders with unequal angles and open or periodic boundaries through eight spins, and the signed seven-spin system in Fig.~\ref{fig:signs}a. For that cut the reduced-state eigenvalues matched equation~\eqref{eq:m:cutoverlap}.

We applied the exponential of the sparse matrix $-\mathrm{i}\tau(H_Z+\lambda V_X)$ to the initial vector to check nine quadratic cases from $\ket{+}^{\otimes N}$ ($N\le9$) at $\tau_0$ and $\tau_0+\beta_*\lambda$. We averaged $M_2/\lambda^2$ at opposite fields with magnitudes $0.005$, $0.01$ and $0.02$, then took the intercept of the quadratic interpolant in $\lambda^2$. At $\tau_0$ we likewise extrapolated $M_2/\lambda^4$ and the phase-adjusted pair amplitudes of equation~\eqref{eq:m:dyson} divided by $\lambda^2$ from $\lambda=0.025$, $0.05$ and $0.1$. These quartic checks started from $\ket{0}^{\otimes N}$ on the complete five-spin graph and periodic six- and eight-spin $J_1$--$J_2$ chains with positive bonds. All extrapolations agreed with the analytical limits within $2\times10^{-6}$, and direct integration of the single-flip phases reproduced the amplitudes in equation~\eqref{eq:m:star} within $2\times10^{-12}$.

The matrix product state (MPS) points in Figs.~\ref{fig:bulk}c, d and \ref{fig:response} use $N=64$ spins, or $32$ rungs for the ladder, with the open and periodic bonds of equation~\eqref{eq:benchmarks}. The periodic-boundary runs use Julia 1.11.3 with ITensors.jl 0.9.18 and ITensorMPS.jl 0.3.26, and the open-boundary runs use Julia 1.13.4 with ITensors.jl 0.9.32 and ITensorMPS.jl 0.4.2~\cite{Fishman2022Aug}. The two spins of a rung sit next to each other in the MPS, and periodic systems use the folded site order $1,N,2,N-1,\ldots$, applied to whole rungs in the ladder. Starting at $\tau=0$, each second-order step places a field half step on either side of the bond evolution,
\begin{equation*}
	e^{-\mathrm{i}\lambda\Delta\tau V_X/2}
	e^{-\mathrm{i}\Delta\tau H_Z}
	e^{-\mathrm{i}\lambda\Delta\tau V_X/2}.
\end{equation*}
The bond layer is a product of two-site $ZZ$ gates, so at zero field it is exact before compression. With open ends we combined three such steps of lengths $w\Delta\tau$, $(1-2w)\Delta\tau$ and $w\Delta\tau$, with $w=1/(2-2^{1/3})$, into a fourth-order step and used $\Delta\tau\le0.01$, a bond-dimension cap of $256$ and a truncation cutoff of $10^{-12}$. With periodic ends we used single second-order steps with $\Delta\tau\le\pi/320$, which is $80$ steps up to $\tau_0$, the same cap and a cutoff of $10^{-10}$, lowered to $10^{-13}$ for the single-time runs at $\lambda\ge0.15$.

At zero field we evaluated $M_2$ at the $21$ times $k\tau_0/20$ with $k=0,\ldots,20$. Each scan near the revival has the $41$ times $\tau_0+0.002k$ with $k=-20,\ldots,20$, except the periodic ladder scans at $\lambda=0.1$ and $-0.1$, which stop at $k=18$ and $k=19$. We scanned $\lambda=0.01$, $0.025$, $0.035$, $0.05$, $0.07$, $0.08$ and $0.1$ for both chain signs and for the ladder, and $\lambda=-0.025$, $-0.05$ and $-0.1$ to check field reversal. The responses at $\tau_0$ come from these scans and from single-time runs at larger fields, up to $\lambda=0.4$ for the periodic chain and $0.2$ for the periodic ladder. From $\ket{0}^{\otimes N}$ the figure starts at $\lambda=0.1$, since at smaller fields the cutoff of $10^{-10}$ reduced the state to bond dimension one.

With open ends, $M_2$ follows deterministically from the replica contraction of the fourth Pauli moment, which starts from the MPS whose entries are the expectations of all Pauli  strings~\cite{Tarabunga2024}. 
This Pauli-basis MPS and the replica contraction were capped at bond dimension $1024$ with a cutoff of $10^{-12}$. 
With periodic ends we drew Pauli strings $P$ with probability $2^{-N}|\langle P\rangle|^2$ by perfect sampling of the right-canonical MPS in double precision~\cite{LamiCollura2023}. For $n_s$ sampled strings let $Q_a=|\langle P_a\rangle|^2$. Their mean $\bar Q$ estimates $\Ptwo$, giving $-\log_2\bar Q$ as the estimate of $M_2$. The plotted bars use the first-order standard-error estimate $s_Q/(\bar Q\ln2\sqrt{n_s})$, where $s_Q$ is the sample standard deviation of the $Q_a$. A few periodic points in Fig.~\ref{fig:bulk}c and d lie two to four of these standard errors from the exact curves, so the estimate can understate the sampling uncertainty. We used $n_s=8\times10^5$ strings per time at zero field, in the scans at $|\lambda|=0.025$ and $0.05$, and from $\ket{0}^{\otimes N}$ up to $\lambda=0.1$. The scans at $|\lambda|=0.1$ used $8\times10^5$ or $5\times10^5$, and all other runs used $5\times10^5$. These errors describe sampling only and leave out evolution and truncation.

For each scan we fitted $a+b(\tau-\tau_0)+c(\tau-\tau_0)^2$ to at most $11$ consecutive times around the lowest value and took $\delta\tau=-b/(2c)$. Periodic fits weight the squared residuals by the inverse point variances, while open fits are unweighted. The error of $\delta\tau$ combines in quadrature the standard deviation of the leave-one-out refits and the root-mean-square standard error divided by $2c$ and by the width of the fit window. For the chain we plot the half-difference and mean of the displacements $\delta\tau_\pm$ at $\eta=\pm1$, with errors combined in quadrature and divided by two. Flipping every other spin and complex conjugating relates $\delta\tau_+(\lambda)$ to $\delta\tau_-(-\lambda)$ (Supplementary Section S5.E). The half-difference changes sign with the field and is compared with $\beta_*\lambda$ for $\eta=+1$. The mean and the ladder displacement are unchanged under field reversal (Sec.~\ref{sec:initialstates}).

We checked the sampling against direct Pauli sums from exact diagonalization for small systems, and the replica contraction against exact diagonalization and the zero-field transfer matrices. At zero field and $N=64$, the sampled periodic values differ from the transfer-matrix results by $0.37\%$ on average and at most $1.65\%$ for the chain, and by $0.17\%$ and $1.19\%$ for the ladder, leaving out the zeros at $\tau=0$ and $\tau_0$. In the periodic chain the runs from $\ket{+}^{\otimes N}$ at $\lambda=0.3$, $0.35$ and $0.4$ reached the bond-dimension cap.

\end{document}


\lefthyphenmin=2
\righthyphenmin=3
\setcounter{secnumdepth}{2}
\renewcommand{\thesection}{S\arabic{section}}
\renewcommand{\thesubsection}{\thesection.\Alph{subsection}}
\renewcommand{\theequation}{S\arabic{equation}}
\renewcommand{\thefigure}{S\arabic{figure}}
\renewcommand{\thetable}{S\arabic{table}}
\newcommand\kg[1]{ {\color{red} #1} } 

\title{Supplementary information for\\``The Interaction Geometry of Many-Body Quantum Magic''}

\author{Karun Gadge}
\email{k.gadge@rptu.de}
\affiliation{Physics Department and Research Center OPTIMAS, RPTU University Kaiserslautern-Landau, 67663 Kaiserslautern, Germany}
\author{Rishabh Jha}
\email{rishabh.jha@usc.edu}
\affiliation{Department of Physics and Astronomy, University of Southern California, Los Angeles, CA 90089-0484, USA}
\maketitle
\onecolumngrid
\raggedbottom

This Supplement derives the zero-field formulas and works through the graph and preparation examples. The weak-field expansions are taken at fixed system size.

\tableofcontents

\section{From amplitudes to the product-state formula}
\label{sec:s:weights}

We prepare the spins independently and ask how the phases added by the interactions affect the state. We will express the measure in equation~\eqref{eq:s:purity_normalization} as a sum with one weight per spin and one per interaction. This tells us which details of the preparation and evolution enter the result.

Each spin is a two-level system, or qubit. Its basis states are $\ket0$ and $\ket1$, labeled by the bit $b=0, 1$. For $N$ spins the computational basis consists of the product states $\ket{x}=\ket{x_1\cdots x_N}$ for bit strings $x=(x_1, \ldots, x_N)$ written as columns. The bra $\langle x|$ is the conjugate transpose of $\ket{x}$. Superscript $T$ denotes transpose, $\dagger$ denotes the adjoint (conjugate transpose), and a star denotes complex conjugation of a scalar. Write $\mathbb F_2=\{0, 1\}$ for the bits with arithmetic modulo two and $\mathbb F_2^d$ for the strings of length $d$. The symbol $\oplus$ adds bits or strings modulo two and $\bigoplus$ adds several of them.

With $\mathrm{i}^2=-1$, the single-spin Pauli operators are $X$, which flips $\ket b$ to $\ket{b\oplus1}$, $Z$, which multiplies it by $(-1)^b$, and $Y=\mathrm{i}XZ$. Write $I$ for the identity. The symbols $\otimes$ and $\bigotimes$ join factors on separate spins, and a tensor power repeats the same factor. A Pauli string $P$ is a tensor product of $N$ factors in $\{I, X, Y, Z\}$. A subscript $i=1, \ldots, N$ places an operator on spin $i$ with identity on the other spins. The same symbol $I$ denotes the identity on the full register when an expression acts on all spins. The binary dot product of any two equally long strings counts their common ones modulo two. For columns $s=(s_1, \ldots, s_N)$ and $x$ it is $s\cdot x=\sum_i s_i x_i\pmod2$. Write $Z^s$ for the product of the $Z_i$ with $s_i=1$. Its sign on $\ket x$ is determined by this dot product,
\begin{equation}
	\label{eq:s:binary_action}
	Z^s=\prod_{i=1}^N Z_i^{s_i}, \qquad Z^s\ket x=(-1)^{s\cdot x}\ket x.
\end{equation}
Equation~\eqref{eq:s:binary_action} gives the sign of every interaction on a given basis state. For the $m$ interactions of main-text equation~(1), the index $a=1, \ldots, m$ labels the term and $s_a$ is its support column, recording where the term acts. Its entry $s_{ia}$ equals one if term $a$ contains $Z_i$ and zero otherwise. We call a one-spin term a field and a term on two spins a bond. Set the reduced Planck constant $\hbar$ to one. For real coupling $J_a(t)$ at time $t$, write $H(t)$ for the Hamiltonian, $\theta_a(t)$ for the angle accumulated from time $0$ to $t$, and $U(t)$ for the time-evolution operator. With $u$ the time in the integral, these are
\begin{equation}
	\label{eq:s:diagonal_evolution}
	H(t)=\sum_{a=1}^m J_a(t)Z^{s_a}, \qquad \theta_a(t)=\int_0^t J_a(u)\,du, \qquad U(t)=\prod_{a=1}^m e^{-\mathrm{i}\theta_a(t)Z^{s_a}}.
\end{equation}
Each interaction is diagonal because it multiplies a basis state by a scalar. The terms commute, so equation~\eqref{eq:s:diagonal_evolution} contains the whole time dependence in the angles, even for unequal, negative and time-dependent couplings. A zero support gives the identity, and repeated supports can be merged by adding their angles.

Write $\rho=\ket\psi\langle\psi|$ for the density matrix of a pure state $\ket\psi$. The trace $\operatorname{Tr}$ sums a matrix's diagonal entries. For any operator $O$, its expectation in $\ket\psi$ is $\langle O\rangle=\operatorname{Tr}(\rho O)$. Write $\delta_{A, B}$ for one if its two indices $A$ and $B$ are equal and zero otherwise. For Pauli strings $P$ and $Q$, the trace of $PQ$ is zero for distinct strings. The $4^N$ strings are therefore linearly independent and form a basis for the $2^N\times2^N$ matrices, which have $4^N$ entries. Writing $\rho=\sum_P c_P P$, multiplying by $Q$ and taking the trace gives $c_Q=2^{-N}\operatorname{Tr}(\rho Q)=2^{-N}\langle Q\rangle$. Then $\operatorname{Tr}\rho^2=2^{-N}\sum_P|\langle P\rangle|^2$, and $\operatorname{Tr}\rho^2=1$ fixes the sum of the squared expectations. The stabilizer purity $\Ptwo$ measures how concentrated those squared expectations are by summing their squares with the same normalization $2^{-N}$. The magic measure here is the second stabilizer R\'enyi entropy $M_2$, the negative base-two logarithm of $\Ptwo$, as in main-text equation~(2). The sum over $P$ runs over all Pauli strings on the state's spins.
\begin{equation}
	\label{eq:s:purity_normalization}
	\begin{aligned}
		\operatorname{Tr}(PQ)&=2^N\delta_{P, Q}, \qquad \rho=2^{-N}\sum_P\langle P\rangle P, \qquad \sum_P|\langle P\rangle|^2=2^N, \\
		\Ptwo(\psi)&=2^{-N}\sum_P|\langle P\rangle|^4, \qquad M_2(\psi)=-\log_2\Ptwo(\psi).
	\end{aligned}
\end{equation}
A pure stabilizer state is fixed by the eigenvalues of $N$ independent commuting Pauli strings. Independence means no nonempty subset multiplies to $\pm I$. The projector onto eigenvalue $\epsilon=\pm1$ of a Pauli string $P$ is $(I+\epsilon P)/2$. The product of the $N$ projectors onto the specified eigenvalues is $\rho$. Expanding it gives one term for each subset of the $N$ strings, namely the product of that subset with coefficient $\pm2^{-N}$. Independence makes these $2^N$ products distinct, since two subsets with the same product would leave a nonempty subset multiplying to $\pm I$. Comparing with $\rho=2^{-N}\sum_P\langle P\rangle P$ shows that exactly $2^N$ expectations equal $\pm1$ and all others vanish, so $\Ptwo=2^{-N}\cdot2^N=1$ and $M_2=0$ in equation~\eqref{eq:s:purity_normalization}. A unitary $W$ is Clifford if conjugation $P\mapsto WPW^\dagger$ permutes Pauli strings up to signs. This preserves $\Ptwo$, because the expectation of $P$ in $W\ket\psi$ is $\langle\psi|W^\dagger PW|\psi\rangle$, which is $\pm$ the expectation of another string in $\ket\psi$. The fourth powers in equation~\eqref{eq:s:purity_normalization} are therefore only reordered. For pure states $\ket\psi$ on $N$ spins and $\ket\varphi$ on $M$ spins, let $\langle P\rangle_\psi$ and $\langle Q\rangle_\varphi$ be expectations of strings acting on their respective spins. Their Pauli sums factorize,
\begin{equation}
	\label{eq:s:tensor_purity}
	\Ptwo(\psi\otimes\varphi)=2^{-(N+M)}\sum_{P, Q}|\langle P\rangle_\psi\langle Q\rangle_\varphi|^4=\Ptwo(\psi)\Ptwo(\varphi).
\end{equation}
By equation~\eqref{eq:s:tensor_purity}, a pure stabilizer qubit in a product state with the other spins contributes a factor of one. We use this in Section~\ref{sec:s:preparation} when some spins can be fixed by a Clifford change of coordinates.

\subsection{Amplitudes and the constraint on the four configurations}

To evaluate equation~\eqref{eq:s:purity_normalization}, we first find the evolved amplitudes and then use them to compute the Pauli expectations. Let $\pi_i(b)$ be the probability of bit $b$ at spin $i$ and $\phi_i$ the phase of its $\ket1$ amplitude relative to $\ket0$. If either amplitude vanishes, we can set $\phi_i=0$. Write $\ket{\psi_0}$ for the product input and $\pi(x)$ for the probability of configuration $x$,
\begin{equation}
	\label{eq:s:product_input}
	\ket{\psi_0}=\bigotimes_{i=1}^N\left[\sqrt{\pi_i(0)}\ket0+e^{\mathrm{i}\phi_i}\sqrt{\pi_i(1)}\ket1\right], \qquad \pi_i(0)+\pi_i(1)=1, \qquad \pi(x)=\prod_i\pi_i(x_i).
\end{equation}
Apply the evolution in equation~\eqref{eq:s:diagonal_evolution} to the input of equation~\eqref{eq:s:product_input}. On each configuration the rotations supply phases by equation~\eqref{eq:s:binary_action} and preserve $\pi(x)$. At the chosen time $t$ write $\theta_a=\theta_a(t)$ and $U=U(t)$ when the time is understood. The identity $e^{\mathrm{i}\phi_i x_i}=e^{\mathrm{i}\phi_i/2}e^{-\mathrm{i}(\phi_i/2)(-1)^{x_i}}$ isolates a global phase, a phase common to every configuration. We remove it by defining $\psi_x=e^{-\mathrm{i}\sum_i\phi_i/2}\langle x|U(t)|\psi_0\rangle$. Let $\Phi(x)$ denote the resulting phase angle in the convention $\psi_x=\sqrt{\pi(x)}e^{-\mathrm{i}\Phi(x)}$. It contains the phases from the interactions and the input,
\begin{equation}
	\label{eq:s:amplitude_phase}
	\psi_x=\sqrt{\pi(x)}e^{-\mathrm{i}\Phi(x)}, \qquad \Phi(x)=\sum_a\theta_a(-1)^{s_a\cdot x}+\frac12\sum_i\phi_i(-1)^{x_i}.
\end{equation}
A Pauli expectation compares amplitudes before and after the flips made by that Pauli string. At spin $i$, the bits $p_i$ and $q_i$ select $X_i$ and $Z_i$, respectively. A one includes its factor and a zero omits it. Collect the bits into the $N$-bit flip pattern $p=(p_i)$ and sign pattern $q=(q_i)$. For any binary column $s$, write $X^s=\prod_i X_i^{s_i}$, with $Z^s$ defined as in equation~\eqref{eq:s:binary_action}. In $Z^q X^p$ the flips act first. The pairs $(p_i, q_i)=(0, 0), (1, 0), (0, 1), (1, 1)$ give $I$, $X_i$, $Z_i$ and $Z_iX_i=\mathrm{i}Y_i$, respectively. Each replacement of a $Y_i$ by $Z_iX_i$ adds a phase of unit magnitude. Those phases drop out when taking absolute fourth powers. If $x$ is the configuration after the flip, then $Z^qX^p\ket{x\oplus p}=(-1)^{q\cdot x}\ket x$. Let $A_{pq}$ be the expectation of $Z^q X^p$ in the evolved state. Insert the amplitudes from equation~\eqref{eq:s:amplitude_phase} and sum over all $N$-bit strings $x$,
\begin{equation}
	\label{eq:s:pauli_amplitude}
	\begin{aligned}
		A_{pq}=\langle Z^qX^p\rangle
		&=\sum_x(-1)^{q\cdot x}\psi_x^*\psi_{x\oplus p}\\
		&=\sum_x(-1)^{q\cdot x}\sqrt{\pi(x)\pi(x\oplus p)}e^{\mathrm{i}[\Phi(x)-\Phi(x\oplus p)]}, \\
		\Ptwo&=2^{-N}\sum_{p, q\in\mathbb F_2^N}|A_{pq}|^4.
	\end{aligned}
\end{equation}
The fourth power in equation~\eqref{eq:s:pauli_amplitude} uses four factors of the same Pauli expectation, so all four share $p$ and $q$. For fixed $p$ and $q$ write $A=A_{pq}$. In $|A|^4=AA^*AA^*$, factor $r=1, \ldots, 4$ has its own $N$-bit configuration $x^{(r)}$ after the flip, with bit $x_i^{(r)}$ at spin $i$. Conjugation reverses the phase in factors $2$ and $4$, so $\epsilon_1=\epsilon_3=1$ and $\epsilon_2=\epsilon_4=-1$. Summing the fourth powers over $p$ and $q$ then gives
\begin{equation}
	\label{eq:s:four_copy_expansion}
	\begin{aligned}
		\Ptwo={}&2^{-N}\sum_{p, q}\sum_{x^{(1)}, \ldots, x^{(4)}}(-1)^{q\cdot(x^{(1)}\oplus x^{(2)}\oplus x^{(3)}\oplus x^{(4)})}\\
		&\times\prod_{r=1}^4\sqrt{\pi(x^{(r)})\pi(x^{(r)}\oplus p)}
		\exp\!\left\{\mathrm{i}\sum_{r=1}^4\epsilon_r[\Phi(x^{(r)})-\Phi(x^{(r)}\oplus p)]\right\}.
	\end{aligned}
\end{equation}
In equation~\eqref{eq:s:four_copy_expansion}, $q$ appears only in the first sign, so we can sum it before handling any phases. Set $y=x^{(1)}\oplus x^{(2)}\oplus x^{(3)}\oplus x^{(4)}$, with bit $y_i$ at spin $i$, and write $0$ for the all-zero string of the same length. At spin $i$, summing $q_i=0, 1$ adds the two signs $1$ and $(-1)^{y_i}$. They cancel when $y_i=1$ and add to two when $y_i=0$. Including the factor $2^{-N}$ gives
\begin{equation}
	\label{eq:s:sign_orthogonality}
	2^{-N}\sum_q(-1)^{q\cdot y}=\prod_{i=1}^N\frac{1+(-1)^{y_i}}2=\delta_{y, 0}.
\end{equation}
Equation~\eqref{eq:s:sign_orthogonality} keeps only $y=0$, which fixes $x^{(4)}=x^{(1)}\oplus x^{(2)}\oplus x^{(3)}$. The four-bit spin label $\sigma_i$ records all the bits still free at spin $i$, namely the flip bit and the three remaining configuration bits. To read those bits on the support of interaction $a$, add the spin labels there modulo two. The result is the four-bit interaction label $\eta_a$. An empty support gives the zero label $0000$.
\begin{equation}
	\label{eq:s:spin_interaction_labels}
	\sigma_i=(p_i, x_i^{(1)}, x_i^{(2)}, x_i^{(3)})\in\mathbb F_2^4, \qquad \eta_a=\bigoplus_{i:s_{ia}=1}\sigma_i.
\end{equation}

\subsection{Local phase and probability weights}

\begin{figure}[!hb]
	\centering
	\includegraphics[width=0.94\linewidth]{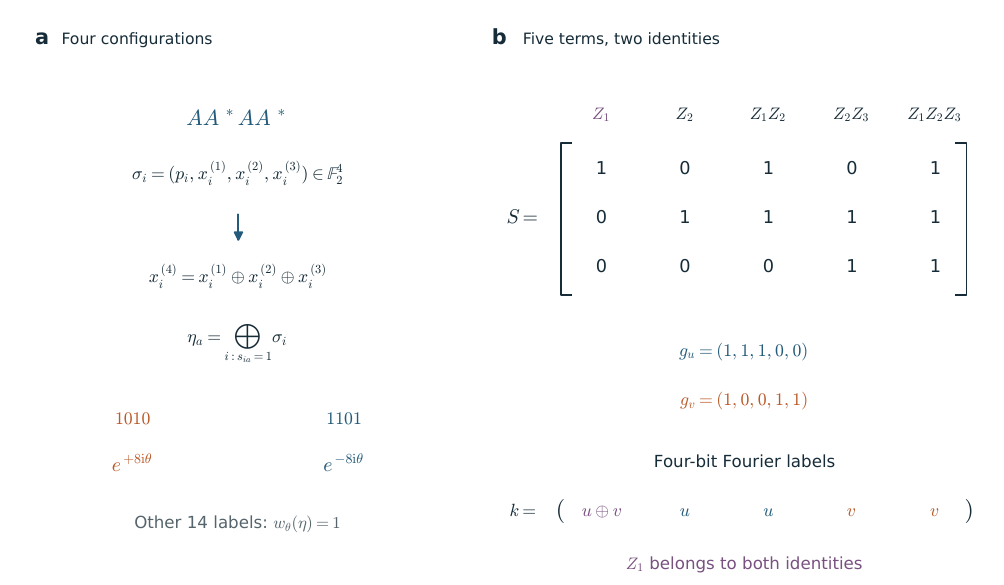}
	\caption{\textbf{Spin labels and shared interactions.} (a) For fixed flip pattern $p$ and sign pattern $q$, the expectation $A=A_{pq}$ contributes $AA^*AA^*$ in equation~\eqref{eq:s:four_copy_expansion}. Summing over $q$ fixes the fourth configuration bit. The flip bit and three free configuration bits form $\sigma_i$. Adding the $\sigma_i$ on a support gives $\eta_a$ (equation~\eqref{eq:s:spin_interaction_labels}). The two exceptional weights in equation~\eqref{eq:s:sixteen_weights} are $e^{8\mathrm{i}\theta}$ at $1010$ and $e^{-8\mathrm{i}\theta}$ at $1101$. (b) For the Hamiltonian in equation~\eqref{eq:s:five_model}, the triples marked by $g_u$ and $g_v$ each multiply to $I$ (equation~\eqref{eq:s:five_kernel}). Using both in the same selection cancels the shared term $Z_1$ there (purple). Thus $k=(u\oplus v, u, u, v, v)$. Equation~\eqref{eq:s:four_kernel_columns} shows one such choice.}
	\label{fig:s:relations}
\end{figure}

The labels in equation~\eqref{eq:s:spin_interaction_labels} let us treat probabilities and phases separately. The probabilities depend on the bits at each spin. The phase of an interaction depends on the parities on its support. In equation~\eqref{eq:s:amplitude_phase} interaction $a$ contributes $\Phi_a(x)=\theta_a(-1)^{s_a\cdot x}$. Write the four bits of its label as $\eta_a=(\alpha, \beta, \gamma, \delta)$. Here $\alpha=s_a\cdot p$ is the flip parity on its support, and $\beta$, $\gamma$ and $\delta$ are $s_a\cdot x^{(r)}$ for $r=1, 2, 3$, respectively. The fourth parity is $s_a\cdot x^{(4)}=\beta\oplus\gamma\oplus\delta$, since the fourth configuration is fixed by the first three. Write $w_\theta(\eta)$ for the phase weight at angle $\theta$ and four-bit label $\eta$. The four factors in equation~\eqref{eq:s:four_copy_expansion} give this weight at $\theta=\theta_a$ and $\eta=\eta_a$,
\begin{equation}
	\label{eq:s:interaction_exponent}
	\begin{aligned}
		\Phi_a(x)-\Phi_a(x\oplus p)&=\theta_a[1-(-1)^{s_a\cdot p}](-1)^{s_a\cdot x}, \\
		w_\theta(\alpha, \beta, \gamma, \delta)
		&=\exp\!\left\{\mathrm{i}\theta[1-(-1)^\alpha]
		\left[(-1)^\beta-(-1)^\gamma+(-1)^\delta-(-1)^{\beta\oplus\gamma\oplus\delta}\right]\right\}.
	\end{aligned}
\end{equation}
In equation~\eqref{eq:s:interaction_exponent}, an even number of flips on the support ($\alpha=0$) leaves the sign of the interaction unchanged, so its weight is one. For odd flips the first bracket gives two. The four configuration parities $(\beta, \gamma, \delta, \beta\oplus\gamma\oplus\delta)$ have even sum. The second bracket cancels except when the first and third parities agree and the second and fourth both have the opposite value. The parity patterns $(0, 1, 0, 1)$ and $(1, 0, 1, 0)$ give $+4$ and $-4$. For example, a bond between spins with labels $1000$ and $0010$ has $\eta_a=1010$ and weight $e^{8\mathrm{i}\theta_a}$. Thus only two of the sixteen weights can differ from one,
\begin{equation}
	\label{eq:s:sixteen_weights}
	\begin{array}{c|cccccccc}
		\eta&0000&0001&0010&0011&0100&0101&0110&0111\\ \hline
		w_\theta(\eta)&1&1&1&1&1&1&1&1\\
		\eta&1000&1001&1010&1011&1100&1101&1110&1111\\ \hline
		w_\theta(\eta)&1&1&e^{8\mathrm{i}\theta}&1&1&e^{-8\mathrm{i}\theta}&1&1
	\end{array}
\end{equation}
Figure~\ref{fig:s:relations}a shows how the spin and interaction labels lead to the two special entries of equation~\eqref{eq:s:sixteen_weights}. Panel b previews the five-term Hamiltonian of equation~\eqref{eq:s:five_model}. Its support matrix $S$ has entries $s_{ia}$, with spins in rows and interaction terms in columns. An interaction identity is a selection of terms whose product is $I$. The bit columns $g_u=11100$ and $g_v=10011$ use ones to mark the terms of two identities in the order shown. Section~\ref{sec:s:preparation} expands $w_{\theta_a}(\eta_a)$ as a sum of signs $(-1)^{k_a\cdot\eta_a}$ with coefficients indexed by the four-bit Fourier label $k_a$. Let $u$ and $v$ be four-bit strings. For each bit position $r=1, \ldots, 4$, form one selection. Add $g_u$ when bit $u_r=1$ and $g_v$ when bit $v_r=1$, with addition modulo two. Entry $a$ of that selection is bit $r$ of $k_a$. Here $k=(k_1, \ldots, k_5)$ lists the labels in column order.

The initial phase in equation~\eqref{eq:s:amplitude_phase} acts like a single-spin term at angle $\phi_i/2$, so it uses the same weight. For the magnitudes, factor $\pi(x)=\prod_i\pi_i(x_i)$ from equation~\eqref{eq:s:product_input} in each amplitude pair. This gives two square-root probability factors at each spin for each configuration. Let $v_i(\sigma_i)$ be their product at spin $i$.
\begin{equation}
	\label{eq:s:probability_weight}
	\begin{aligned}
		v_i(\sigma_i)&=\prod_{r=1}^4\sqrt{\pi_i(x_i^{(r)})\pi_i(x_i^{(r)}\oplus p_i)}\\
		&=\begin{cases}
			\displaystyle\prod_{r=1}^4\pi_i(x_i^{(r)}), &p_i=0, \\
			[\pi_i(0)\pi_i(1)]^2, &p_i=1,
		\end{cases}\qquad x_i^{(4)}=x_i^{(1)}\oplus x_i^{(2)}\oplus x_i^{(3)}.
	\end{aligned}
\end{equation}
With no flip the square root gives the probability of the same bit. With a flip it pairs the probabilities of opposite bits. Including the initial phase gives the spin weight $V_i(\sigma_i)=v_i(\sigma_i)w_{\phi_i/2}(\sigma_i)$. The sign constraint has removed the fourth configuration from equation~\eqref{eq:s:four_copy_expansion}, so each spin now supplies one $V_i$ and each interaction supplies one $w_{\theta_a}$. This gives main-text equation~(4),
\begin{equation}
	\label{eq:s:weighted_product}
	\boxed{\Ptwo=\sum_{\sigma_1, \ldots, \sigma_N\in\mathbb F_2^4}\prod_{i=1}^N\left[v_i(\sigma_i)w_{\phi_i/2}(\sigma_i)\right]\prod_{a=1}^m w_{\theta_a}\!\left(\bigoplus_{i:s_{ia}=1}\sigma_i\right).}
\end{equation}
The product sum in equation~\eqref{eq:s:weighted_product} equals the real, positive fourth moment of the Pauli expectations. With the state $\ket+=(\ket0+\ket1)/\sqrt2$ on every spin, the spin weights simplify. This state obeys $X\ket+=\ket+$, so spin along $+x$ means preparing $\ket+$. Its two bit values have probability $1/2$ each and $\phi_i=0$. Equation~\eqref{eq:s:probability_weight} gives $v_i=(1/2)^4=1/16$, and the phase weight at zero angle is one, so $V_i=1/16$. The spin labels can then be averaged uniformly. This is the starting point of Section~\ref{sec:s:preparation},
\begin{equation}
	\label{eq:s:uniform_weights}
\boxed{	\Ptwo=16^{-N}\sum_{\sigma_1, \ldots, \sigma_N\in\mathbb F_2^4}\prod_a w_{\theta_a}(\eta_a), \qquad \ket{\psi_0}=\ket{+}^{\otimes N}}.
\end{equation}

\subsection{Checks for one spin and for one bond}

A single rotation lets us check the signs and normalization against the Pauli expectations directly. For one spin, drop the spin index on its bit probabilities $\pi(b)$ and relative phase $\phi$. Let $z=\pi(0)-\pi(1)$ be the initial $Z$ expectation, and use $r=2\sqrt{\pi(0)\pi(1)}=\sqrt{1-z^2}$ for the nonnegative length of its pair of $X$ and $Y$ expectations. The rotation $e^{-\mathrm{i}\theta Z}$ changes the relative phase to $\phi+2\theta$. Substituting the expectations into equation~\eqref{eq:s:purity_normalization} gives
\begin{equation}
	\label{eq:s:one_spin_check}
	\begin{aligned}
		(\langle X\rangle, \langle Y\rangle, \langle Z\rangle)&=(r\cos(\phi+2\theta), r\sin(\phi+2\theta), z), \\
		\Ptwo&=\frac12\left\{1+z^4+r^4\left[\cos^4(\phi+2\theta)+\sin^4(\phi+2\theta)\right]\right\}.
	\end{aligned}
\end{equation}
For $\ket+$, set $z=0$, $r=1$ and $\phi=0$ in equation~\eqref{eq:s:one_spin_check}. With $\cos^4(2\theta)+\sin^4(2\theta)=1-2\cos^2(2\theta)\sin^2(2\theta)=1-\frac12\sin^2(4\theta)$, this gives $\Ptwo=1-\frac14\sin^2(4\theta)$. It agrees with equation~\eqref{eq:s:uniform_weights} at $N=m=1$, where that equation averages the sixteen entries in equation~\eqref{eq:s:sixteen_weights}. Denote this one-rotation purity by $q(\theta)$, with the angle argument distinguishing it from the sign pattern $q$ in the Pauli sum,
\begin{equation}
	\label{eq:s:q_definition}
	q(\theta)=\frac{14+e^{8\mathrm{i}\theta}+e^{-8\mathrm{i}\theta}}{16}=1-\frac14\sin^2(4\theta).
\end{equation}
For two $\ket+$ spins under a bond $Z_1 Z_2$ at angle $\theta$, equation~\eqref{eq:s:uniform_weights} uses just the parity label of the pair. At each fixed $\sigma_1$, the map $\sigma_2\mapsto\sigma_1\oplus\sigma_2$ permutes the sixteen labels. Thus the bond gives the same average as the single-spin rotation,
\begin{equation}
	\label{eq:s:one_bond_uniform}
	\Ptwo=16^{-2}\sum_{\sigma_1, \sigma_2}w_\theta(\sigma_1\oplus\sigma_2)=16^{-2}\,16\sum_\eta w_\theta(\eta)=q(\theta).
\end{equation}
Equation~\eqref{eq:s:one_bond_uniform} checks the meaning of the uniform average. In both cases one interaction samples all sixteen labels equally and gives $q(\theta)$. The bond can also entangle the spins, so their joint state need not factorize.

Unequal bit probabilities let us test the preparation weights as well as the phases. Take two input spins $a_i\ket0+b_i\ket1$ with real $a_i, b_i$ and $a_i^2+b_i^2=1$. Their initial $Z$ and $X$ expectations are $z_i=a_i^2-b_i^2$ and $r_i=2a_i b_i$. Here $r_i$ has the sign of the $X$ expectation. For a bond of angle $\theta$ write $U=e^{-\mathrm{i}\theta Z_1Z_2}$, $c=\cos(2\theta)$ and $s=\sin(2\theta)$. In a two-letter Pauli string such as $ZI$, the first operator acts on spin $1$ and the second on spin $2$. The sixteen expectations after applying $U$ are
\begin{equation}
	\label{eq:s:biased_bond_moments}
	\begin{array}{c|c}
		\text{Pauli strings}&\text{expectations in the same order}\\ \hline
		II, \ ZI, \ IZ, \ ZZ&1, \ z_1, \ z_2, \ z_1z_2\\
		XX, \ XY, \ YX, \ YY&r_1r_2, \ 0, \ 0, \ 0\\
		XI, \ YI, \ XZ, \ YZ&cr_1, \ sr_1z_2, \ cr_1z_2, \ sr_1\\
		IX, \ IY, \ ZX, \ ZY&cr_2, \ sz_1r_2, \ cz_1r_2, \ sr_2
	\end{array}
\end{equation}
The strings in the first two rows of equation~\eqref{eq:s:biased_bond_moments} commute with $Z_1Z_2$, so they keep their initial product values, with $\langle Y_i\rangle=0$ for real amplitudes. Each string $P$ in the last two rows anticommutes with $Z_1Z_2$, so $U^\dagger PU=PU^2=cP-\mathrm{i}sPZ_1Z_2$. For example, $Y_1Z_1=\mathrm{i}X_1$ gives $U^\dagger Y_1U=cY_1+sX_1Z_2$, the source of the positive sine terms in the third row. Write $\Ptwo(\theta)$ for the two-spin purity after the rotation. Taking the fourth moments in equation~\eqref{eq:s:purity_normalization} and using $c^4+s^4=1-\frac12\sin^2(4\theta)$ gives
\begin{equation}
	\label{eq:s:biased_bond_general}
	\begin{aligned}
		\Ptwo(\theta)={}&\frac14\left[(1+z_1^4)(1+z_2^4)+r_1^4r_2^4
		+(c^4+s^4)\{r_1^4(1+z_2^4)+r_2^4(1+z_1^4)\}\right]\\
		={}&\Ptwo(0)-\frac18\left[r_1^4(1+z_2^4)+r_2^4(1+z_1^4)\right]\sin^2(4\theta), \\
		\Ptwo(0)={}&\frac14(1+z_1^4+r_1^4)(1+z_2^4+r_2^4).
	\end{aligned}
\end{equation}
We can recover the same change from $\theta=0$ by using the weights in equation~\eqref{eq:s:weighted_product}. For real inputs, $\phi_i=0$ or $\pi$ gives $w_{\phi_i/2}(\sigma_i)=1$ for every label. At $p_i=0$, summing $v_i$ over its eight labels gives the probability that four independent bits drawn from $\pi_i$ have even parity. The sign $(-1)^b$ of a bit $b$ drawn from $\pi_i$ has mean $z_i$, so the even-parity probability is $(1+z_i^4)/2$ by equation~\eqref{eq:s:sign_orthogonality}. At $p_i=1$, each $v_i$ equals $r_i^4/16$ by equation~\eqref{eq:s:probability_weight}. The two exceptional bond labels in equation~\eqref{eq:s:sixteen_weights} require exactly one flipped spin. The label of the unflipped spin fixes that of the flipped spin through equation~\eqref{eq:s:spin_interaction_labels}. All other bond labels have weight one at every angle, so the change from $\theta=0$ comes only from the two exceptional bond labels, each adding $w_\theta(\eta)-1$ times its spin weights. With spin $1$ flipped, spin $1$ supplies $r_1^4/16$ and the eight unflipped labels of spin $2$ supply $(1+z_2^4)/2$. Adding the same term with the two spins exchanged gives the combined change,
\begin{equation*}
	\Ptwo(\theta)-\Ptwo(0)=\frac{r_1^4(1+z_2^4)+r_2^4(1+z_1^4)}{32}\left(e^{8\mathrm{i}\theta}+e^{-8\mathrm{i}\theta}-2\right).
\end{equation*}
This is the change in equation~\eqref{eq:s:biased_bond_general} since the parentheses equal $-4\sin^2(4\theta)$.

If both spins start in $\cos(\pi/8)\ket0+\sin(\pi/8)\ket1$, then $z_i^4=r_i^4=1/4$. Equation~\eqref{eq:s:biased_bond_general} reduces to
\begin{equation}
	\label{eq:s:biased_bond_example}
	\Ptwo(\theta)=\frac9{16}-\frac5{64}\sin^2(4\theta).
\end{equation}
Each spin starts with stabilizer purity $3/4$ by equation~\eqref{eq:s:one_spin_check}. Their purities multiply to $9/16$ by equation~\eqref{eq:s:tensor_purity}, and equation~\eqref{eq:s:biased_bond_example} gives $31/64$ at $\theta=\pi/8$. The preparation can also remove the bond's contribution to magic. For $\ket0^{\otimes N}$ only $\sigma_i=0000$ has nonzero weight in equation~\eqref{eq:s:probability_weight}. All interaction labels are zero, giving $\Ptwo=1$ in the product formula. The diagonal evolution adds only a common phase.

\subsection{Collective spins and diagonal circuit layers}

To use the product formula in equation~\eqref{eq:s:weighted_product} in another setting, identify the $Z$ products and their angles. The total spin along $z$ is $S_z=\frac12\sum_i Z_i$. A Hamiltonian $\kappa S_z^2$ with strength $\kappa$ is called one-axis twisting~\cite{KitagawaUeda1993}. Squaring $S_z$ gives one identity for each $Z_i^2$ and counts each pair of distinct spins twice,
\begin{equation*}
	\kappa S_z^2=\frac{\kappa N}{4}I+\frac{\kappa}{2}\sum_{i<j}Z_iZ_j.
\end{equation*}
The identity contributes a common phase. For constant $\kappa$, each pair accumulates the angle $\theta_{ij}=\kappa t/2$.

Let $E$ contain the edges $\{i, j\}$, the pairs of spins that carry weights $w_{ij}$. The $Z$ values divide the spins into two groups. Such a division is called a cut. The weighted MaxCut cost operator $C$ is diagonal. Its eigenvalue on $\ket{x}$ is the sum of weights on edges joining the two groups for that configuration. The MaxCut objective is to maximize this sum over the two groups. For circuit angle $\gamma$ the associated diagonal gate is $e^{-\mathrm{i}\gamma C}$~\cite{Farhi2014}. The cost and the gate can be written as
\begin{equation*}
	\begin{aligned}
		C&=\frac12\sum_{\{i, j\}\in E}w_{ij}(I-Z_iZ_j),\\
		e^{-\mathrm{i}\gamma C}
		&=e^{-\mathrm{i}(\gamma/2)\sum_{\{i, j\}\in E}w_{ij}}
		\prod_{\{i, j\}\in E}e^{\mathrm{i}\gamma w_{ij}Z_iZ_j/2}.
	\end{aligned}
\end{equation*}
Dropping the common phase leaves bond angles $\theta_{ij}=-\gamma w_{ij}/2$ in the convention of equation~\eqref{eq:s:diagonal_evolution}. Those angles and the supports of the weighted edges are the inputs to the diagonal-layer calculation. Section~\ref{sec:s:preparation} shows how the relations among supports change the sum even when the angles are all the same.

\section{Interaction identities and stabilizer preparation}
\label{sec:s:preparation}

For spins initially in $\ket+^{\otimes N}$, equation~\eqref{eq:s:uniform_weights} averages the sixteen labels equally at each spin. Interaction labels can still be tied together because they are sums of the spin labels. A selection that counts every spin an even number of times has interaction labels that add to zero. Its operators multiply to $I$, so we call it an interaction identity, or relation. We first build the purity from those identities and the weights set by the angles. We then show how a different stabilizer input changes which interaction terms can be distinguished.

\subsection{Which interactions multiply to the identity?}

The first question is which selections of terms leave an identity. Put the $m$ support columns $s_a$ of equation~\eqref{eq:s:diagonal_evolution} in the matrix $S=(s_1\ \cdots\ s_m)$. Row $i$ refers to spin $i$ and column $a$ to term $a$. A selection $g\in\mathbb F_2^m$ includes term $a$ when $g_a=1$. Matrix arithmetic on bits is modulo two. The bit $(Sg)_i$ is one exactly when the selected terms contain an odd number of $Z_i$ factors. Since $Z_i^2=I$, the selected product equals $I$ precisely when $Sg$ is the zero column.

Write $\mathcal C=\ker S$ for the kernel of $S$, the set of selections sent to zero. Columns are independent if no nonempty subset sums to the zero column. The rank $\operatorname{rank}_{\mathbb F_2}S$ is the largest number of independent columns. This equals the number of independent row equations, which can be arranged to solve for a different bit in each equation. Write $\nu$ for the number of free bits left. Write $|\mathcal C|$ for the number of selections in this set. Then
\begin{equation}
	\label{eq:s:kernel_definition}
	\begin{aligned}
		\prod_a (Z^{s_a})^{g_a}&=Z^{Sg}, &
		\mathcal C&=\ker S=\{g:Sg=0\},\\
		\nu&=m-\operatorname{rank}_{\mathbb F_2}S, &
		|\mathcal C|&=2^\nu.
	\end{aligned}
\end{equation}
A basis of $\mathcal C$ is an independent list of selections whose binary sums give the whole set. The $\nu$ free bits in equation~\eqref{eq:s:kernel_definition} choose which basis selections to add. The zero selection includes no interactions.

We will use the three-spin example in Fig.~\ref{fig:s:relations}b to follow the same interactions from the identity count to the purity and then change the input. Let $h_1$ and $h_2$ be the two field couplings, $J_{12}$ and $J_{23}$ the bond couplings on spins $1, 2$ and $2, 3$, and $K_{123}$ the coupling of the term acting on all three spins. We write bit strings horizontally when listing the entries of a column. In the column order shown, the Hamiltonian and its supports are
\begin{equation}
	\label{eq:s:five_model}
	\begin{aligned}
		H&=h_1Z_1+h_2Z_2+J_{12}Z_1Z_2+J_{23}Z_2Z_3+K_{123}Z_1Z_2Z_3,\\
		(s_1, s_2, s_3, s_4, s_5)&=(100, 010, 110, 011, 111), &
		S&=\begin{pmatrix}1&0&1&0&1\\0&1&1&1&1\\0&0&0&1&1\end{pmatrix}.
	\end{aligned}
\end{equation}
Write $\theta_1$, $\theta_2$, $\theta_{12}$, $\theta_{23}$ and $\theta_{123}$ for the angles of the five terms in equation~\eqref{eq:s:five_model}, accumulated as in equation~\eqref{eq:s:diagonal_evolution}. To find the identities we solve $Sg=0$ by adding equations modulo two and exchanging them as needed, leaving their common solutions unchanged. This procedure is called binary elimination. The third row gives $g_4=g_5$, the second then gives $g_2=g_3$, and the first fixes $g_1=g_3\oplus g_5$. Let $d_u=g_3$ and $d_v=g_5$. They select the basis vectors $g_u$ and $g_v$ drawn in Fig.~\ref{fig:s:relations}b,
\begin{equation}
	\label{eq:s:five_kernel}
	\begin{aligned}
		g&=(d_u\oplus d_v, d_u, d_u, d_v, d_v)^T=d_u g_u\oplus d_v g_v,\\
		g_u&=(11100)^T, \qquad g_v=(10011)^T,\\
		\ker S&=\{00000, 11100, 10011, 01111\}, \qquad \nu=2.
	\end{aligned}
\end{equation}
The two basis selections of equation~\eqref{eq:s:five_kernel} give $(Z_1)(Z_2)(Z_1Z_2)=I$ and $(Z_1)(Z_2Z_3)(Z_1Z_2Z_3)=I$. Within either triple every spin occurs an even number of times. Adding the three interaction labels from equation~\eqref{eq:s:spin_interaction_labels} therefore cancels every spin label $\sigma_i$. This ties the labels of the five physical terms together. We next use the uniform average to enforce those constraints.

\subsection{Binary Fourier coefficients and the kernel formula}

We can take the uniform average spin by spin once the phase weights are written as signs. Let $k$ be a four-bit index and $\eta$ a four-bit interaction label. The sign $(-1)^{k\cdot\eta}$ reads the parity of the bits of $\eta$ marked by $k$. These signs are called binary Fourier characters. For two labels $\eta$ and $\zeta$ the product of their signs is $(-1)^{k\cdot(\eta\oplus\zeta)}$. Its average over $k$ is one if the labels agree and zero otherwise, the indicator $\delta_{\eta, \zeta}$, by the same cancellation as in equation~\eqref{eq:s:sign_orthogonality}. The Fourier coefficient $\widehat w_k(\theta)$ is the average over $\eta$ of the weight $w_\theta(\eta)$ times the sign indexed by $k$. The transform and its inverse are~\cite{Forney2011}
\begin{equation}
	\label{eq:s:fourier_transform}
	\begin{aligned}
		\widehat w_k(\theta)&=\frac{1}{16}\sum_{\eta\in\mathbb F_2^4}w_\theta(\eta)(-1)^{k\cdot\eta}, &
		w_\theta(\eta)&=\sum_{k\in\mathbb F_2^4}\widehat w_k(\theta)(-1)^{k\cdot\eta},\\
		\frac{1}{16}\sum_{k\in\mathbb F_2^4}(-1)^{k\cdot(\eta\oplus\zeta)}&=\delta_{\eta, \zeta}.
	\end{aligned}
\end{equation}
To check the inverse in equation~\eqref{eq:s:fourier_transform}, substitute the formula for $\widehat w_k$ into the sum over $k$. The average over $k$ selects the original weight at $\eta$. In the forward transform write $w_\theta(\eta)=1+(e^{8\mathrm{i}\theta}-1)\delta_{\eta, 1010}+(e^{-8\mathrm{i}\theta}-1)\delta_{\eta, 1101}$. The constant $1$ contributes only at $k=0000$, since the average of $(-1)^{k\cdot\eta}$ over $\eta$ is $\delta_{k, 0000}$. The two corrections give
\begin{equation}
	\label{eq:s:fourier_coefficients}
	\widehat w_k(\theta)=\delta_{k, 0000}+\frac{(e^{8\mathrm{i}\theta}-1)(-1)^{k\cdot1010}+(e^{-8\mathrm{i}\theta}-1)(-1)^{k\cdot1101}}{16}.
\end{equation}
Equation~\eqref{eq:s:fourier_coefficients} groups the labels by their two signs on $1010$ and $1101$. At a fixed angle, abbreviate $a(\theta)=\sin^2(4\theta)/4$, $b(\theta)=\sin(8\theta)/8$ and $q(\theta)=1-a(\theta)$ from equation~\eqref{eq:s:q_definition} by $a$, $b$ and $q$. For instance, $k=0001$ reads only the last bit of each exceptional label. Its signs are $+1$ and $-1$, so its coefficient is $\mathrm{i}b$. The full list is
\begin{equation}
	\label{eq:s:fourier_groups}
	\begin{array}{c|c|c|c}
		(-1)^{k\cdot1010}&(-1)^{k\cdot1101}&k&\widehat w_k(\theta)\\ \hline
		+1&+1&0000&q\\
		+1&+1&0101, \ 1011, \ 1110&-a\\
		-1&-1&0011, \ 0110, \ 1000, \ 1101&a\\
		+1&-1&0001, \ 0100, \ 1010, \ 1111&\mathrm{i}b\\
		-1&+1&0010, \ 0111, \ 1001, \ 1100&-\mathrm{i}b
	\end{array}
\end{equation}
Reversing the angle reverses the imaginary coefficients and leaves the real ones unchanged.

Apply the inverse transform in equation~\eqref{eq:s:fourier_transform} to each weight of the spin average in equation~\eqref{eq:s:uniform_weights}. Let $k_a$ be the four-bit Fourier index summed over for term $a$. The interaction label $\eta_a$ is a sum of spin labels by equation~\eqref{eq:s:spin_interaction_labels}, so the resulting sign $(-1)^{k_a\cdot\eta_a}$ splits into one sign per spin on the support. Let $y_i$ be the four-bit sum of the indices $k_a$ on all terms containing spin $i$. The signs at that spin combine to $(-1)^{\sigma_i\cdot y_i}$, so each $\sigma_i$ can be averaged separately,
\begin{equation}
	\label{eq:s:kernel_spin_sum}
	\begin{aligned}
		\Ptwo&=\sum_{k_1, \ldots, k_m\in\mathbb F_2^4}
		\prod_a\widehat w_{k_a}(\theta_a)
		\prod_{i=1}^N\left[\frac{1}{16}\sum_{\sigma_i\in\mathbb F_2^4}(-1)^{\sigma_i\cdot y_i}\right],\\
		y_i&=\bigoplus_{a:s_{ia}=1}k_a, &
		\frac{1}{16}\sum_{\sigma_i\in\mathbb F_2^4}(-1)^{\sigma_i\cdot y_i}&=\delta_{y_i, 0000}.
	\end{aligned}
\end{equation}
In equation~\eqref{eq:s:kernel_spin_sum}, a spin's average vanishes when any bit of $y_i$ is one. Flipping that bit of $\sigma_i$ pairs opposite signs. To see what survives, stack the labels $k_a$ in $m$ rows. At Fourier-bit position $r=1, \ldots, 4$, define the selection column $g^{(r)}$ by taking bit $r$ of every row, so $g_a^{(r)}=(k_a)_r$. The bit that must vanish at each spin is $(y_i)_r=(Sg^{(r)})_i$. Thus all four columns must be selections in the kernel $\mathcal C$ of equation~\eqref{eq:s:kernel_definition}. Conversely, any four such columns give allowed labels by reading across their rows. The selections may repeat, and each surviving spin average equals one. The result is the kernel formula, main-text equation~(6),
\begin{equation}
	\label{eq:s:kernel_formula}
	\boxed{\Ptwo=\sum_{g^{(1)}, \ldots, g^{(4)}\in\mathcal C}
		\prod_{a=1}^m\widehat w_{(g_a^{(1)}, g_a^{(2)}, g_a^{(3)}, g_a^{(4)})}(\theta_a).}
\end{equation}

Return to the five-term Hamiltonian in equation~\eqref{eq:s:five_model} and Fig.~\ref{fig:s:relations}b. At each Fourier-bit position we choose whether to include each of the two basis identities in equation~\eqref{eq:s:five_kernel}. Let $u$ and $v$ be four-bit strings, with bits $u_r$ and $v_r$ marking whether to use $g_u$ and $g_v$ in column $r$. Then $g^{(r)}=u_r g_u\oplus v_r g_v$. The tuple of labels is $k=(k_1, \ldots, k_5)=(u\oplus v, u, u, v, v)$. For example, choose $u=1000$ and $v=1010$. The first selection uses both triples, so the shared $Z_1$ cancels in that selection. The third uses only $g_v$, so bit 3 of $k_1$ is one. Reading across the rows gives
\begin{equation}
	\label{eq:s:four_kernel_columns}
	\begin{aligned}
		\begin{pmatrix}g^{(1)}&g^{(2)}&g^{(3)}&g^{(4)}\end{pmatrix}
		&=\begin{pmatrix}0&0&1&0\\1&0&0&0\\1&0&0&0\\1&0&1&0\\1&0&1&0\end{pmatrix}, &
		k&=(0010, 1000, 1000, 1010, 1010).
	\end{aligned}
\end{equation}
The first row of equation~\eqref{eq:s:four_kernel_columns} illustrates the label $u\oplus v$ on the shared $Z_1$. Its weight in equation~\eqref{eq:s:kernel_formula} couples the choices of the two identities. Summing over $u$ and $v$ gives
\begin{equation}
	\label{eq:s:five_kernel_sum}
	\Ptwo=\sum_{u, v\in\mathbb F_2^4}\widehat w_{u\oplus v}(\theta_1)\widehat w_u(\theta_2)\widehat w_u(\theta_{12})\widehat w_v(\theta_{23})\widehat w_v(\theta_{123}).
\end{equation}
The five-term sum in equation~\eqref{eq:s:five_kernel_sum} has $16^2=256$ terms. The spin sum in equation~\eqref{eq:s:uniform_weights} has $16^3=4096$ for the same Hamiltonian. In general there are $2^\nu$ choices for each of the four columns. Direct enumeration therefore uses $16^\nu$ products of $m$ weights after binary elimination. The number of independent relations can still make the sum large. Section~\ref{sec:s:transfers} uses the bonds shared by different relations to carry out the sums in smaller steps.

\subsection{Independent supports and other R\'enyi indices}

The simplest case shows what the identities add to the result. With independent supports the only selection in $\mathcal C$ is zero. The only term of equation~\eqref{eq:s:kernel_formula} therefore has every label zero. The zero-label row of equation~\eqref{eq:s:fourier_groups} gives one factor $q(\theta_a)$ per interaction, just as for the single bond in equation~\eqref{eq:s:one_bond_uniform},
\begin{equation}
	\label{eq:s:independent_product}
	\Ptwo=\prod_a q(\theta_a), \qquad M_2=-\sum_a\log_2 q(\theta_a).
\end{equation}
For pair bonds, the graph has one vertex per spin and one edge per distinct bond after merging repeated terms. A path follows bonds without repeating a vertex. A loop follows distinct bonds back to the starting vertex without repeating any other vertex. A connected component consists of one vertex and all the vertices reachable from it along paths. A tree is a connected graph with no loops, and a forest consists of trees, including isolated vertices.

For a bond selection, the condition $Sg=0$ in equation~\eqref{eq:s:kernel_definition} requires each vertex to touch an even number of selected bonds. In a forest, an endpoint of a longest path of selected bonds touches just one selected bond, since a second one would either extend the path or close a loop. Every nonempty selection therefore violates that condition.

More generally, begin with the $c$ connected components. Removing one bond from a loop keeps its endpoints connected along the rest of the loop. Keep doing this until there are no loops. The resulting trees, one per component and still containing all its vertices, form a spanning forest. Each tree has one fewer bond than vertices, since removing a vertex at the end of a longest path removes one bond until a single vertex remains. By the forest argument above, no nonempty set of these $N-c$ forest bonds satisfies $Sg=0$, so they give independent columns. Within each component the sum of the corresponding rows of $S$ is zero, because each bond has two ends there. Thus one row per component is the sum of the others, and at most $N-c$ rows are independent. Together with the $N-c$ independent forest columns, this gives $\operatorname{rank}_{\mathbb F_2}S=N-c$ and $\nu=m-N+c$. Each bond outside the spanning forest forms a loop with the unique tree path between its endpoints. Each such loop has its own bond outside the forest, so the $\nu$ loops form an independent basis. Fields and multispin terms are handled by the full support matrix.

Four spins suffice to see the difference between the spin positions and the supports that enter the purity. On the same four sites, consider a single four-spin rotation and four rotations making up the sides of a square. Their support columns are
\begin{equation*}
	\begin{array}{c|c|c}
		& \text{Interactions} & \text{Support columns}\\ \hline
		\text{One term} & Z_1Z_2Z_3Z_4 & 1111\\
		\text{Square} & Z_1Z_2, \ Z_2Z_3, \ Z_3Z_4, \ Z_4Z_1 & 1100, 0110, 0011, 1001
	\end{array}
\end{equation*}
Give every term angle $\pi/8$, so equation~\eqref{eq:s:fourier_groups} has $q=3/4$, $a=1/4$ and $b=0$. The single column is independent, and equation~\eqref{eq:s:independent_product} gives $\Ptwo=3/4$. For the square the only nonzero selection uses all four bonds. Equation~\eqref{eq:s:kernel_formula} therefore assigns every bond the same label $k$. The one $q$ and seven coefficients of magnitude $a$ give $\Ptwo=q^4+7a^4=11/32$. Equation~\eqref{eq:s:unequalring} extends this calculation to unequal angles on a ring, a graph whose bonds form one loop.

The product in equation~\eqref{eq:s:independent_product} also follows by using the independent interaction parities as new bits. Complete the rows $s_1^T, \ldots, s_m^T$ to $N$ independent rows and call the resulting binary matrix $B$. It is invertible, so the new bit string $y=Bx$ determines $x$. Its first $m$ bits are the parities in equation~\eqref{eq:s:binary_action}. A controlled-NOT (CNOT) gate with control $i$ and target $j$ adds bit $i$ to bit $j$. A swap gate exchanges two bits. These implement the row additions and exchanges in binary elimination and hence the change of coordinates. Conjugation by a CNOT takes $X_i$ to $X_iX_j$ and $Z_j$ to $Z_iZ_j$, and fixes $Z_i$ and $X_j$. A swap exchanges the Pauli operators on the two spins, so both gates are Clifford. The permutation of basis strings preserves the uniform state. Let $\widetilde Z_a$ be the Pauli $Z$ on bit $y_a$. In these coordinates it takes the place of $Z^{s_a}$, and the evolved state becomes
\begin{equation}
	\label{eq:s:independent_clifford_product}
	U\ket{+}^{\otimes N}\ \longmapsto\
	\bigotimes_{a=1}^m\left(e^{-\mathrm{i}\theta_a\widetilde Z_a}\ket+\right)\otimes\ket+^{\otimes(N-m)}.
\end{equation}
Each rotated factor has purity $q(\theta_a)$ by equation~\eqref{eq:s:q_definition}, each $\ket+$ has purity one, and the Clifford change of coordinates preserves $\Ptwo$, so equation~\eqref{eq:s:tensor_purity} gives equation~\eqref{eq:s:independent_product}. For bonds that form a forest, choose one vertex in each tree as the root. For each other vertex $v$, write $p(v)$ for its preceding vertex on the path toward the root. The new bits can be the root bits together with the edge differences $y_v=x_v\oplus x_{p(v)}$. Starting from a root, these differences recover every original bit. An added bond between two vertices of the same tree sees the sum of the differences along their path, so it acts on several of the new bits.

Since the evolved state can be written as separate spin rotations, we can also compute other orders of stabilizer R\'enyi entropy. For a pure state let $\Xi_P$ be the squared Pauli expectation of $P$ divided by $2^N$. These are probabilities by equation~\eqref{eq:s:purity_normalization}. Write $M_\alpha$ for the stabilizer R\'enyi entropy of order $\alpha$, with $\alpha>0$ and $\alpha\ne1$ in the following formula~\cite{Leone2022},
\begin{equation}
	\label{eq:s:general_renyi}
	\begin{aligned}
		\Xi_P&=2^{-N}|\langle P\rangle|^2, &
		\sum_P\Xi_P&=1,\\
		M_\alpha&=\frac{1}{1-\alpha}\log_2\sum_P\Xi_P^\alpha-N, &
		\alpha&>0, \qquad \alpha\ne1 .
	\end{aligned}
\end{equation}
At $\alpha=2$, equation~\eqref{eq:s:general_renyi} gives $M_2=-\log_2\Ptwo$ since $\sum_P\Xi_P^2=2^{-N}\Ptwo$. Clifford gates permute the probabilities, and tensor products of states multiply them. Thus the entropies add for the separate spins in equation~\eqref{eq:s:independent_clifford_product}. For a $\ket+$ rotated by angle $\theta$, the probabilities in the order $I, X, Y, Z$ are $(1, \cos^2(2\theta), \sin^2(2\theta), 0)/2$, from equation~\eqref{eq:s:one_spin_check} at $\phi=0$. The unrotated factors contribute zero. For a rotated spin the $\alpha$th powers sum to $2^{-\alpha}[1+(\cos^2(2\theta))^\alpha+(\sin^2(2\theta))^\alpha]$. With $N=1$ in equation~\eqref{eq:s:general_renyi}, the term $-\alpha/(1-\alpha)$ from the factor $2^{-\alpha}$ and the $-1$ from $-N$ add to $-1/(1-\alpha)$. Write $m_\alpha(\theta)$ for the contribution of one rotated spin to the stabilizer R\'enyi entropy. Then
\begin{equation}
	\label{eq:s:independent_renyi}
	\begin{aligned}
		M_\alpha&=\sum_a m_\alpha(\theta_a),\\
		m_\alpha(\theta)&=\frac{\log_2\!\left[1+\bigl(\cos^2(2\theta)\bigr)^\alpha+\bigl(\sin^2(2\theta)\bigr)^\alpha\right]-1}{1-\alpha}.
	\end{aligned}
\end{equation}
As $\alpha\to1$ the logarithm in equation~\eqref{eq:s:general_renyi} and the factor $1-\alpha$ both vanish, and l'H\^opital's rule gives $M_1=-\sum_P\Xi_P\log_2\Xi_P-N$, the Shannon entropy of the distribution $\Xi_P$ minus $N$. We set $0\log_2 0=0$ by continuity. The binary entropy of a distribution with probabilities $p$ and $1-p$ is $h_2(p)=-p\log_2 p-(1-p)\log_2(1-p)$. The three nonzero probabilities of a rotated spin each carry the factor $1/2$ and add to one. Their Shannon entropy is therefore $1-\frac12[\cos^2(2\theta)\log_2\cos^2(2\theta)+\sin^2(2\theta)\log_2\sin^2(2\theta)]=1+\frac12h_2(\sin^2(2\theta))$. Subtracting $N=1$ gives $m_1(\theta)=h_2(\sin^2(2\theta))/2$. At $\alpha=2$ the one-spin result is $-\log_2q(\theta)$, recovering equation~\eqref{eq:s:independent_product}. For equal angles on a forest the sum is $(N-c)m_\alpha(\theta)$, the forest result of Ref.~\cite[Theorem 2]{JhaGadge2026}. The coordinate argument also covers unequal angles and independent multispin terms.

\subsection{Finding the free bits and phases}

The input can change which interactions matter, even with the same Hamiltonian. The calculation above starts with every basis configuration occupied. Now let $\ket{s}$ be any pure stabilizer input, including states entangled across spins. Diagonal evolution preserves its occupied configurations, meaning the basis states with nonzero amplitude. We first identify them from the Pauli operators that fix $\ket{s}$. We then find free bits and phases so that the uniform-input calculation in equation~\eqref{eq:s:kernel_formula} can be reused.

Choose $N$ independent commuting Pauli strings for which $\ket{s}$ is a common eigenstate. Multiply each string by its eigenvalue on $\ket{s}$ to obtain a signed generator $G_j$, with $j=1, \ldots, N$. The eigenvalue of each $G_j$ on $\ket{s}$ is then $+1$. The binary columns $a_j$ and $b_j$ select the $X$ and $Z$ factors in $X^{a_j}Z^{b_j}$, with the rightmost factor acting first. The phase is $\mathrm{i}^{\kappa_j}$, with $\kappa_j$ in $\mathbb Z_4$, the integers modulo four. To multiply two such products, write $a, b$ and $c, d$ for their pairs of masks (columns that mark where factors act), and $\kappa, \lambda$ for their phase exponents modulo four. Each $Z$ that crosses an $X$ on the same spin gives a minus sign. The rule is
\begin{equation}
	\label{eq:s:signed_pauli_products}
	\begin{aligned}
		G_j&=\mathrm{i}^{\kappa_j}X^{a_j}Z^{b_j}, &
		\kappa_j&\in\mathbb Z_4, \qquad \kappa_j\equiv a_j\cdot b_j\pmod2,\\
		(\mathrm{i}^{\kappa}X^aZ^b)(\mathrm{i}^{\lambda}X^cZ^d)
		&=\mathrm{i}^{\kappa+\lambda+2b\cdot c}X^{a\oplus c}Z^{b\oplus d}.
	\end{aligned}
\end{equation}
The parity condition on $\kappa_j$ in equation~\eqref{eq:s:signed_pauli_products} makes $G_j$ Hermitian, meaning that it equals its adjoint. Taking the adjoint exchanges $X^{a_j}$ and $Z^{b_j}$ and conjugates the phase. Moving $Z^{b_j}$ back to the right gives the sign $(-1)^{a_j\cdot b_j}$ by the product rule in equation~\eqref{eq:s:signed_pauli_products}, so $G_j^\dagger=\mathrm{i}^{-\kappa_j}(-1)^{a_j\cdot b_j}X^{a_j}Z^{b_j}$. This equals $G_j$ exactly when $(-1)^{\kappa_j}=(-1)^{a_j\cdot b_j}$. As a two-spin example, take $X_1X_2$ and $Y_1Y_2$ as generators with eigenvalue $+1$. Both flip the same bits, so the product cancels the flips. Keeping its phase gives
\begin{equation}
	\label{eq:s:yy_sign}
	(X_1X_2)(Y_1Y_2)=-Z_1Z_2, \qquad Z_1Z_2\ket{s}=-\ket{s}.
\end{equation}
The minus sign in equation~\eqref{eq:s:yy_sign} fixes $x_1\oplus x_2=1$. The occupied configurations are $01$ and $10$, and the first generator interchanges them and fixes their relative phase. This is the step we use in general to expose the constraints that have no flips.

Let $r$ be the rank of the matrix of flip columns $a_j$. Add these columns modulo two by multiplying the full generators according to equation~\eqref{eq:s:signed_pauli_products}. Replacing one generator by its product with another preserves their common $+1$ eigenspace, the states on which both have eigenvalue $+1$. Multiplying again recovers the original generator. Elimination leaves $r$ independent flip columns $r_1, \ldots, r_r$, forming $R=(r_1\ \cdots\ r_r)$. The other $N-r$ generators have no flips. For each of these, indexed by $\ell$, write $q_\ell$ for its $Z$ column and $\kappa_\ell$ for its even phase exponent, so $D_\ell=\mathrm{i}^{\kappa_\ell} Z^{q_\ell}$. The $q_\ell$ are independent because a dependence would give a generator product equal to $\pm I$.

On an occupied configuration $\ket{x}$, every $D_\ell$ has eigenvalue $+1$. Use equation~\eqref{eq:s:binary_action} to write these conditions as signed parity equations. Choose one solution and call it $x_0$. The independent flip columns move within the solutions. A string $y\in\mathbb F_2^r$ selects which of these columns to add to $x_0$. The equations and their solutions are
\begin{equation}
	\label{eq:s:affine_constraints}
	q_\ell\cdot x=\kappa_\ell/2\pmod2, \quad \ell=1, \ldots, N-r, \qquad
	x=x_0\oplus Ry, \quad y\in\mathbb F_2^r .
\end{equation}
The flip generators commute with the diagonal ones, so $q_\ell\cdot r_j=0$ for every $\ell$ and $j$. The equations with zero right-hand sides have $r$ free bits, and the $r$ independent columns of $R$ therefore give all their solutions. Starting from $x_0$ and adding these solutions gives all the solutions of the signed equations. Such a translated binary subspace is called an affine space, and $x_0$ is its offset. Each flip generator connects two configurations differing at one free bit and multiplies the amplitude by a phase of unit magnitude. Since the state has some nonzero amplitude in this set, all $2^r$ configurations are occupied with magnitude $2^{-r/2}$.

The magnitudes are now fixed. To find the phases, relabel the $r$ generators that flip free bits as $G_j=\mathrm{i}^{\kappa_j}X^{r_j}Z^{b_j}$. Let $\ell_j$ be the phase exponent of its action on the configuration $x_0$. The bit $M_{jk}$ records whether adding flip column $r_k$ reverses the sign from $Z^{b_j}$. Use $Q_{jk}$ for the entries of $M$ with $j<k$, the pairs that will contribute once each to the state phase,
\begin{equation}
	\label{eq:s:stabilizer_phase_data}
	\begin{aligned}
		\ell_j&=\kappa_j+2b_j\cdot x_0\pmod4, &
		M_{jk}&=b_j\cdot r_k\pmod2, &
		Q_{jk}&=M_{jk}\quad(j<k).
	\end{aligned}
\end{equation}
The $r$-bit string $e_j$ has its only one in position $j$. With the phases from equation~\eqref{eq:s:stabilizer_phase_data}, $G_j$ multiplies the basis state by $\mathrm{i}^{\ell_j}(-1)^{\sum_k M_{jk}y_k}$ and takes $y$ to $y\oplus e_j$. Thus the amplitudes $c_y=\langle x_0\oplus Ry|s\rangle$ in the $+1$ eigenstate satisfy
\begin{equation}
	\label{eq:s:stabilizer_phase_recurrence}
	\frac{c_{y\oplus e_j}}{c_y}=\mathrm{i}^{\ell_j}(-1)^{\sum_k M_{jk}y_k}.
\end{equation}
Equation~\eqref{eq:s:stabilizer_phase_recurrence} determines the relative phase between two configurations that differ by one free bit. Commutation makes $b_j\cdot r_k=b_k\cdot r_j$, so $M$ is symmetric. Since $\ell_j-\kappa_j$ is even, Hermiticity gives $\ell_j\equiv\kappa_j\equiv r_j\cdot b_j=M_{jj}\pmod2$. A phase for each bit and a sign for each pair suffice to give the ratio. Flipping $y_j$ changes the phase $\mathrm{i}^{\ell_j y_j}$ by $\mathrm{i}^{\ell_j}$ when $y_j=0$ and by $\mathrm{i}^{-\ell_j}=\mathrm{i}^{\ell_j}(-1)^{\ell_j}$ when $y_j=1$. In both cases the factor is $\mathrm{i}^{\ell_j}(-1)^{M_{jj}y_j}$. The pair signs with index $j$ supply $(-1)^{M_{jk}y_k}$ for each $k\ne j$. Choose the global phase so the amplitude $c_0$, at $y=0$, is real and positive. The resulting state is~\cite{Dehaene2003, AaronsonGottesman2004}
\begin{equation}
	\label{eq:s:stabilizer_normal_form}
	\ket{s}=2^{-r/2}\sum_{y\in\mathbb F_2^r}\mathrm{i}^{\sum_j\ell_jy_j}(-1)^{\sum_{j<k}Q_{jk}y_jy_k}\ket{x_0\oplus Ry}.
\end{equation}
For example, take the signed generators $X_1Z_2$ and $Z_1X_2$. Their flips reach the full two-bit space, so we can choose $x_0=00$. They flip the first and second bits, respectively, with the sign set by the other bit. Equation~\eqref{eq:s:stabilizer_phase_data} gives $Q_{12}=1$ and $\ell_1=\ell_2=0$, so the pair sign in equation~\eqref{eq:s:stabilizer_normal_form} makes only the $\ket{11}$ amplitude negative.

To put the input on the free bits, add columns $R'$ to $R$ to obtain an invertible matrix $T=(R\ R')$. Let $C$ be the Clifford circuit for the coordinate change $x\mapsto T^{-1}(x\oplus x_0)$. It uses $X$ gates to add $x_0$ and CNOTs and swaps for the linear part. It takes the free bits to the first $r$ positions and leaves $N-r$ fixed zeros. Let $D$ be the phase circuit on the free bits. The single-spin gate $\operatorname{diag}(1, \mathrm{i})_j$ has diagonal entries $1$ and $\mathrm{i}$ and so multiplies the $y_j=1$ amplitude by $\mathrm{i}$. The controlled-$Z$ gate $\operatorname{CZ}_{jk}$ multiplies an amplitude by $(-1)^{y_jy_k}$. Together they give the phases of equation~\eqref{eq:s:stabilizer_normal_form},
\begin{equation}
	\label{eq:s:stabilizer_coordinate_clifford}
	\begin{aligned}
		C\ket{x_0\oplus Ry}&=\ket y\otimes\ket0^{\otimes(N-r)},\\
		C\ket{s}&=(D\ket+^{\otimes r})\otimes\ket0^{\otimes(N-r)},\\
		D&=\prod_j[\operatorname{diag}(1, \mathrm{i})_j]^{\ell_j}
		\prod_{j<k}\operatorname{CZ}_{jk}^{Q_{jk}}.
	\end{aligned}
\end{equation}
Both gates in $D$ are Clifford. Under conjugation the first sends $X_j$ to $Y_j$, and the second attaches $Z$ on the other bit to each of $X_j$ and $X_k$. Both fix the $Z$ operators. Thus the phases in equation~\eqref{eq:s:stabilizer_normal_form} can be removed with a diagonal Clifford circuit.

\subsection{Restricting and combining the interactions}

Equation~\eqref{eq:s:stabilizer_coordinate_clifford} puts all the occupied configurations on the free bits. The coordinate circuit $C$ permutes basis states, so the transformed evolution is still diagonal. The inverse phase circuit $D^\dagger$, acting as identity on the fixed bits, commutes with this evolution. Applying it at the end preserves the purity. We can therefore use an input $\ket+^{\otimes r}$ once we know which phases the interactions give on the free bits.

Each interaction sees just the parity $s_a\cdot x$ on an occupied configuration. Write $\widetilde Z_j$ for $Z$ on free bit $j$ and $\widetilde Z^\xi$ for the product of these operators selected by a binary column $\xi$. Insert the configuration $x=x_0\oplus Ry$ of equation~\eqref{eq:s:affine_constraints} into the sign rule in equation~\eqref{eq:s:binary_action} to get
\begin{equation}
	\label{eq:s:stabilizer_restriction}
	\begin{aligned}
		Z^{s_a}\ket{x_0\oplus Ry}&=(-1)^{s_a\cdot x_0}(-1)^{(R^Ts_a)\cdot y}\ket{x_0\oplus Ry},\\
		Z^{s_a}&\longmapsto (-1)^{s_a\cdot x_0}\widetilde Z^{R^Ts_a}.
	\end{aligned}
\end{equation}
This is main-text equation~(7). A zero column $R^Ts_a$ means the eigenvalue is constant on the occupied configurations and the rotation contributes a global phase. Equal nonzero columns give rotations about the same product of $\widetilde Z$ operators, with the sign of each angle set by $s_a\cdot x_0$. These rotations combine by adding angles, as in equation~\eqref{eq:s:diagonal_evolution}. Let $m_{\mathrm{eff}}$ count all distinct nonzero columns among the $R^Ts_a$. Label them $\xi_1, \ldots, \xi_{m_{\mathrm{eff}}}$ and write $\theta'_b$ for the combined angle on column $\xi_b$. Put these columns in $S_{\mathrm{eff}}$ and write $U_{\mathrm{eff}}$ for their evolution on the free bits. Then
\begin{equation}
	\label{eq:s:stabilizer_merged_angles}
	\begin{aligned}
		\theta'_b&=\sum_{a:R^Ts_a=\xi_b}(-1)^{s_a\cdot x_0}\theta_a, &
		S_{\mathrm{eff}}&=(\xi_1\ \cdots\ \xi_{m_{\mathrm{eff}}}),\\
		U_{\mathrm{eff}}&=\prod_{b=1}^{m_{\mathrm{eff}}}e^{-\mathrm{i}\theta'_b\widetilde Z^{\xi_b}}, &
		\Ptwo(U\ket{s})&=\Ptwo(U_{\mathrm{eff}}\ket+^{\otimes r}).
	\end{aligned}
\end{equation}
The fixed $\ket0$ factors contribute one by equation~\eqref{eq:s:tensor_purity}. Equation~\eqref{eq:s:stabilizer_merged_angles} therefore supplies the supports and angles to use in equation~\eqref{eq:s:kernel_formula}. At a combined angle of zero, equation~\eqref{eq:s:fourier_coefficients} gives $\widehat w_k(0)=\delta_{k, 0000}$. Such a rotation is the identity and its column can be omitted. If no rotation remains, the purity is one. Related reductions use the occupied affine space and Clifford phases to simplify circuit calculations~\cite{WangGuMagna2026}.

\subsection{Five interactions reduced by a Bell pair}

Keep the five-term Hamiltonian of equation~\eqref{eq:s:five_model} and change only its preparation. Put the Bell pair $\ket{\Phi^+}=(\ket{00}+\ket{11})/\sqrt2$ on spins 1 and 2 and $\ket+$ on spin 3. The subscripts on the kets identify those spins. The input is
\begin{equation}
	\label{eq:s:bell_three_input}
	\ket{s}=\ket{\Phi^+}_{12}\ket+_3=\frac{\ket{000}+\ket{001}+\ket{110}+\ket{111}}{2}.
\end{equation}
The $+1$ generators of equation~\eqref{eq:s:bell_three_input} are $X_1X_2$, $Z_1Z_2$ and $X_3$. The diagonal constraint equates the two bits of the pair, whose common value we call $y_1$. Let $y_2$ be the bit of spin 3. The other generators flip the pair and the third bit independently. In the form of equation~\eqref{eq:s:affine_constraints} this gives
\begin{equation}
	\label{eq:s:bell_three_R}
	x_0=\begin{pmatrix}0\\0\\0\end{pmatrix}, \qquad
	R=\begin{pmatrix}1&0\\1&0\\0&1\end{pmatrix}, \qquad
	x=\begin{pmatrix}y_1\\y_1\\y_2\end{pmatrix}, \qquad
	R^T=\begin{pmatrix}1&1&0\\0&0&1\end{pmatrix}.
\end{equation}
A CNOT from spin 1 to spin 2 sends $\ket{y_1, y_1, y_2}$ to $\ket{y_1, 0, y_2}$. With all amplitudes equal and positive, the free bits $y_1, y_2$ start in $\ket+\ket+$. To apply equation~\eqref{eq:s:stabilizer_restriction} to the five terms in equation~\eqref{eq:s:five_model}, multiply their support columns by $R^T$ from equation~\eqref{eq:s:bell_three_R}. This adds the first two rows of $S$ and keeps the third,
\begin{equation}
	\label{eq:s:bell_three_supports}
	\begin{array}{c|c|c|c}
		\text{Physical term}&s_a&R^Ts_a&\text{Term on the free bits}\\ \hline
		h_1Z_1&100&10&h_1\widetilde Z_1\\
		h_2Z_2&010&10&h_2\widetilde Z_1\\
		J_{12}Z_1Z_2&110&00&J_{12}I\\
		J_{23}Z_2Z_3&011&11&J_{23}\widetilde Z_1\widetilde Z_2\\
		K_{123}Z_1Z_2Z_3&111&01&K_{123}\widetilde Z_2
	\end{array}
\end{equation}
In equation~\eqref{eq:s:bell_three_supports} the two fields act on the same bit, the bond inside the pair contributes only a phase, and the three-spin term becomes a one-spin term. Apply the rule in equation~\eqref{eq:s:stabilizer_merged_angles} and write $H_{\mathrm{eff}}$ for the resulting Hamiltonian after dropping the constant. Its three nonzero support columns sum to zero, with no smaller identity. All three weights therefore carry the same Fourier label $k$ in equation~\eqref{eq:s:kernel_formula},
\begin{equation}
	\label{eq:s:bell_three_answer}
	\begin{aligned}
		H_{\mathrm{eff}}&=(h_1+h_2)\widetilde Z_1+J_{23}\widetilde Z_1\widetilde Z_2+K_{123}\widetilde Z_2,\\
		S_{\mathrm{eff}}&=\begin{pmatrix}1&1&0\\0&1&1\end{pmatrix}, \qquad \ker S_{\mathrm{eff}}=\{000, 111\},\\
		\Ptwo&=\sum_{k\in\mathbb F_2^4}\widehat w_k(\theta_1+\theta_2)\widehat w_k(\theta_{23})\widehat w_k(\theta_{123}).
	\end{aligned}
\end{equation}
The Bell-pair input gives one independent identity and sixteen terms in equation~\eqref{eq:s:bell_three_answer}. The $\ket+^{\otimes3}$ input gave two independent identities and 256 terms in equation~\eqref{eq:s:five_kernel_sum}. The preparation has changed the interaction columns that enter the sum. If the combined field angle $\theta_1+\theta_2$ is zero, the first factor in equation~\eqref{eq:s:bell_three_answer} forces $k=0000$. The purity then reduces to the two independent factors $q(\theta_{23})q(\theta_{123})$.

To see the sign from the offset $x_0$, take just the two fields and their bond from equation~\eqref{eq:s:five_model} on spins 1 and 2. The generators in equation~\eqref{eq:s:yy_sign} fix the Bell state $\ket{\Psi^+}=(\ket{01}+\ket{10})/\sqrt2$. Now $x_0=(0, 1)^T$ and $R=(1, 1)^T$. The physical bits are $y$ and $1\oplus y$, with $y$ the one free bit and $\widetilde Z$ the $Z$ operator on it. Equation~\eqref{eq:s:stabilizer_restriction} makes the fields act with opposite signs. The purity then follows from the single-rotation result in equation~\eqref{eq:s:q_definition},
\begin{equation}
	\label{eq:s:bell_offset}
	\begin{aligned}
		Z_1\longmapsto\widetilde Z, \qquad Z_2\longmapsto-\widetilde Z, \qquad Z_1Z_2&\longmapsto-I,\\
		\Ptwo\!\left(e^{-\mathrm{i}(\theta_1 Z_1+\theta_2 Z_2+\theta_{12}Z_1Z_2)}\ket{\Psi^+}\right)&=q(\theta_1-\theta_2).
	\end{aligned}
\end{equation}
Equation~\eqref{eq:s:bell_offset} shows that equal field angles cancel for this preparation. Up to a global phase, multiplying either Bell amplitude by $-1$ amounts to a $Z$ gate on the free bit. That gate commutes with the restricted evolution and leaves the purity unchanged.

\subsection{Bell pairs on ladder rungs and the scope of the reduction}

The same restriction explains the ladder example in Fig.~1a of the main text. A ladder consists of two chains, called legs, with a bond called a rung joining the two spins at each position. Label the $L$ rungs by $r$ and the two legs by $\ell=1, 2$. Write $x_{r, \ell}$ for the bit and $Z_{r, \ell}$ for the Pauli $Z$ on that spin. Preparing $\ket{\Phi^+}$ on each rung sets $x_{r, 1}=x_{r, 2}=y_r$, with one free bit $y_r$ per rung. Let $\widetilde Z_r$ act as $Z$ on $y_r$. The rung coupling is $J_r^\perp$, and the coupling on leg $\ell$ between rungs $r$ and $r+1$ is $J_{r, \ell}^{\parallel}$. With open ends the leg bonds stop at rung $L$. Restricting and combining the interactions of the $N=2L$ spin Hamiltonian as in equations~\eqref{eq:s:stabilizer_restriction} and \eqref{eq:s:stabilizer_merged_angles} gives
\begin{equation}
	\label{eq:s:bell_ladder_restriction}
	\begin{aligned}
		Z_{r, 1}Z_{r, 2}&\longmapsto I, \qquad
		Z_{r, \ell}Z_{r+1, \ell}\longmapsto\widetilde Z_r\widetilde Z_{r+1},\\
		H&\longmapsto\left(\sum_{r=1}^L J_r^\perp\right)I+
		\sum_{r=1}^{L-1}(J_{r, 1}^{\parallel}+J_{r, 2}^{\parallel})\widetilde Z_r\widetilde Z_{r+1}.
	\end{aligned}
\end{equation}
Equation~\eqref{eq:s:bell_ladder_restriction} leaves one effective chain, with each free bit starting in $\ket+$. Let $\bar\theta_r$ be the sum of the two leg angles between rungs $r$ and $r+1$. The open chain has independent bonds, so equation~\eqref{eq:s:independent_product} applies. For periodic ends add the bond from rung $L$ to rung 1 on each leg, with $L\ge3$ for distinct bonds and $r+1$ meaning rung 1 on the closing bond. After combining the two added leg bonds, the effective chain closes into a ring. By the parity condition in equation~\eqref{eq:s:kernel_definition}, both effective bonds meeting a rung are selected or both are omitted. Each selection therefore includes all bonds or none, giving the common Fourier label of equation~\eqref{eq:s:unequalring}. Use $\mathrm{Bell}$ for the Bell-pair input and $\mathrm O$ and $\mathrm P$ for open and periodic ends. The purities are
\begin{equation}
	\label{eq:s:bell_ladder_purity}
	\Ptwo^{\mathrm{Bell}, \mathrm O}=\prod_{r=1}^{L-1}q(\bar\theta_r), \qquad
	\Ptwo^{\mathrm{Bell}, \mathrm P}=\sum_{k\in\mathbb F_2^4}\prod_{r=1}^L\widehat w_k(\bar\theta_r).
\end{equation}
For the same constant coupling $J$ on every physical bond, each rotation on the free bits has $\bar\theta_r=2Jt$. At $Jt=\pi/8$ the effective angle is $\pi/4$, for which equation~\eqref{eq:s:fourier_groups} has $q=1$ and $a=b=0$. Equation~\eqref{eq:s:bell_ladder_purity} gives unit purity and hence zero magic with either boundary condition. For the same physical ladder started along $+x$, the limiting magic per spin in equation~\eqref{eq:s:quotedbulkdensities} is positive.

Commuting Pauli interactions can be treated by first changing the basis of the whole problem. A common Clifford is a single circuit $W$ that makes every term diagonal by conjugation. It gives the diagonal Hamiltonian $WHW^\dagger$ and the input $W\ket{s}$. For example, let $\mathsf H_1$ be the Hadamard gate on spin 1, which exchanges $X_1$ and $Z_1$ under conjugation, and let $C_{1\to2}$ be the CNOT from spin 1 to spin 2. The CNOT sends $X_1X_2$ to $X_1$ and $Z_1Z_2$ to $Z_2$. The product $W=\mathsf H_1 C_{1\to2}$ then sends the original pair to $Z_1$ and $Z_2$.

In general, choose independent generators from the commuting products. Use single-spin Clifford gates to turn the factors of one generator into $Z$ operators. A Hadamard handles an $X$ factor. For a $Y$ factor, first undo the one-spin phase gate in equation~\eqref{eq:s:stabilizer_coordinate_clifford} to bring it to $X$. Choose one of the resulting $Z$ spins as the target. A CNOT onto that target removes the $Z$ on its control from the product. Repeating this for the other spins in the product leaves a single $Z$ on the target. The other generators commute with this single $Z$, so each has $I$ or $Z$ on that spin. Multiply by the first generator wherever needed to obtain $I$ there, then repeat on the remaining spins. Each original term conjugated by $W$ is a signed product of the diagonal generators. Its angle carries that sign. The common Clifford preserves magic and takes the preparation to another stabilizer state, so equation~\eqref{eq:s:stabilizer_merged_angles} applies in the new basis.

The restriction in equation~\eqref{eq:s:stabilizer_restriction} is exact because diagonal evolution stays in the span of the occupied basis states. A transverse field points along $x$ here and can flip a bit in the $Z$ basis, carrying the state out of that span. On a single rung let $H_0=JZ_1Z_2$ be the Hamiltonian before adding the field. The operator $X_1+X_2$ sends $\ket{\Phi^+}$ to $2\ket{\Psi^+}$. The rung has energy $+J$ on $\ket{\Phi^+}$ by equation~\eqref{eq:s:bell_ladder_restriction} and $-J$ on $\ket{\Psi^+}$ by equation~\eqref{eq:s:bell_offset}. Write $t'$ for the elapsed physical time. To get the field matrix element, act with $X_1+X_2$ on the evolved $\ket{\Phi^+}$ and take the inner product with the evolved $\ket{\Psi^+}$. The energy difference sets its phase,
\begin{equation*}
	\langle\Psi^+|e^{\mathrm{i}t'H_0}(X_1+X_2)e^{-\mathrm{i}t'H_0}|\Phi^+\rangle=2 e^{-2\mathrm{i}Jt'}.
\end{equation*}
The energy difference $-2J$ controls the phase between transitions at different times. A rung term that was constant on the initial configurations thus matters once the field can change those configurations. The weak-field calculation in equation~\eqref{eq:s:interactionpicture} uses the full bond Hamiltonian for this reason.

\section{Rings, overlapping relations and transfer matrices}
\label{sec:s:transfers}

Section~\ref{sec:s:preparation} tells us which sets of interactions multiply to the identity. We now use the geometry of those sets to evaluate the purity without listing every combination. Take $N$ spins initially in $\ket+^{\otimes N}$ and evolve with pair bonds and no fields. Bond $e=\{i, j\}$ carries the operator $Z_iZ_j$ and the angle $\theta_e=\int_0^t J_e(t')\, dt'$, where $J_e(t')$ is its coupling at time $t'$ as in equation~\eqref{eq:s:diagonal_evolution}. We use $m$ for the number of distinct bonds. After the reduction of Section~\ref{sec:s:preparation}, the same calculation applies to the effective spins if the remaining terms are all pair bonds of the stated geometry. In that calculation $N$ counts effective spins. The magic per original spin uses the original spin count.

In the kernel sum, equation~\eqref{eq:s:kernel_formula} (main-text equation~(6)), each of the four selections is built by adding basis identities modulo two. Give each basis loop a four-bit label. Its $r$th bit tells us whether that loop is used in selection $g^{(r)}$, for $r=1, \ldots, 4$. The Fourier label on a bond adds the labels of all loops containing it, bit by bit modulo two, as in equation~\eqref{eq:s:four_kernel_columns}. At each spin the labels of the bonds touching it must add to $0000$, since $Z_i^2=I$ requires an even count in each selection (equation~\eqref{eq:s:kernel_spin_sum}). A shared bond couples two loop labels through its Fourier weight. We start with one ring and then use the shared bonds to organize the calculation one loop at a time. Related phase evolutions arise in weighted graph states, which apply a phase when both bits on an edge are one~\cite{Dur2005}, and in hypergraph states, where each specified group contributes a factor $-1$ when all its bits are one~\cite{Chen2024}.

\subsection{One ring and two ways of sharing loops}

For the weights, write $f_k(\theta)=\widehat w_k(\theta)$ for the Fourier coefficient of a bond with angle $\theta$ and label $k\in\mathbb F_2^4$. The two exceptional arguments of the original weight in equation~\eqref{eq:s:sixteen_weights} are $A=1010$ and $B=1101$. Let $\alpha_k=(-1)^{k\cdot A}$ and $\beta_k=(-1)^{k\cdot B}$, with the bit dot product taken modulo two. We use $0$ for the label $0000$ and $\delta_{k, 0}$ for its indicator, which is one at $k=0$ and zero otherwise. Equations~\eqref{eq:s:fourier_coefficients} and \eqref{eq:s:fourier_groups} give
\begin{equation}
	\label{eq:s:transferweights}
	\begin{aligned}
		f_k(\theta)&=\delta_{k, 0}+
		\frac{(e^{8\mathrm{i}\theta}-1)\alpha_k+(e^{-8\mathrm{i}\theta}-1)\beta_k}{16}, \\
		a(\theta)&=\tfrac14\sin^2(4\theta), \qquad q(\theta)=1-a(\theta), \qquad b(\theta)=\tfrac18\sin(8\theta).
	\end{aligned}
\end{equation}
At a given angle we write $q$, $a$ and $b$ for these three functions. The zero label gives $q$. The other labels give three $-a$, four $a$, four $\mathrm{i}b$ and four $-\mathrm{i}b$, with the individual labels listed in equation~\eqref{eq:s:fourier_groups}.

Let $C_L$ be a ring of $L\ge3$ spins, with its bonds numbered $e=1, \ldots, L$. A selection containing any bond must contain its neighbors to make the selected bond count even at both ends. This propagates around the ring, so the only choices are the whole ring and the empty selection. In each of the four selections of equation~\eqref{eq:s:kernel_formula} this choice is shared by every bond. All bonds thus have the same label $k$. Write $q_e=q(\theta_e)$, $a_e=a(\theta_e)$ and $b_e=b(\theta_e)$ for the weights on bond $e$. Grouping the sixteen terms using equation~\eqref{eq:s:transferweights} gives
\begin{equation}
	\label{eq:s:unequalring}
	\begin{aligned}
		\Ptwo(C_L)&=\sum_{k\in\mathbb F_2^4}\prod_{e=1}^L f_k(\theta_e)\\
		&=\prod_e q_e+\bigl[4+3(-1)^L\bigr]\prod_e a_e+8\cos(\pi L/2)\prod_e b_e .
	\end{aligned}
\end{equation}
The three labels with $-a$ give $3(-1)^L\prod_ea_e$. The last term comes from $4[\mathrm{i}^L+(-\mathrm{i})^L]\prod_e b_e$, and $\pm\mathrm{i}=e^{\pm\mathrm{i}\pi/2}$ turns the bracket into $2\cos(\pi L/2)$. It vanishes for an odd number of bonds, which is why reversing bond signs cannot change the purity of an odd ring. We return to signs in Section~\ref{sec:s:signs}. Removing bond $L$ leaves an open path with $L-1$ independent bond supports and purity $\prod_{e=1}^{L-1}q_e$ by equation~\eqref{eq:s:independent_product}~\cite{JhaGadge2026}. For three spins at $\theta=\pi/8$, the path gives $(3/4)^2=9/16$. The triangle adds one loop choice and gives $(3/4)^3+(1/4)^3=7/16$ by equation~\eqref{eq:s:unequalring}.

Now join two triangles, as in main-text Fig.~1b. When the triangles $(1, 2, 3)$ and $(3, 4, 5)$ meet at spin $3$, every bond belongs to just one triangle. Every selected bond contributes two ends, so the total count of selected bond ends within each triangle is even. The two unshared spins of each triangle must each have an even count. The count at spin $3$ is therefore even within each triangle. Within each selection, either triangle can therefore be included or omitted independently. In the triangles $(1, 2, 3)$ and $(2, 3, 4)$, the common bond is $(2, 3)$. If the labels of the triangles are $u=1000$ and $v=1100$, that bond cancels in the first selection and survives in the second. Its label is $u\oplus v=0100$. The triangles form a basis in both cases because each has its own bond and the number of independent identities is $\nu=m-N+1=2$ for these connected graphs (Section~S2.C). At a common angle $\theta$, abbreviate $f_k=f_k(\theta)$ and use superscripts $\mathrm{vertex}$ and $\mathrm{edge}$ for the two types of join. Summing over $u, v\in\mathbb F_2^4$ in equation~\eqref{eq:s:kernel_formula} gives
\begin{equation}
	\label{eq:s:overlappingloops}
	\begin{aligned}
		\Ptwo^{\mathrm{vertex}}&=\sum_{u, v}f_u^3 f_v^3=(q^3+a^3)^2, \\
		\Ptwo^{\mathrm{edge}}&=\sum_{u, v}f_u^2 f_v^2 f_{u\oplus v}.
	\end{aligned}
\end{equation}
In the second sum the shared bond contributes once, with a weight that depends on both labels. In the first, purity factorizes even if the shared spin is entangled with others.

The sawtooth chain in main-text Fig.~2a repeats the vertex-sharing construction along a line. For $n_\triangle$ triangles, each triangle after the first adds two spins, so $N=2n_\triangle+1$. Repeated use of equation~\eqref{eq:s:overlappingloops} gives $\Ptwo=(q^3+a^3)^{n_\triangle}$. More generally, suppose each bond is on at most one simple loop, a closed path that visits each spin only once before returning to its start. A nonempty selection with even counts contains such a loop. Follow selected bonds until a spin is revisited. At each new spin, the even count leaves another selected bond to follow. The segment between two visits to the same spin is a loop. Remove its bonds and repeat. Removing a loop preserves even counts everywhere. The loops therefore generate every identity and are independent because their bonds are disjoint. The purity is one ring factor from equation~\eqref{eq:s:unequalring} per loop and one $q_e$ for each bond outside all loops. Evaluating the factors takes work proportional to the number of bonds, denoted $O(m)$.

The loops can also be found in $O(m)$ work. Starting from the bond list, group the bonds touching each spin and scan each group once. Keep the bond that first reaches each new spin, starting a new tree wherever needed. This builds a spanning forest of the spins that carry bonds (Section~S2.C). Record the number of bonds from each spin to its tree root and the next spin on that path. For a bond outside the forest, recover the tree path between its ends by moving the endpoint farther from the root one bond toward it. At equal distances, move both endpoints. Stop when they meet. Each step visits a bond of that path, and different loops have disjoint bonds, so listing all loops also takes $O(m)$ work.

\subsection{Open chains and ladders with unequal angles}

When neighboring loops share a bond, equation~\eqref{eq:s:overlappingloops} tells us which labels must meet in one factor. The next-nearest-neighbor chain has spins $j=1, \ldots, N$, with bonds $(j, j+1)$ between nearest neighbors and $(j, j+2)$ between next-nearest neighbors. The ladder has $L$ rungs and $N=2L$ spins. Spin $(r, \ell)$ sits on rung $r$ and leg $\ell=1, 2$. A rung bond joins the two spins at $r$, and a leg bond joins consecutive rungs on the same leg. We use $\mathrm{ch}$ for the chain, $\mathrm{lad}$ for the ladder, $\mathrm O$ for open ends and $\mathrm P$ for periodic ends.

Let $J_{ij}(t)$ denote the coupling on chain bond $(i, j)$, $J_r^\perp(t)$ the rung coupling and $J_{r, \ell}^\parallel(t)$ the leg coupling from rung $r$ to rung $r+1$ on leg $\ell$. Their integrated angles are $\theta_{ij}$, $\theta_r^\perp$ and $\theta_{r, \ell}^\parallel$, respectively. The open-chain and open-ladder Hamiltonians extending main-text equation~(10) are
\begin{equation}
	\label{eq:s:transfermodels}
	\begin{aligned}
		H_{\mathrm{ch}}^{\mathrm O}(t)&=\sum_{j=1}^{N-1}J_{j, j+1}(t)Z_jZ_{j+1}
		+\sum_{j=1}^{N-2}J_{j, j+2}(t)Z_jZ_{j+2}, \\
		H_{\mathrm{lad}}^{\mathrm O}(t)&=\sum_{r=1}^{L}J_r^\perp(t)Z_{r, 1}Z_{r, 2}
		+\sum_{r=1}^{L-1}\sum_{\ell=1}^{2}J_{r, \ell}^\parallel(t)Z_{r, \ell}Z_{r+1, \ell}.
	\end{aligned}
\end{equation}
The open-chain formulas below take $N\ge2$. For $N=1$ there are no bonds and $\Ptwo=1$. The open ladder starts at $L=1$, a single rung.

In the chain of equation~\eqref{eq:s:transfermodels}, start from the path of nearest-neighbor bonds. Each of the $N-2$ longer bonds $(j, j+2)$ closes the triangle $(j, j+1, j+2)$. It appears only in that triangle, so these triangles are the independent identities obtained by adding bonds to the tree of the nearest-neighbor path (Section~S2.C). Give each triangle $j=1, \ldots, N-2$ the four-bit label $k_j$ and set $k_0=k_{N-1}=0$ for the missing triangles at the ends. Then bond $(j, j+1)$ carries $k_{j-1}\oplus k_j$, and bond $(j, j+2)$ carries $k_j$.

\begin{figure}[!htb]
	\centering
	\includegraphics[width=\linewidth]{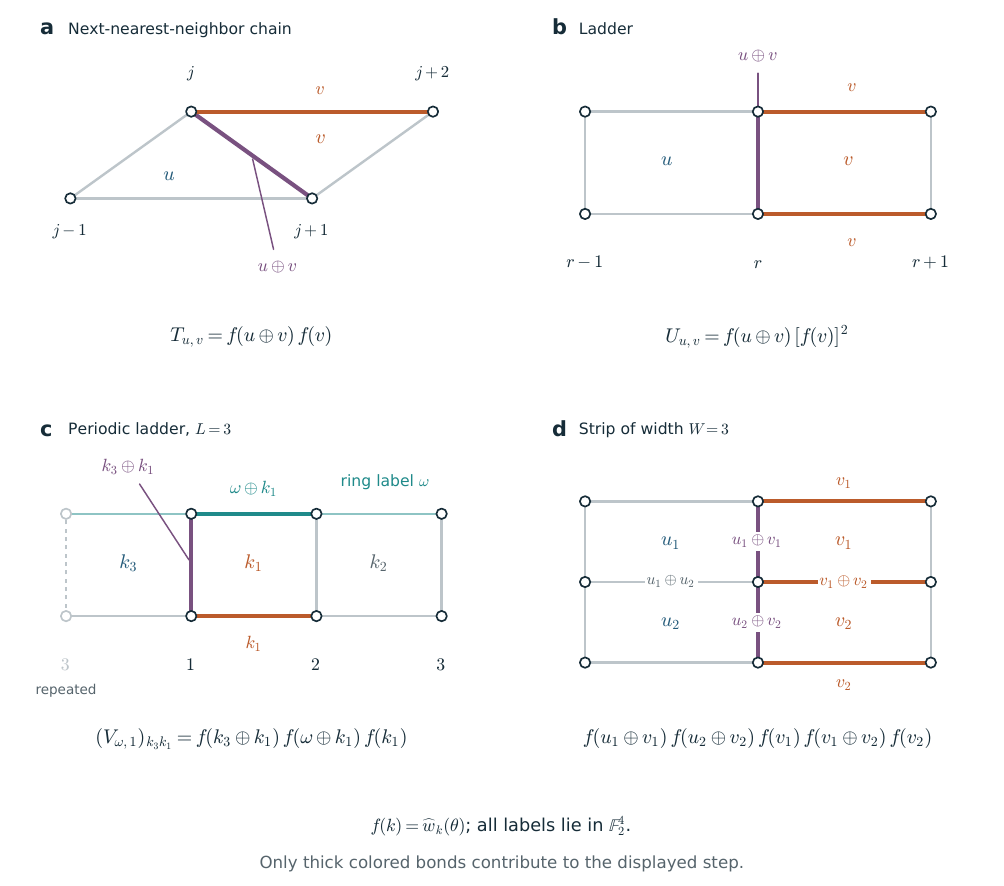}
	\caption{\textbf{Which bonds enter a transfer step.} Each loop label has four bits, one per selection in equation~\eqref{eq:s:kernel_formula}. In panels a and b, $u$ and $v$ are the previous and current loop labels of equation~\eqref{eq:s:opensteps}. \textbf{a}, The triangle contributes a nearest-neighbor bond labeled $u\oplus v$ and a longer bond labeled $v$. \textbf{b}, The square contributes a rung labeled $u\oplus v$ and two leg bonds labeled $v$. Only the colored bonds enter each of these steps. \textbf{c}, On the periodic ladder, square $L$ wraps from the last rung to rung $1$. The independent ring along the upper leg (leg 1) has label $\omega$ and is shown in teal. The first-step matrix $V_{\omega, 1}$ uses row $k_L$ and column $k_1$ and multiplies the weights of the three thick bonds. The trace in equation~\eqref{eq:s:periodiccontractions} identifies the starting and ending labels of the full product. \textbf{d}, On the strip, $u_1, u_2$ label the upper and lower squares in the previous column on the left, and $v_1, v_2$ do the same for the current column on the right. The central vertical bonds combine labels across columns. The middle horizontal bond to the right combines the two current labels. Labels inside loops mark their inclusion in the four selections. Labels beside bonds are weight arguments.}
	\label{fig:s:transfers}
\end{figure}

For the ladder, the rungs and leg 1 form a tree. Each of the $L-1$ leg-2 bonds closes one square, so the squares are a basis. Square $r$ consists of rungs $r$ and $r+1$ and the two leg bonds between them. Use $k_r$ for its label, with $k_0=k_L=0$ at the open ends. Rung $r$ carries $k_{r-1}\oplus k_r$, and both leg bonds leaving it for rung $r+1$ carry $k_r$. These assignments are shown in Fig.~\ref{fig:s:transfers}a, b. If there are no loops, the sum counts one empty assignment. A product over no bonds equals one. Equation~\eqref{eq:s:kernel_formula} gives
\begin{equation}
	\label{eq:s:openkernels}
	\begin{aligned}
		\Ptwo^{\mathrm{ch}, \mathrm O}
		&=\sum_{k_1, \ldots, k_{N-2}}\prod_{j=1}^{N-1}f_{k_{j-1}\oplus k_j}(\theta_{j, j+1})
		\prod_{j=1}^{N-2}f_{k_j}(\theta_{j, j+2}), \\
		\Ptwo^{\mathrm{lad}, \mathrm O}
		&=\sum_{k_1, \ldots, k_{L-1}}\prod_{r=1}^{L}f_{k_{r-1}\oplus k_r}(\theta_r^\perp)
		\prod_{r=1}^{L-1}\prod_{\ell=1}^2 f_{k_r}(\theta_{r, \ell}^\parallel).
	\end{aligned}
\end{equation}
Each summed label has sixteen values. In the chain, process triangle $j$ with the previous label $u=k_{j-1}$ and the current label $v=k_j$. In the ladder, do the same for square $r$. In either case the current loop supplies its left shared bond and its forward bonds. The right shared bond is counted in the next step. Put the weights for one step into row $u$ and column $v$ of the chain matrix $T_j$ or the ladder matrix $U_r$. The column vectors $f^{\mathrm{ch}}$ and $f^{\mathrm{lad}}$ supply the last nearest-neighbor bond or rung, whose right loop is missing. Equation~\eqref{eq:s:openkernels} then groups into
\begin{equation}
	\label{eq:s:opensteps}
	\begin{aligned}
		(T_j)_{uv}&=f_{u\oplus v}(\theta_{j, j+1})f_v(\theta_{j, j+2}), &
		f_u^{\mathrm{ch}}&=f_u(\theta_{N-1, N}), \\
		(U_r)_{uv}&=f_{u\oplus v}(\theta_r^\perp)f_v(\theta_{r, 1}^\parallel)f_v(\theta_{r, 2}^\parallel), &
		f_u^{\mathrm{lad}}&=f_u(\theta_L^\perp).
	\end{aligned}
\end{equation}
For the chain, let $\rho_j(v)$ be the partial sum through triangle $j$ at fixed last label $v$. Equation~\eqref{eq:s:opensteps} gives $\rho_j(v)=\sum_u\rho_{j-1}(u)(T_j)_{uv}$, starting from $\rho_0(u)=\delta_{u, 0}$. This matrix multiplication transfers the partial sum to the next loop, hence the name \textit{transfer matrix}. Write $e_0^T$ for the row with a one at the zero label and zeros elsewhere. The superscript $T$ transposes a column into a row without complex conjugation. Multiplying the step matrices and then the final column sums the remaining labels. A product with no step matrices equals the identity matrix. Thus
\begin{equation}
	\label{eq:s:opencontractions}
	\begin{aligned}
		\Ptwo^{\mathrm{ch}, \mathrm O}&=e_0^T T_1\cdots T_{N-2}f^{\mathrm{ch}}, \\
		\Ptwo^{\mathrm{lad}, \mathrm O}&=e_0^T U_1\cdots U_{L-1}f^{\mathrm{lad}}.
	\end{aligned}
\end{equation}

Figure~\ref{fig:s:transfers} uses a common bond angle $\theta$ and writes $f(k)=f_k(\theta)$. In panels a and b, $T=T_j$ and $U=U_r$, respectively, at this angle. Panel c previews a periodic ladder with $L=3$ rungs. There $k_r$ labels the square from rung $r$ to the next rung, so $k_L=k_3$ labels the square wrapping to rung $1$. The label $\omega$ belongs to the ring along leg 1, and $V_{\omega, 1}$ is the first step at fixed $\omega$. In panel d, $(u_1, u_2)$ and $(v_1, v_2)$ list the previous and current square labels from top to bottom.

For four chain spins, the first step in equation~\eqref{eq:s:opencontractions} gives $(T_1)_{0u}$, the second gives $(T_2)_{uv}$ and the final column gives $f_v^{\mathrm{ch}}$. Summing their product over $u$ and $v$ includes all five bonds, with $(2, 3)$ in the second step carrying $u\oplus v$. Taking one angle on all bonds recovers the shared-edge sum of equation~\eqref{eq:s:overlappingloops}. At that same angle, a single triangle or square takes one step and gives $\sum_v f_v^3=q^3+a^3$ or $\sum_v f_v^4=q^4+7a^4+8b^4$, respectively, as in equation~\eqref{eq:s:unequalring}. For a two-spin chain or a single rung, equation~\eqref{eq:s:opencontractions} therefore selects $q$ at the angle of that bond.

The same assignment extends the ladder step to an open strip of $W$ spins in each of $L$ columns, with nearest-neighbor bonds along the rows and columns. Its $(W-1)(L-1)$ elementary squares are independent. In any nonempty subset, the left edge of a square in the leftmost selected column occurs only once. This number of squares also equals $\nu=m-WL+1$ by the bond count of main-text Methods Sec.~A\,1. Each step handles the $W-1$ squares between consecutive spin columns, whose labels together have $16^{W-1}$ possibilities.

Figure~\ref{fig:s:transfers}d shows $W=3$. From top to bottom, write $u_1, u_2$ for the previous two square labels and $v_1, v_2$ for the current two. The two vertical bonds in the central spin column carry $u_1\oplus v_1$ and $u_2\oplus v_2$. The three horizontal bonds to the right carry $v_1$, $v_1\oplus v_2$ and $v_2$. At the middle spin, the label $u_1\oplus u_2$ on the incoming horizontal bond adds to the two vertical labels to give $v_1\oplus v_2$, so the outgoing horizontal bond restores the zero sum of equation~\eqref{eq:s:kernel_spin_sum}. The five weights give the matrix entry with row $(u_1, u_2)$ and column $(v_1, v_2)$. The matrix is $256\times256$, compared with $16\times16$ for the ladder in panel b.

As in equation~\eqref{eq:s:opencontractions}, the row at the left end selects zero labels for the missing squares. At the right end the final column supplies the vertical bonds, labeled by the last squares alone. For $W=3$, let $\theta_{\mathrm{top}}$ and $\theta_{\mathrm{bottom}}$ be the upper and lower bond angles in the last spin column. With last square labels $u_1, u_2$, the final entry is $f_{u_1}(\theta_{\mathrm{top}})f_{u_2}(\theta_{\mathrm{bottom}})$. At fixed width each matrix step covers one column of squares, so the work is proportional to $L$.

\subsection{Periodic ends and the extra ring}

Closing the ends changes which loop precedes the first step. It also adds an independent ring around the system. For the chain in equation~\eqref{eq:s:transfermodels}, extend both sums to $N$ and identify site $j+N$ with $j$. For the ladder, extend the leg sum to $L$ and identify rung $L+1$ with rung $1$. Distinct bonds require $N\ge5$ and $L\ge3$, respectively, as specified after main-text equation~(10).

The periodic chain has $m=2N$ bonds and $\nu=m-N+1=N+1$ identities in a basis. Choose the $N$ consecutive triangles and the full nearest-neighbor ring. Each triangle has a longer bond unique to it, so the extra ring is independent of the triangles. Give it a four-bit label $\omega$. The triangle labels wrap, so $k_0=k_N$. The nearest-neighbor bond $(j, j+1)$ now carries $\omega\oplus k_{j-1}\oplus k_j$, while the longer bond $(j, j+2)$ still carries $k_j$.

The periodic ladder has $3L$ bonds on $2L$ spins and thus $L+1$ independent identities. Choose the $L$ consecutive squares and the ring along leg 1, with label $\omega$. The unique leg-2 bond of each square makes this a basis. Adding all the squares cancels every rung and leaves both legs. Adding the leg-1 ring then leaves the leg-2 ring, so that ring already follows from the chosen basis. Here $k_0=k_L$. Rung $r$ carries $k_{r-1}\oplus k_r$, the leg-1 bond from rung $r$ to $r+1$ carries $\omega\oplus k_r$, and the leg-2 bond carries $k_r$. Figure~\ref{fig:s:transfers}c shows these three labels on the first step of the three-rung ladder, for which the wrapping square has $k_L=k_3$.

As in equation~\eqref{eq:s:opensteps}, let $u$ and $v$ be the previous and current loop labels. The chain step is $T_{\omega, j}$ and the ladder step is $V_{\omega, r}$, with one $\omega$ held fixed throughout each product. The last loop label is both the starting row and the ending column, so summing it gives the trace $\operatorname{Tr}$, the sum of the diagonal entries of the product. We then sum over the separate ring label,
\begin{equation}
	\label{eq:s:periodiccontractions}
	\begin{aligned}
		(T_{\omega, j})_{uv}&=f_{\omega\oplus u\oplus v}(\theta_{j, j+1})f_v(\theta_{j, j+2}), \\
		(V_{\omega, r})_{uv}&=\textcolor[HTML]{795180}{f_{u\oplus v}(\theta_r^\perp)}
\textcolor[HTML]{1F8A8A}{f_{\omega\oplus v}(\theta_{r, 1}^\parallel)}
\textcolor[HTML]{BB5B2B}{f_v(\theta_{r, 2}^\parallel)}, \\
		\Ptwo^{\mathrm{ch}, \mathrm P}&=\sum_{\omega\in\mathbb F_2^4}\operatorname{Tr}(T_{\omega, 1}\cdots T_{\omega, N}), \\
		\Ptwo^{\mathrm{lad}, \mathrm P}&=\sum_{\omega\in\mathbb F_2^4}\operatorname{Tr}(V_{\omega, 1}\cdots V_{\omega, L}).
	\end{aligned}
\end{equation}
The three colored factors of $V_{\omega, r}$ are the weights of the rung, the leg-1 bond and the leg-2 bond drawn in the same colors in Fig.~\ref{fig:s:transfers}c. For example, at fixed $\omega$ on the ladder in Fig.~\ref{fig:s:transfers}c, the trace sums $(V_{\omega, 1})_{k_3k_1}(V_{\omega, 2})_{k_1k_2}(V_{\omega, 3})_{k_2k_3}$ over $k_1, k_2, k_3$. The last column index $k_3$ closes the sequence. The outer sum in equation~\eqref{eq:s:periodiccontractions} runs over the sixteen values of $\omega$. The sum counts each assignment once because its leg-2 labels recover the $k_r$ and the bitwise sum of the two leg labels from any rung recovers $\omega$.

The open and periodic products use fixed-size matrices, so they take work proportional to $N$ for arbitrary bond angles of either sign. When the same angles enter the same bond positions at every step, the products become powers, as in main-text equation~(11) for open ends. Starting with the step matrix, repeatedly square it to obtain powers with exponents $1, 2, 4, \ldots$. Multiplying the powers selected by the nonzero binary digits of the desired exponent takes $O(\log N)$ matrix multiplications (main-text Table~II). We next show how to reduce the matrices for the open benchmarks and use their eigenvalues to find the magic per spin.

\subsection{Five real components for the open chain}

The open-chain matrix in equation~\eqref{eq:s:opensteps} already has fixed size. A second representation makes its reduction especially simple. Let $\theta_1$ and $\theta_2$ be the angles common to all nearest- and next-nearest-neighbor bonds, respectively. Both can have either sign. For constant nearest-neighbor coupling $J_1$ and next-nearest-neighbor coupling $J_2$, the angles are $\theta_1=J_1t$ and $\theta_2=J_2t$, as in main-text equation~(10). Write $w_1=w_{\theta_1}$ and $w_2=w_{\theta_2}$ for the original weights of equation~\eqref{eq:s:sixteen_weights}, before the Fourier transform.

Return to the spin average in equation~\eqref{eq:s:uniform_weights}, with the four-bit spin label $\sigma_j$ on spin $j$. Set $d_j=\sigma_j\oplus\sigma_{j+1}$ for $j=1, \ldots, N-1$. The bond between $j$ and $j+1$ reads $d_j$, and the longer bond from $j$ to $j+2$ reads $d_j\oplus d_{j+1}$, since $\sigma_{j+1}$ cancels. Choosing $\sigma_1$ and all the $d_j$ fixes the entire sequence of spin labels, so summing over $\sigma_1$ gives a factor of sixteen. For row and column labels $u, v\in\mathbb F_2^4$ now ranging over the $d_j$, set $M_{uv}=w_2(u\oplus v)w_1(v)$. In the matrix product below, $w_1$ is the column of nearest-neighbor weights and $\mathbf 1$ is the column of sixteen ones. The first bond contributes $w_1^T$, and step $j=1, \ldots, N-2$ contributes the weights of $(j+1, j+2)$ and $(j, j+2)$,
\begin{equation}
	\label{eq:s:chaindual}
	\begin{aligned}
		\Ptwo^{\mathrm{ch}, \mathrm O}
		&=16^{1-N}\sum_{d_1, \ldots, d_{N-1}}
		\prod_{j=1}^{N-1}w_1(d_j)\prod_{j=1}^{N-2}w_2(d_j\oplus d_{j+1})\\
		&=16^{1-N}w_1^T M^{N-2}\mathbf 1.
	\end{aligned}
\end{equation}
The normalization is $16^{1-N}$ because there are $N-1$ independent $d_j$. The first and last vectors close the product without conjugating the phase weights.

In equation~\eqref{eq:s:sixteen_weights}, only the arguments $A=1010$ and $B=1101$ can carry phases different from one. Let $C=A\oplus B=0111$ and let $\mathcal R=\mathbb F_2^4\setminus\{0, A, B, C\}$ be the other twelve labels. Starting from $\mathbf 1$, the columns generated by $M$ have real entries at $0$ and $C$, conjugate entries at $A$ and $B$, and a common real value on $\mathcal R$. We encode such a column by five real numbers $x=(x_0, x_R, x_I, x_C, x_o)^T$, where $x_R$ and $x_I$ are the real and imaginary parts of the entry at $A$ and $x_o$ is the common value. The map $E_5$ reconstructs the sixteen entries,
\begin{equation}
	\label{eq:s:chainlift}
	\begin{aligned}
		(E_5x)_0&=x_0, &(E_5x)_A&=x_R+\mathrm{i}x_I, &(E_5x)_B&=x_R-\mathrm{i}x_I, \\
		(E_5x)_C&=x_C, &(E_5x)_u&=x_o\quad (u\in\mathcal R).
	\end{aligned}
\end{equation}
To see why the pattern survives multiplication by $M$ in equation~\eqref{eq:s:chaindual}, apply its entries $w_2(u\oplus v)w_1(v)$ to the column in equation~\eqref{eq:s:chainlift}. The four labels $0$, $A$, $B$ and $C$ are closed under addition, so in these four rows the twelve columns in $\mathcal R$ have unit weight and contribute $12x_o$. In row $0$, column $A$ picks up $e^{8\mathrm{i}(\theta_1+\theta_2)}$ and column $B$ its conjugate. In row $A$, columns $0$ and $C$ carry opposite phases $e^{8\mathrm{i}\theta_2}$ and $e^{-8\mathrm{i}\theta_2}$, while columns $A$ and $B$ together give $2\operatorname{Re}[e^{8\mathrm{i}\theta_1}(x_R+\mathrm{i}x_I)]$, with $\operatorname{Re}$ denoting the real part. Row $B$ gives the conjugate of row $A$. In row $C$, $C\oplus A=B$ and $C\oplus B=A$, so columns $A$ and $B$ carry $e^{8\mathrm{i}(\theta_1-\theta_2)}$ and its conjugate. For any $u\in\mathcal R$, both $u\oplus A$ and $u\oplus B$ lie in $\mathcal R$. Thus among the twelve columns indexed by $\mathcal R$ there are ten unit weights and the two opposite phases from $w_2$.

Define $c_j=\cos(8\theta_j)$ and $s_j=\sin(8\theta_j)$ for bond type $j=1, 2$, and $c_\pm=\cos[8(\theta_1\pm\theta_2)]$, $s_\pm=\sin[8(\theta_1\pm\theta_2)]$. The real matrix $B_5$ updates the five coordinates because $ME_5=E_5B_5$. The rows are
\begin{equation}
	\label{eq:s:chainfive}
	B_5=\begin{pmatrix}
		1&2c_+&-2s_+&1&12\\
		c_2&2c_1&-2s_1&c_2&12\\
		s_2&0&0&-s_2&0\\
		1&2c_-&-2s_-&1&12\\
		1&2c_1&-2s_1&1&10+2c_2
	\end{pmatrix}.
\end{equation}
For instance, the imaginary part in row $A$ is $s_2(x_0-x_C)$, which gives the third row. At the two ends of equation~\eqref{eq:s:chaindual}, write $\mathbf 1=E_5 v_5$ with $v_5=(1, 1, 0, 1, 1)^T$, and $\ell_5^T=w_1^TE_5=(1, 2c_1, -2s_1, 1, 12)$. Using the update of equation~\eqref{eq:s:chainfive} at each step gives the reduced purity,
\begin{equation}
	\label{eq:s:chainfivepurity}
	\Ptwo^{\mathrm{ch}, \mathrm O}(N, \theta_1, \theta_2)=16^{1-N}\ell_5^TB_5^{N-2}v_5.
\end{equation}
This formula includes the uniform benchmark $\theta_1=\theta_2=\theta$ and the signed benchmark $\theta_1=-\theta_2$. It also gives the single-bond result at $N=2$ because $16^{-1}\ell_5^Tv_5=(14+2c_1)/16=q(\theta_1)$.

\subsection{Three real components for the open ladder}

For a ladder with the same angle $\theta$ on every bond, the open step of equation~\eqref{eq:s:opensteps} has $U_{uv}=f_{u\oplus v}f_v^2$, where $f_k=f_k(\theta)$. We can group the columns directly by their Fourier labels. Write $\mathcal H=\{k:\alpha_k=\beta_k\}$ and $\mathcal I=\{k:\alpha_k=-\beta_k\}$ using equation~\eqref{eq:s:transferweights}. These sets each have eight labels, since $\alpha_k\beta_k=(-1)^{k\cdot C}$ with the nonzero bit string $C=A\oplus B$, and the labels with $k\cdot C=0$ and $k\cdot C=1$ are paired by flipping one bit of $k$ at a position where $C$ has a one. Adding two labels from the same set gives a label in $\mathcal H$. Adding one from each gives a label in $\mathcal I$.

Let $\delta$ be the column with entry $\delta_{k, 0}$. Define two other columns $h$ and $g$ by $h_k=\alpha_k$ on $\mathcal H$ and zero elsewhere, and $g_k=\alpha_k$ on $\mathcal I$ and zero elsewhere. The scalar weights $q$, $a$ and $b$ are those of equation~\eqref{eq:s:transferweights}. Grouping that equation by the two sets gives the column $f$ of all sixteen weights,
\begin{equation}
	\label{eq:s:laddercharacters}
	f=\delta-ah+\mathrm{i}bg .
\end{equation}
For label functions $F$ and $G$, define the convolution $(F*G)_u=\sum_v F_{u\oplus v}G_v$ as a sum over the sixteen labels. The sign rule $\alpha_{u\oplus v}\alpha_v=\alpha_u$ and the addition rule for $\mathcal H$ and $\mathcal I$ give $h*h=g*g=8h$ and $h*g=8g$. For example, if $u\in\mathcal H$, all eight $v\in\mathcal H$ give $\alpha_u$ in $(h*h)_u$. If $u\in\mathcal I$, none of those terms survive.

We represent the columns reached by the ladder product using the three columns of $E_3=(\delta, \ h-\delta, \ \mathrm{i}bg)$. The second column can be nonzero only on the seven nonzero labels in $\mathcal H$ and the third only on the eight labels in $\mathcal I$. For a column $F$, take powers and products of columns entry by entry. Then $UF=f*(f^2 F)$. The factor $f_v^2$ is $q^2$ at $v=0$, $a^2$ on the other labels of $\mathcal H$ and $-b^2$ on $\mathcal I$. The identities $f^2\delta=q^2\delta$ and $\delta*F=F*\delta=F$ for any column $F$ reduce $U\delta$ to $q^2f$. Writing $h=(h-\delta)+\delta$ in equation~\eqref{eq:s:laddercharacters} puts $f$ in the form $q\delta-a(h-\delta)+\mathrm{i}bg$, and $q^2$ times this is the first line below. Applying $U$ to $h-\delta$ gives $a^2(f*h-f)$. By equation~\eqref{eq:s:laddercharacters}, $f*h=(1-8a)h+8\mathrm{i}bg$. Subtracting $f$ and expressing the answer in the three columns of $E_3$ gives the second line below. The third uses $f*g=(1-8a)g+8\mathrm{i}bh$ together with the factor $-b^2$ on $\mathcal I$. Collecting the three results gives
\begin{equation}
	\label{eq:s:ladderintertwining}
	\begin{aligned}
		U\delta&=q^3\delta-aq^2(h-\delta)+q^2(\mathrm{i}bg), \\
		U(h-\delta)&=-7a^3\delta+a^2(1-7a)(h-\delta)+7a^2(\mathrm{i}bg), \\
		U(\mathrm{i}bg)&=8b^4\delta+8b^4(h-\delta)+b^2(8a-1)(\mathrm{i}bg).
	\end{aligned}
\end{equation}
Each line of equation~\eqref{eq:s:ladderintertwining} is one column of the real step matrix $K_3$ satisfying $UE_3=E_3K_3$. The starting row gives $e_0^T E_3=(1, 0, 0)$, and the final column $f$ equals $E_3(q, -a, 1)^T$ by equation~\eqref{eq:s:laddercharacters}. Inserting these two ends in equation~\eqref{eq:s:opencontractions} yields
\begin{equation}
	\label{eq:s:ladderthree}
	\begin{aligned}
		K_3&=\begin{pmatrix}
			q^3&-7a^3&8b^4\\
			-aq^2&a^2(1-7a)&8b^4\\
			q^2&7a^2&b^2(8a-1)
		\end{pmatrix}, \\
		\Ptwo^{\mathrm{lad}, \mathrm O}(L, \theta)
		&=\begin{pmatrix}1&0&0\end{pmatrix} K_3^{L-1}
		\begin{pmatrix}q\\-a\\1\end{pmatrix}.
	\end{aligned}
\end{equation}
Equation~\eqref{eq:s:transferweights} gives $b^2=a(1-4a)/4$, so the entries of $K_3$ depend only on $a$. When $b=0$, the third column of $E_3$ vanishes. The update and the two end identities still hold because the derivation never divides by $b$. We use this simplification below at $\theta=\pi/8$.

\subsection{Boundary effects and the magic per spin}

The bulk density is the limit $\mu=\lim_{N\to\infty}M_2/N$ at a fixed time and fixed couplings, when it exists. Two facts connect the finite products to this limit. Changing finitely many end bonds changes the total magic by a bounded amount. Within either open family one can then obtain the bulk density from the exponential rate of the purity as the system grows.

\subsubsection{One added bond changes the magic by at most one bit}

Use the purity and magic of equation~\eqref{eq:s:purity_normalization}. Apply a rotation $U=e^{-\mathrm{i}\varphi Q}$ to a pure state $\ket\psi$, where $Q$ is a Hermitian Pauli string and $\varphi$ is the rotation angle. For an unsigned Pauli string $P$ in the purity sum, its expectation is unchanged if it commutes with $Q$. If $PQ=-QP$, pair $P$ with the Hermitian signed Pauli string $R=\mathrm{i}QP$. For example, $Q=Z_iZ_j$ and $P=X_i$ give $R=-Y_iZ_j$. Write $x=\langle P\rangle_\psi$, $y=\langle R\rangle_\psi$ for their real expectations. Since $Q^2=I$, $U=\cos\varphi\,I-\mathrm{i}\sin\varphi\,Q$. Multiplying out the conjugation gives $U^\dagger P U=P\cos(2\varphi)+R\sin(2\varphi)$ and $U^\dagger R U=R\cos(2\varphi)-P\sin(2\varphi)$. The gate rotates $(x, y)$ and preserves $x^2+y^2$. Also $\mathrm{i}QR=-P$, so the anticommuting Pauli strings split into disjoint pairs up to sign, which drops out of their fourth powers. Using $2x^2y^2\ge0$ and $(x^2-y^2)^2\ge0$ gives the bounds on both the original and rotated fourth powers,
\begin{equation}
	\label{eq:s:rotationbound}
	\begin{aligned}
		\tfrac12(x^2+y^2)^2&\le x^4+y^4\le(x^2+y^2)^2, \\
		\tfrac12\Ptwo(\psi)&\le\Ptwo(U\psi)\le2\Ptwo(\psi).
	\end{aligned}
\end{equation}
The second line sums the factor-of-two bound over the pairs and the unchanged commuting terms. Taking the negative base-two logarithm gives the one-bit bound. Magic adds for separate blocks because their purities multiply, as shown in equation~\eqref{eq:s:tensor_purity}.

Let $A_n$ be the magic of the open chain of $n$ spins or the open ladder of $n$ rungs, with $A_0=0$. Fix the angles common to each bond type. Joining open blocks of sizes $n$ and $n'$ adds the crossing nearest-neighbor bond and up to two longer bonds in the chain, or the two crossing leg bonds in the ladder. The rotations commute with the evolution within each block. With $C_{\mathrm b}=3$ for the chain and $C_{\mathrm b}=2$ for the ladder, equation~\eqref{eq:s:rotationbound} gives $|A_{n+n'}-A_n-A_{n'}|\le C_{\mathrm b}$. Fix a block size $n_0\ge1$ and write $n=p n_0+n_1$ with $p$ whole blocks and a remainder of size $0\le n_1<n_0$. Repeated joining gives $|A_n-pA_{n_0}-A_{n_1}|\le p C_{\mathrm b}$. At fixed $n_0$, the remainder is bounded and $p/n\to1/n_0$. Thus the lower and upper limits of the magic per spin in the chain or per rung in the ladder obey
\begin{equation}
	\label{eq:s:almostadditive}
	\frac{A_{n_0}-C_{\mathrm b}}{n_0}\le\liminf_{n\to\infty}\frac{A_n}{n}
	\le\limsup_{n\to\infty}\frac{A_n}{n}\le\frac{A_{n_0}+C_{\mathrm b}}{n_0}.
\end{equation}
The gap is at most $2C_{\mathrm b}/n_0$ for every $n_0$, so $A_n/n$ converges. The limit is finite because $2^{-N}\le\Ptwo\le1$: the identity supplies the lower bound and the second moment in equation~\eqref{eq:s:purity_normalization} bounds the fourth moment from above. Each ladder rung contains two spins, so its density per spin is half the limit per rung.

Closing the chain adds three bonds across the open ends, and closing the ladder adds two. Write $M_{2, \mathrm{ch}}^{\mathrm O}$ and $M_{2, \mathrm{ch}}^{\mathrm P}$ for the magic of the chain at the same size with open and periodic ends, and use $\mathrm{lad}$ for the ladder values. Equation~\eqref{eq:s:rotationbound} gives
\begin{equation}
	\label{eq:s:finiteclosures}
	\left|M_{2, \mathrm{ch}}^{\mathrm P}-M_{2, \mathrm{ch}}^{\mathrm O}\right|\le3, \qquad
	\left|M_{2, \mathrm{lad}}^{\mathrm P}-M_{2, \mathrm{lad}}^{\mathrm O}\right|\le2.
\end{equation}
The differences in equation~\eqref{eq:s:finiteclosures} vanish after division by $N$ at large size. Setting $n_0=N$ in equation~\eqref{eq:s:almostadditive} bounds the error of the open magic per spin relative to its limit by $3/N$ for the chain. For the ladder, $n_0=L$ bounds the error per rung by $2/L$, which is $1/L=2/N$ per spin.

\subsubsection{Selecting the eigenvalue with the end vectors}

Suppose the step matrix $D$ has a complete basis of right eigenvectors $R_j$ with eigenvalues $\lambda_j$, so $D R_j=\lambda_j R_j$. Choose each left eigenvector $L_j^T$, with $L_j^TD=\lambda_j L_j^T$, to vanish on all other right eigenvectors, including any others with the same eigenvalue. Write $\ell^T$ and $v$ for the starting row and final column and $n$ for the number of steps in the product. Expand $v$ in the right eigenvectors. Applying $L_j^T$ to this expansion keeps only the $R_j$ term, so the coefficient of $R_j$ is $L_j^Tv/L_j^TR_j$, and $L_j^TR_j\ne0$ because $L_j^T$ cannot vanish on a whole basis. The power $D^n$ multiplies the $R_j$ term by $\lambda_j^n$, and the row $\ell^T$ then gives
\begin{equation}
	\label{eq:s:boundarycoefficients}
	\ell^T D^n v=\sum_j C_j\lambda_j^n, \qquad
	C_j=\frac{(\ell^TR_j)(L_j^Tv)}{L_j^TR_j}.
\end{equation}
At $n=0$, the matrix power is the identity, so every factor $\lambda_j^0$ in equation~\eqref{eq:s:boundarycoefficients} is one, including at $\lambda_j=0$. Both ends enter $C_j$. An eigenvalue can set the density only if its contribution survives after summing the coefficients for that eigenvalue. When one contributing eigenvalue has strictly largest magnitude, equation~\eqref{eq:s:boundarycoefficients} gives the exponential rate. Denote the corresponding eigenvalues of $B_5$ and $K_3$ by $\lambda_{B_5}$ and $\lambda_{K_3}$. With the normalization in equation~\eqref{eq:s:chainfivepurity}, $\mu_{\mathrm{ch}}=\log_2(16/|\lambda_{B_5}|)$. With two spins per rung in equation~\eqref{eq:s:ladderthree}, $\mu_{\mathrm{lad}}=-\tfrac12\log_2|\lambda_{K_3}|$. The matrices have fixed dimension, so in this case the density takes a fixed amount of work to compute (main-text Table~II). If leading contributions tie in magnitude, use the full finite product before taking the logarithm, since the leading terms can cancel at some sizes. If there is no complete eigenvector basis, powers of the matrix can contain polynomial factors in the number of steps. The finite products and the limit proved in equation~\eqref{eq:s:almostadditive} still apply.

\subsubsection{The sawtooth and ladder densities}

At $\theta=\pi/8$ equation~\eqref{eq:s:transferweights} gives $a=1/4$, $q=3/4$ and $b=0$. The third column of $K_3$ in equation~\eqref{eq:s:ladderthree} is zero, and the starting row has zero third component. The purity therefore uses the upper-left $2\times2$ block and the first two coordinates of the end vectors. These are exactly the two components in main-text Methods Sec.~A\,4, with the seven nonzero labels in $\mathcal H$ grouped using their signs. Write $B_2$ for this block,
\begin{equation*}
	B_2=\frac{1}{64}\begin{pmatrix}27&-7\\-9&-3\end{pmatrix}, \qquad
	\Ptwo^{\mathrm{lad}, \mathrm O}(L, \pi/8)
	=\begin{pmatrix}1&0\end{pmatrix}B_2^{L-1}
	\begin{pmatrix}3/4\\-1/4\end{pmatrix}.
\end{equation*}
The sum of the diagonal entries of $B_2$ is $3/8$ and its determinant is $-9/256$, giving the eigenvalues $\lambda_\pm=(3\pm3\sqrt2)/16$. The one-rung purity is $3/4$ and multiplication by $B_2$ gives the two-rung purity $11/32$, in agreement with the four-bond ring in equation~\eqref{eq:s:unequalring}. Write $C_\pm$ for the coefficients of the two eigenvalue powers in equation~\eqref{eq:s:boundarycoefficients}. The two purities fix $C_++C_-=3/4$ and $C_+\lambda_++C_-\lambda_-=11/32$, giving
\begin{equation}
	\label{eq:s:ladderbulkboundary}
	\begin{aligned}
		\Ptwo^{\mathrm{lad}, \mathrm O}(L, \pi/8)
		&=C_+\lambda_+^{L-1}+C_-\lambda_-^{L-1}, \\
		C_\pm&=\frac38\pm\frac{13\sqrt2}{48}.
	\end{aligned}
\end{equation}
Since $C_+>0$ and $\lambda_+>|\lambda_-|$, the factor per added rung tends to $\lambda_+$. On the sawtooth chain each triangle multiplies the purity by $7/16$, by equations~\eqref{eq:s:unequalring} and \eqref{eq:s:overlappingloops}. Write $\mu_\triangle$ for the sawtooth density. Both additions bring two spins, so taking $-\tfrac12\log_2$ of each factor gives the corresponding density in main-text equation~(9),
\begin{equation}
	\label{eq:s:quotedbulkdensities}
	\begin{aligned}
		\mu_{\mathrm{lad}}(\pi/8)&=\frac12\log_2\frac{16}{3+3\sqrt2}\approx0.571742, \\
		\mu_\triangle(\pi/8)&=\frac12\log_2\frac{16}{7}\approx0.596323.
	\end{aligned}
\end{equation}
In main-text Fig.~2a, the sawtooth triangles share spins and the ladder squares share bonds. Each geometry adds three bonds, one independent identity and two spins per additional loop, so both approach $m/N=3/2$ and $\nu/N=1/2$. Their different densities in equation~\eqref{eq:s:quotedbulkdensities} are marked in main-text Fig.~2b.

\subsubsection{An exact check for the next-nearest-neighbor chain}

Set $\theta_1=\theta_2=\pi/8$ in equation~\eqref{eq:s:chainfive}. Then $c_1=c_2=-1$, $c_\pm=1$ and all the sines vanish. The final column $v_5$ has $x_I=0$ and $x_C=x_0$, and $B_5$ preserves both constraints. In the remaining coordinates $(x_0, x_R, x_o)$, the step matrix $D_3$, starting row $\ell_3^T$ and final column $v_3$ of equation~\eqref{eq:s:chainfivepurity} are
\begin{equation}
	\label{eq:s:chainspecialmatrix}
	D_3=\begin{pmatrix}2&2&12\\-2&-2&12\\2&-2&8\end{pmatrix}, \qquad
	\ell_3^T=\begin{pmatrix}2&-2&12\end{pmatrix}, \qquad
	v_3=\begin{pmatrix}1\\1\\1\end{pmatrix}.
\end{equation}
For $n$ steps, let $d_n=\ell_3^TD_3^n v_3$. Equation~\eqref{eq:s:chainspecialmatrix} gives $d_0=12$, $d_1=112$ and $d_2=1152$. With the normalization in equation~\eqref{eq:s:chainfivepurity}, the corresponding purities are $3/4$, $7/16$ and $9/32$ for two, three and four spins. Let $I$ be the three-dimensional identity and $\lambda$ a scalar variable. The characteristic polynomial is the determinant $\det(\lambda I-D_3)=\lambda^3-8\lambda^2-192$. Substituting $D_3$ into this polynomial gives $D_3^3=8D_3^2+192I$, which also follows by direct multiplication. Thus $d_{n+3}=8d_{n+2}+192d_n$. To isolate the coefficient of the growing term, introduce an auxiliary variable $z$ and the series $F(z)=\sum_{n\ge0}d_n z^n$. The coefficient of $z^n$ records the matrix product with $n$ steps. In $(1-8z-192z^3)F(z)$ the recurrence cancels every power $z^n$ with $n\ge3$, which leaves $d_0+(d_1-8d_0)z+(d_2-8d_1)z^2=12+16z+256z^2$. Dividing by $1-8z-192z^3$ gives
\begin{equation*}
	F(z)=\frac{12+16z+256z^2}{1-8z-192z^3}.
\end{equation*}
The characteristic polynomial is negative for real $\lambda\le8$ and increases strictly for $\lambda>8$. The unnormalized step $D_3$ therefore has one real eigenvalue $\Lambda\approx9.94233599$. The normalized step in main-text Methods Sec.~A\,4 uses $\Lambda/16$ by equation~\eqref{eq:s:chainfivepurity}. The other roots are a conjugate pair with product $192/\Lambda$ and magnitude $\sqrt{192/\Lambda}<\Lambda$. The coefficient $C_\Lambda$ of $\Lambda^n$ in $d_n$ gives the term $C_\Lambda/(1-\Lambda z)$ in $F(z)$. Multiply by $1-\Lambda z$ and take $z\to1/\Lambda$. Both $1-\Lambda z$ and $1-8z-192z^3$ vanish there, so their ratio tends to the ratio of their derivatives, $\Lambda/(8+576/\Lambda^2)$, and $\Lambda^3=8\Lambda^2+192$ turns this into $\Lambda^2/(3\Lambda^2-16\Lambda)$. The numerator of $F$ at $z=1/\Lambda$ is $(12\Lambda^2+16\Lambda+256)/\Lambda^2$, so $C_\Lambda=(12\Lambda^2+16\Lambda+256)/(3\Lambda^2-16\Lambda)$, which is positive since $\Lambda>16/3$. For equal bond angles write $\mu_{\mathrm{ch}}(\theta)$ for the chain density. The symbol $\sim$ means that the ratio of the two sides tends to one as $N$ grows. With $n=N-2$ in equation~\eqref{eq:s:chainfivepurity}, this gives
\begin{equation}
	\label{eq:s:chainbulkdensity}
	\begin{aligned}
		\Ptwo^{\mathrm{ch}, \mathrm O}(N, \pi/8, \pi/8)&\sim16^{1-N}C_\Lambda\Lambda^{N-2}, \\
		\mu_{\mathrm{ch}}(\pi/8)&=\log_2\frac{16}{\Lambda}\approx0.686415.
	\end{aligned}
\end{equation}
Equations~\eqref{eq:s:ladderbulkboundary} and \eqref{eq:s:chainbulkdensity} exhibit the same mechanism: the leading eigenvalue survives both ends of the product and fixes the density. The full products in equations~\eqref{eq:s:opencontractions} and \eqref{eq:s:periodiccontractions} still give the finite-size curves of main-text Fig.~2c, d.

For constant bonds of common magnitude $J>0$, the weights in equation~\eqref{eq:s:transferweights} repeat when $t$ advances by $\pi/(4J)$, including bonds with negative sign. This is a period of the magic. Advancing by that time adds a rotation of angle $\varphi=\pm\pi/4$ on each bond. The Pauli conjugation preceding equation~\eqref{eq:s:rotationbound} then sends each Pauli string to a Pauli string up to sign, so the added rotations are Clifford gates and preserve $M_2$ (Section~\ref{sec:s:weights}). The quantum state itself need not return after one period of the magic.

At fixed size, write $O(t^4)$ for a remainder bounded in magnitude by a constant times $t^4$ near zero. For these constant couplings of magnitude $J$ on a simple graph, with distinct bonds between different spins, the all-zero label term in equation~\eqref{eq:s:kernel_formula} is $\prod_e q_e=1-4m(Jt)^2+O(t^4)$. Any other term uses at least three nonzero bond labels, since a nonempty even selection contains a loop. Those weights vanish at least linearly in $t$, so the other terms start at order $t^3$ or higher. For the real initial state $\ket{+}^{\otimes N}$, reversing all bond angles complex conjugates the evolved state in the computational basis. Each Pauli string is real or purely imaginary in this basis, so its expectation in the conjugated state is unchanged or changes sign. The fourth powers are unchanged, so the purity is even in $t$. The all-zero term is even as well. The remaining terms thus sum to an even analytic function, whose first possible correction is of order $t^4$. Writing $\ln$ for the natural logarithm gives $M_2=4m(Jt)^2/\ln2+O(t^4)$ at fixed size. At $Jt=\pi/4$ all weights except $f_0=1$ vanish, giving zero magic.

In long products we rescale the intermediate vectors or matrices and accumulate the logarithms of their scales, then check that the final purity is real and positive before taking its logarithm.

\section{Bond signs, frustration and entanglement across the cut}
\label{sec:s:signs}

Two chains can have different magic per spin even when their entanglement across a particular cut is identical. The square chains in main-text Fig.~3 show how this happens. The magic calculation uses signs around complete loops. The cut calculation uses two bonds and the overlap of the states they produce.

The spins start in $\ket{+}^{\otimes N}$. Let $E$ be the set of bonds, with at most one per pair of different spins. For a bond $e=\{i, j\}$, let $\epsilon_e=\epsilon_{ij}=\epsilon_{ji}$ be its sign, equal to $+1$ or $-1$. All bonds have the same coupling magnitude $J>0$. Thus $H=J\sum_{\{i, j\}\in E}\epsilon_{ij}Z_iZ_j$, and at time $t$ the angle on bond $e$ is $\theta_e=\epsilon_e\theta$, with $\theta=Jt$ as in Section~\ref{sec:s:transfers}. There are no fields in this section.

\subsection{Signed rings and chains of squares}

On a computational-basis configuration, let $z_i=\pm1$ be the eigenvalue of $Z_i$. Bond $e=\{i, j\}$ has energy $J\epsilon_e z_i z_j$, so the bond attains its minimum $-J$ when $z_i z_j=-\epsilon_e$. A positive (antiferromagnetic) bond favors opposite values and a negative (ferromagnetic) bond favors equal values. On a ring $C_L$ with $L$ bonds, let $\chi=\prod_{e\in C_L}\epsilon_e$ be their sign product. Multiplying the $L$ conditions $z_i z_j=-\epsilon_e$ gives $1=(-1)^L\chi$, since each spin appears twice on the left. To see why this condition is sufficient, choose the first spin's value and determine each next value along the ring. The last bond is satisfied exactly when the propagation returns to the starting value. We call the loop frustrated when $\chi\ne(-1)^L$. For instance, two positive bonds of a triangle force the spins at the two ends of the third bond to agree. A third positive bond then cannot be satisfied.

A local $X_i$ gate reverses $Z_i$ under conjugation and fixes $\ket{+}_i$. Write $\xi_i=-1$ if we apply $X_i$ and $\xi_i=+1$ otherwise. The conjugated Hamiltonian has $\epsilon_{ij}$ replaced by $\xi_i\xi_j\epsilon_{ij}$. This change leaves every loop product $\chi$ invariant, because every vertex factor occurs twice around the loop. The evolved states for these two sign assignments differ by the same product of $X_i$ gates, so their magic agrees by the Clifford invariance in Section~\ref{sec:s:weights}.

To see where $\chi$ enters the dynamics, use $q$, $a$ and $b$ at the common angle $\theta$ from equation~\eqref{eq:s:transferweights}. In each of the four selections of equation~\eqref{eq:s:kernel_formula}, the ring is taken whole or left out. This assigns one common four-bit label to every bond. The sixteen labels of equation~\eqref{eq:s:transferweights} give one real weight $q$, three $-a$, four $a$ and four each of $\pm\mathrm{i}b$. The real weights are even in the angle. On a signed bond the imaginary weights are $\pm\mathrm{i}\epsilon_e b$, so their products each acquire $\chi$. Their sum is $4[\mathrm{i}^L+(-\mathrm{i})^L]\chi b^L=8\chi\cos(\pi L/2)b^L$. Combining the real and imaginary contributions as in equation~\eqref{eq:s:unequalring} gives main-text equation~(12),
\begin{equation}
	\label{eq:s:signedring}
	\Ptwo(C_L)=q^L+\bigl[4+3(-1)^L\bigr]a^L
	+8\chi\cos(\pi L/2)b^L .
\end{equation}
The cosine vanishes for odd $L$. Thus the frustrated and unfrustrated triangles have equal zero-field magic. For even $L$, frustration means $\chi=-1$. When $b\ne0$, the frustrated square has lower purity and higher magic than the unfrustrated square. At the same angle, the frustrated six-bond ring has higher purity and lower magic because the cosine changes sign for $L=6$. At $\theta=\pi/8$, reversing one bond appends a rotation of that bond by $\pm\pi/4$. This rotation is Clifford by the Pauli conjugation argument preceding equation~\eqref{eq:s:rotationbound}, so at this angle the magic of the evolved state is invariant under individual sign reversals even when loops overlap.

Now join $n_{\mathrm{sq}}\ge1$ squares in a line. Consecutive squares share exactly one spin, and nonconsecutive squares are disjoint. The first square has four spins and each further square adds three, so $N=3n_{\mathrm{sq}}+1$. As in the vertex-sharing case of equation~\eqref{eq:s:overlappingloops}, every square has its own independent label sum. Take the same sign product $\chi$ on each square and denote the single-square purity by $P_\chi=q^4+7a^4+8\chi b^4$. Write $\Ptwo^\chi$ for the full chain purity and $\mu_\chi=\lim_{N\to\infty}M_2/N$ for its bulk magic per spin. The resulting product and density are
\begin{equation}
	\label{eq:s:squarechain}
	\Ptwo^\chi=P_\chi^{n_{\mathrm{sq}}},
	\qquad
	\mu_\chi=-\frac13\log_2 P_\chi .
\end{equation}
The factor $1/3$ follows from $n_{\mathrm{sq}}/N\to1/3$. In main-text Fig.~3a the unfrustrated chain has $\chi=+1$ on each square, and reversing one bond per square produces the chain with $\chi=-1$. At the marked angle $\theta=\pi/16$, the weights are $q=7/8$ and $a=b=1/8$. The two single-square values are
\begin{equation}
	\label{eq:s:squarefractions}
	P_{+1}=\frac{7^4+7+8}{8^4}=\frac{151}{256},
	\qquad
	P_{-1}=\frac{7^4+7-8}{8^4}=\frac{150}{256}.
\end{equation}
Use $\mathrm{fr}$ and $\mathrm{unfr}$ to denote the frustrated and unfrustrated chains, so $\mu_{\mathrm{fr}}=\mu_{-1}$ and $\mu_{\mathrm{unfr}}=\mu_{+1}$. Their difference $\Delta\mu(\theta)=\mu_{\mathrm{fr}}-\mu_{\mathrm{unfr}}$ is plotted in main-text Fig.~3b. Substituting the two single-square purities into equation~\eqref{eq:s:squarechain} gives main-text equation~(13),
\begin{equation}
	\label{eq:s:squaredensitydifference}
	\begin{aligned}
		\Delta\mu(\theta)
		&=\frac13\log_2\frac{q^4+7a^4+8b^4}{q^4+7a^4-8b^4}, \\
		\Delta\mu(\pi/16)
		&=\frac13\log_2\frac{151}{150}\approx 0.00319535\quad\text{bits per spin}.
	\end{aligned}
\end{equation}
For a finite chain, define $\Delta M_2=M_2^{\mathrm{fr}}-M_2^{\mathrm{unfr}}$ at the same angle. Equation~\eqref{eq:s:squarechain} gives $\Delta M_2=3n_{\mathrm{sq}}\Delta\mu=(N-1)\Delta\mu$. At $\theta=\pi/16$ this is $n_{\mathrm{sq}}\log_2(151/150)$. The difference from one square is small, but it is added once for every square.

\subsection{The reduced density matrix across the cut}

For a chain of at least two squares, take the cut between consecutive squares shown in main-text Fig.~3a. Denote the spin sets on its two sides by $A$ and $B$. The cut sketch below isolates the shared spin $c\in A$ and its two distinct neighbors $u, v\in B$. Only bonds $\{c, u\}$ and $\{c, v\}$ cross between the sets. Every bond gate commutes with every other one, so apply the gates within $A$ and $B$ last. They act as $U_A\otimes U_B$, a product of one unitary on each side. The reduced state on $A$ is the partial trace of the joint density matrix over $B$. Applying $U_B$ leaves that trace invariant, and applying $U_A$ conjugates the reduced state, preserving its eigenvalues. We can compute the eigenvalues from the two crossing gates alone.

\begin{center}
	\begin{minipage}{0.83\linewidth}
		\centering
		\includegraphics[width=\linewidth]{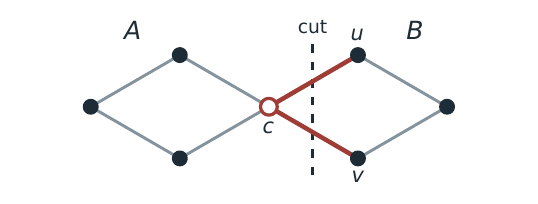}
		
		\small\textbf{Cut sketch.} In the two-square example of main-text Fig.~3a, the colored bonds cross the cut, and the gray bonds act within a side. The basis value of $Z_c$ selects the sign of the rotation on each of $u$ and $v$, as in equation~\eqref{eq:s:conditionalcutstate}.
	\end{minipage}
\end{center}

For a set of spins $R$, write $\ket{+}_R=\bigotimes_{j\in R}\ket{+}_j$. On side $A$ let $\ket{a_+}=\ket{0}_c\ket{+}_{A\setminus\{c\}}$ and $\ket{a_-}=\ket{1}_c\ket{+}_{A\setminus\{c\}}$, where $\setminus$ removes the indicated spin from the set. The signs in these subscripts are the corresponding eigenvalues of $Z_c$. If $Z_c$ has eigenvalue $+1$, the gate on $\{c, u\}$ rotates $u$ by $+\epsilon_{cu}\theta$ about its $Z$ operator in the convention $e^{-\mathrm{i}\epsilon_{cu}\theta Z_u}$. For $Z_c=-1$ that angle reverses, and the same reasoning applies to $v$.

Let $\ket{\varphi_\pm}_B$ be the states conditioned on the two eigenvalues of $Z_c$, and let $\zeta=\langle\varphi_+|\varphi_-\rangle$ be their overlap. After the crossing gates the joint state $\ket{\Phi}$ and its overlap are
\begin{equation}
	\label{eq:s:conditionalcutstate}
	\begin{aligned}
		\ket{\Phi}&=\frac{\ket{a_+}\ket{\varphi_+}_B+\ket{a_-}\ket{\varphi_-}_B}{\sqrt{2}}, \\
		\ket{\varphi_\pm}_B&=e^{\mp\mathrm{i}\epsilon_{cu}\theta Z_u}\ket{+}_u
		\otimes e^{\mp\mathrm{i}\epsilon_{cv}\theta Z_v}\ket{+}_v
		\otimes\ket{+}_{B\setminus\{u, v\}}, \\
		\zeta&=\prod_{j\in\{u, v\}}\langle+|e^{2\mathrm{i}\epsilon_{cj}\theta Z}|+\rangle
		=\cos^2(2\theta).
	\end{aligned}
\end{equation}
In the single-spin product on the last line, $Z$ acts on the indicated spin. Since $\langle+|Z|+\rangle=0$, only the cosine part of each exponential contributes. The cosine is even in the angle, so changing either sign leaves the overlap unchanged.

In the partial trace of $\ket{\Phi}\langle\Phi|$, the term $\ket{a_+}\langle a_-|$ carries the scalar $\langle\varphi_-|\varphi_+\rangle=\zeta^*$, where the star denotes complex conjugation. The two diagonal terms have unit overlaps. Let $\rho_A$ be the resulting reduced density matrix before the local gates are restored. On the span of the two orthonormal states $\ket{a_\pm}$, the matrix of $\rho_A$ and its eigenvalues $p_\pm$ are
\begin{equation}
	\label{eq:s:cutdensitymatrix}
	\rho_A=\frac12
	\begin{pmatrix}1&\cos^2(2\theta)\\\cos^2(2\theta)&1\end{pmatrix},
	\qquad
	p_\pm=\frac{1\pm\cos^2(2\theta)}2 .
\end{equation}
All eigenvalues outside this span vanish. Within it, the normalized sum and difference of $\ket{a_+}$ and $\ket{a_-}$ give $p_+$ and $p_-$, respectively. These reduced-state eigenvalues are the Schmidt probabilities across the cut, meaning the squared coefficients in the decomposition of the pure state into pairs of orthonormal states on $A$ and $B$. This gives the spectrum in main-text Methods Sec.~A\,5, equation~(A10).

Write $S_{\mathrm{EE}}$ for the von Neumann entropy across the cut, computed as $-\sum_\ell p_\ell\log_2 p_\ell$ over the eigenvalues $p_\ell$ of the reduced state. A zero eigenvalue contributes zero by the limit of $-p\log_2 p$ at $p=0$. For a two-outcome distribution $(p, 1-p)$, let $h_2(p)$ be its entropy in bits. Equation~\eqref{eq:s:cutdensitymatrix} then gives the entropy in main-text equation~(14),
\begin{equation}
	\label{eq:s:cutentropy}
	S_{\mathrm{EE}}=h_2\!\left(\frac{1-\cos^2(2\theta)}2\right)\le1,
	\qquad
	h_2(p)=-p\log_2p-(1-p)\log_2(1-p).
\end{equation}
Thus the two sign assignments have the same reduced spectrum across the cut, and the two entropy curves from equation~\eqref{eq:s:cutentropy} coincide in main-text Fig.~3c. At $\theta=\pi/16$ the identity $\cos^2(\pi/8)=[1+\cos(\pi/4)]/2=(2+\sqrt{2})/4$ gives $p_-=(2-\sqrt{2})/8$ for both chains, while the different purities in equation~\eqref{eq:s:squarefractions} give the positive magic difference in equation~\eqref{eq:s:squaredensitydifference}. At $\theta=0$ the two conditional states coincide, so the cut entropy is zero. At $\theta=\pi/4$ they are orthogonal, giving one bit, and the bond evolution at that angle is Clifford, so the magic is zero.

\subsection{Equal zero-field magic for the two chain signs}

For the chain of main-text equation~(10), the nearest-neighbor coupling is $J_1=J$ and the next-nearest-neighbor coupling is $J_2=\eta J$, with $\eta=\pm1$. Write $H_{Z, \eta}$ for the dimensionless chain operator $H/J$, with the open or periodic bond sets of Section~\ref{sec:s:transfers}. Let $H_{Z, \pm}$ and $\ket{\psi_\pm(\theta)}=e^{-\mathrm{i}\theta H_{Z, \pm}}\ket{+}^{\otimes N}$ denote the operators and evolved states at $\eta=\pm1$. Define $G=\prod_{i\ {\rm even}}X_i$ as the product of flips on even-numbered sites.

For open boundaries or an even periodic chain, nearest-neighbor bonds join one even and one odd site. Each such bond changes sign under $G$. The two ends of a next-nearest-neighbor bond have the same parity, so its sign is unchanged. All terms of $H_{Z, +}$ are real in the computational basis, so complex conjugation in that basis, indicated by a star, reverses the sign in its time evolution. Using $G\ket{+}^{\otimes N}=\ket{+}^{\otimes N}$ gives
\begin{equation}
	\label{eq:s:signedchainsymmetry}
	G H_{Z, +}G=-H_{Z, -}, \qquad
	\ket{\psi_-(\theta)}=G\ket{\psi_+(\theta)}^* .
\end{equation}
The input $\ket{+}^{\otimes N}$ is real as well, so $\ket{\psi_+(\theta)}^*=e^{\mathrm{i}\theta H_{Z, +}}\ket{+}^{\otimes N}$. Inserting $G^2=I$ between the factors of each power in the exponential series gives $GH_{Z, +}^nG=(GH_{Z, +}G)^n$, and $G$ leaves $\ket{+}^{\otimes N}$ unchanged. Thus $G\ket{\psi_+(\theta)}^*=e^{\mathrm{i}\theta GH_{Z, +}G}\ket{+}^{\otimes N}=e^{-\mathrm{i}\theta H_{Z, -}}\ket{+}^{\otimes N}=\ket{\psi_-(\theta)}$. If $P$ is a Pauli string, write $n_Y(P)$ for its number of $Y$ factors. Since $Y$ is imaginary and the other Pauli factors are real, $P^*=(-1)^{n_Y(P)}P$. For a state $\ket{\psi}$ with conjugate $\ket{\psi}^*$, writing both expectations in the computational basis gives $\langle P\rangle_{\psi^*}=(\langle\psi|P^*|\psi\rangle)^*=(-1)^{n_Y(P)}\langle P\rangle_\psi$, where the last step uses that $\langle P\rangle_\psi$ is real. The magnitudes of all Pauli expectations are therefore invariant under complex conjugation of the state. Since $G$ is also Clifford, equation~\eqref{eq:s:signedchainsymmetry} gives equal zero-field magic for the two signs at every time for these boundary conditions. The same conjugation argument alone shows that reversing all bond signs preserves the zero-field magic of $\ket{+}^{\otimes N}$ on any graph. We use this in Section~\ref{sec:s:fields}.

On an odd periodic chain the closing nearest-neighbor bond $\{N, 1\}$ joins sites of the same parity. The operation $G$ leaves this bond's sign unchanged, so the sign relation in equation~\eqref{eq:s:signedchainsymmetry} can fail. For the five-spin periodic $J_1$--$J_2$ chain at $\theta=\pi/16$, there are five bonds of each type. Use the periodic chain product in equation~\eqref{eq:s:periodiccontractions}. With $\omega$ the four-bit nearest-neighbor ring label from that equation, the chain step has entries $f_{\omega\oplus u\oplus v}(\theta)f_v(\eta\theta)$ for previous and current triangle labels $u$ and $v$. Summing the traces of the fifth powers over the sixteen values of $\omega$ gives $\Ptwo^{\eta=+1}=1261/4096$ and $\Ptwo^{\eta=-1}=1141/4096$. The difference already occurs at zero field in this odd periodic example.

\section{Weak transverse fields}
\label{sec:s:fields}

A triangle's zero-field magic can hide its frustration, as equation~\eqref{eq:s:signedring} shows. We now ask how the magic responds when a field can flip spins during the bond evolution. Near a time at which the bond evolution is Clifford, two quantities describe the leading response. One locates the shifted minimum, and the other gives its height.

Let $E$ be the set of $m=|E|$ bonds among $N$ spins, with at most one bond per pair of distinct spins. Each bond $\{i, j\}$ has magnitude $J>0$ and sign $\epsilon_{ij}=\epsilon_{ji}=\pm1$. The field has the same signed strength $h$ along $x$ at every spin. We write $H_Z$ for the dimensionless pair-bond part of main-text equation~(1), $V_X$ for the sum of the single-spin $X_i$, $\tau=Jt$ for dimensionless time and $\lambda=h/J$ for the dimensionless field. The Hamiltonian $H$ is constant during the evolution,
\begin{equation}
	\label{eq:s:fieldmodel}
	H/J=H_Z+\lambda V_X, \qquad H_Z=\sum_{\{i, j\}\in E}\epsilon_{ij}Z_iZ_j, \qquad V_X=\sum_{i=1}^N X_i .
\end{equation}
Write $U(\tau, \lambda)=e^{-\mathrm{i}\tau(H_Z+\lambda V_X)}$ and $U_0(\tau)=U(\tau, 0)$. At $\tau_0=\pi/4$, each factor $e^{-\mathrm{i}\tau_0\epsilon_{ij}Z_iZ_j}$ is Clifford by the Pauli conjugation preceding equation~\eqref{eq:s:rotationbound}. The full bond evolution $U_0(\tau_0)$ is therefore Clifford. We expand at small $\lambda$ and fixed $N$. For a small variable $z$ and a positive integer $r$, the notation $O_N(z^r)$ bounds the magnitude of a scalar or the norm of a state or operator by a constant times $|z|^r$ near zero, with the constant allowed to depend on $N$.

\subsection{The first-order generator and a time shift}

Start with a pure stabilizer state $\ket{s}$ evolving under equation~\eqref{eq:s:fieldmodel}. Write $U=U_0 U_I$, so that $U_I$ describes the evolution with the bond rotation undone. Write $\partial_\tau$ for the derivative with respect to time $\tau$ at fixed $\lambda$. Substituting the product into $\mathrm{i}\,\partial_\tau U=(H_Z+\lambda V_X)U$ cancels the two terms generated by $H_Z$. The field at an intermediate dimensionless time $u$ is then $V_I(u)=U_0(u)^\dagger V_X U_0(u)$. Starting from $U_I(0, \lambda)=I$, the first-order solution replaces $U_I$ on the right side of its equation of motion by $I$ before integrating. The Hermitian operator $K$ is the accumulated field in these coordinates,
\begin{equation}
	\label{eq:s:interactionpicture}
	\begin{aligned}
		\mathrm{i}\,\partial_\tau U_I(\tau, \lambda)&=\lambda V_I(\tau)U_I(\tau, \lambda), \\
		U_I(\tau_0, \lambda)&=I-\mathrm{i}\lambda K+O_N(\lambda^2), \qquad K=\int_0^{\tau_0} V_I(u)\,du .
	\end{aligned}
\end{equation}

To follow a possible shift of the minimum, observe the state at $\tau_0+\beta\lambda$ for a fixed real number $\beta$. The extra interval changes the integral in equation~\eqref{eq:s:interactionpicture} by $O_N(\lambda)$, which is already multiplied by $\lambda$. The bond rotation over that same interval contributes at first order. After undoing the fixed Clifford, the combined first-order operator is $A_\beta=K+\beta H_Z$,
\begin{equation}
	\label{eq:s:retimedtangent}
	\begin{aligned}
		U_0(\tau_0)^\dagger U(\tau_0+\beta\lambda, \lambda)
		&=e^{-\mathrm{i}\beta\lambda H_Z}\left[I-\mathrm{i}\lambda K+O_N(\lambda^2)\right] \\
		&=I-\mathrm{i}\lambda A_\beta+O_N(\lambda^2).
	\end{aligned}
\end{equation}
For a Hermitian operator $B$, write $\langle B\rangle_s=\langle s|B|s\rangle$, $\Delta B=B-\langle B\rangle_s I$ and $\Var_s B=\langle(\Delta B)^2\rangle_s$. The component of $A_\beta\ket{s}$ parallel to $\ket{s}$ is $\langle A_\beta\rangle_s\ket{s}$. Projection perpendicular to $\ket{s}$ therefore leaves $-\mathrm{i}\lambda\Delta A_\beta\ket{s}+O_N(\lambda^2)$ in equation~\eqref{eq:s:retimedtangent}. Its squared norm gives the probability $p$ of leaving $\ket{s}$ in this frame, $p=\lambda^2\Var_s A_\beta+O_N(\lambda^3)$.

To convert this probability into magic, first use the coordinate change and phase removal of equation~\eqref{eq:s:stabilizer_coordinate_clifford}. In those coordinates $\ket{s}$ is a product of $\ket{+}$ states on the free bits and $\ket{0}$ states on the fixed bits. A Hadamard gate on each free spin takes its $\ket{+}$ to $\ket{0}$. This sequence sends $\ket{s}$ to $\ket{0}^{\otimes N}$ while preserving $p$ and, by Clifford invariance, the magic. Write $0$ for the all-zero bit string, $x$ for any computational-basis string and $c_x$ for the amplitude of $\ket{x}$ in the transformed state $\ket{\phi}$. Choosing the overall phase to make the reference amplitude real and nonnegative gives
\begin{equation}
	\label{eq:s:departurestate}
	\ket{\phi}=\sqrt{1-p}\ket{0}^{\otimes N}+\sum_{x\ne0}c_x\ket{x}, \qquad \sum_{x\ne0}|c_x|^2=p .
\end{equation}
For each $N$-bit mask $b$, the diagonal Pauli string $Z^b$ has eigenvalue $(-1)^{b\cdot x}$ by equation~\eqref{eq:s:binary_action}. Let $q_b$ be the probability of $b\cdot x=1$ in $\ket{\phi}$. For any $x\ne0$, toggling one bit of $b$ where $x$ has a one pairs even and odd parities. Thus exactly half the masks include that configuration in $q_b$. Since $0\le q_b\le p$, the contribution from all diagonal Pauli strings to equation~\eqref{eq:s:purity_normalization} is
\begin{equation}
	\label{eq:s:departurepurity}
	\begin{aligned}
		q_b&=\sum_{x:b\cdot x=1}|c_x|^2, \qquad
		\langle Z^b\rangle_\phi=1-2q_b, \qquad \sum_bq_b=2^{N-1}p, \\
		2^{-N}\sum_b\langle Z^b\rangle_\phi^4
		&=2^{-N}\sum_b\left[1-8q_b+O_N(p^2)\right]=1-4p+O_N(p^2).
	\end{aligned}
\end{equation}
Every other Pauli string has zero expectation on $\ket{0}^{\otimes N}$. In equation~\eqref{eq:s:departurestate}, its cross term between the reference and the perpendicular component has magnitude at most $2\sqrt{p}$, and the term quadratic in that component has magnitude at most $p$. The fourth powers of these expectations thus contribute $O_N(p^2)$ in total. We obtain $\Ptwo=1-4p+O_N(p^2)$ and $M_2=4p/\ln 2+O_N(p^2)$, where $\ln$ is the natural logarithm. This is the stabilizer expansion of Ref.~\cite{JhaGadge2026}. Using $p=\lambda^2\Var_s A_\beta+O_N(\lambda^3)$ from the projection after equation~\eqref{eq:s:retimedtangent} gives main-text equation~(15),
\begin{equation}
	\label{eq:s:fieldtangentlaw}
	M_2(\tau_0+\beta\lambda, \lambda)=\frac{4\lambda^2}{\ln 2}\Var_s(K+\beta H_Z)+O_N(\lambda^3).
\end{equation}

Let $v_K=\Var_s K$, $v_H=\Var_s H_Z$ and the real covariance $\gamma=\operatorname{Re}\langle s|\Delta H_Z\Delta K|s\rangle$, with $\operatorname{Re}$ denoting the real part. The two orders of the cross term in the squared norm are complex conjugates. Their sum gives $2\beta\gamma$. For $v_H>0$, the minimizing shift parameter is $\beta_*$ and the resulting variance is $v_{\min}$,
\begin{equation}
	\label{eq:s:timeprojection}
	\begin{aligned}
		\Var_s(K+\beta H_Z)&=v_K+2\beta\gamma+\beta^2v_H, \\
		\beta_*&=-\gamma/v_H, \qquad v_{\min}=v_K-\gamma^2/v_H \qquad (v_H>0).
	\end{aligned}
\end{equation}
With the time change $\delta\tau=\tau-\tau_0$ and the field treated as independent small variables, the same squared-norm argument gives the leading quadratic form $4[v_K\lambda^2+2\gamma\lambda\delta\tau+v_H(\delta\tau)^2]/\ln 2$. At fixed $N$ the time-evolution operator $U(\tau, \lambda)$ is analytic in both variables and $\Ptwo>0$, so the expansion can be differentiated near the reference point. The curvature with respect to $\tau$ at zero field is $8v_H/\ln 2$. When $v_H>0$, the curvature remains positive nearby for small fields. Setting the time derivative to zero gives $\delta\tau=\beta_*\lambda+O_N(\lambda^2)$, the displacement of the local minimum. When $v_H=0$, $\Delta H_Z\ket{s}=0$ and $\gamma=0$. The quadratic variance is $v_K$ for every $\beta$, so this order gives the same height for all shifts and leaves the minimum time undetermined. A vanishing leading variance calls for a higher-order calculation, as in Section~\ref{sec:s:response}.

Equation~\eqref{eq:s:interactionpicture} uses the physical bond Hamiltonian on the whole space. For example, take $H_Z=Z_1Z_2$ and $\ket{s}=\ket{00}$. The field flips either spin into a state with bond energy $-1$, compared with $+1$ in the initial state. The phase in $V_I(u)$ is the exponential of $\mathrm{i}u$ times the gap $-2$, so
\begin{equation}
	\label{eq:s:fullphysicalcounterexample}
	K\ket{00}=\int_0^{\tau_0}e^{-2\mathrm{i}u}\,du\,(\ket{10}+\ket{01})
	=\frac{1-\mathrm{i}}2(\ket{10}+\ket{01}), \qquad \Var_{00}K=1 .
\end{equation}
The zero-field reduction of Section~\ref{sec:s:preparation} gives the scalar $+1$ on the occupied configuration. Extending that scalar to the whole space would set the gap in equation~\eqref{eq:s:fullphysicalcounterexample} to zero, yielding $K=\tau_0 V_X$ and variance $2\tau_0^2=\pi^2/8$. The field sees the energies of the states it can reach.

\subsection{Expansion over neighbors and interfering amplitudes}

For the rest of this section $\ket{s}=\ket{+}^{\otimes N}$. It is convenient to work in the $X$ basis because each individual $Z_j$ takes $\ket{+}_j$ to $\ket{-}_j=(\ket{0}_j-\ket{1}_j)/\sqrt2$. For any set $F$ of spins, write $Z_F=\prod_{j\in F} Z_j$ with $Z_\varnothing=I$ for the empty set. The states $Z_F\ket{s}$ form an orthonormal basis, with eigenvalue $-1$ for $X_j$ on the sites in $F$. We call $F$ the set of flips in this basis.

Let $\mathcal N_i$ be the set of neighbors of spin $i$ and $d_i=|\mathcal N_i|$ its number of neighbors, or degree. In equation~\eqref{eq:s:interactionpicture}, only the bonds incident on $i$ rotate $X_i$. Each gives a cosine term and a sine term. Define $I_{d, k}=\int_0^{\tau_0}\cos^{d-k}(2u)\sin^k(2u)\,du$ for $d\ge0$ incident bonds and $k=0, \ldots, d$ chosen sine terms. The set $T_i\subseteq\mathcal N_i$ specifies the chosen neighbors. The one-bond conjugation and its product give
\begin{equation}
	\label{eq:s:conjugatedstar}
	\begin{aligned}
		e^{\mathrm{i}u\epsilon_{ij}Z_iZ_j}X_i e^{-\mathrm{i}u\epsilon_{ij}Z_iZ_j}
		&=X_i\cos(2u)-\epsilon_{ij}Y_iZ_j\sin(2u), \\
		V_I(u)&=\sum_{i=1}^N X_i\prod_{j\in\mathcal N_i}\left[\cos(2u)-\mathrm{i}\epsilon_{ij}Z_iZ_j\sin(2u)\right], \\
		K&=\sum_{i=1}^N\sum_{T_i\subseteq\mathcal N_i}(-\mathrm{i})^{|T_i|} I_{d_i, |T_i|}
		\left(\prod_{j\in T_i}\epsilon_{ij}\right)X_i Z_i^{|T_i|}Z_{T_i}.
	\end{aligned}
\end{equation}
For the first line use $Y_i=\mathrm{i}X_iZ_i$ and the anticommutation of $X_i$ with $Z_iZ_j$. In the product, the $Z$ factors already introduced commute with the remaining bond rotations, so one can apply the same rule for every incident bond. The order of $X_i$ and $Z_i^{|T_i|}$ will matter when they act on $\ket{s}$. The same local conjugation also gives Ising correlation functions for interactions of arbitrary range~\cite{FossFeig2013}.

The integrals depend on the two counts $d$ and $k$ alone. To evaluate them set $v=2u$ and then $x=\sin^2v$. For positive arguments $a, b$, the Euler beta function is $B(a, b)=\int_0^1 x^{a-1}(1-x)^{b-1}\,dx$. The substitutions give
\begin{equation}
	\label{eq:s:betaintegrals}
	\begin{aligned}
		I_{d, k}&=\frac12\int_0^{\pi/2}\cos^{d-k}v\sin^kv\,dv \\
		&=\frac14\int_0^1 x^{(k-1)/2}(1-x)^{(d-k-1)/2}\,dx
		=\frac14 B\left(\frac{k+1}{2}, \frac{d-k+1}{2}\right), \\
		I_{d, 1}&=\frac1{2d}\qquad(d\ge1).
	\end{aligned}
\end{equation}
For the last line integrate $\cos^{d-1}v\sin v$ directly. In terms of the gamma function $\Gamma$, with $\Gamma(1/2)=\sqrt\pi$, $\Gamma(1)=1$ and $\Gamma(a+1)=a\Gamma(a)$, the beta function is $B(a, b)=\Gamma(a)\Gamma(b)/\Gamma(a+b)$. For example, $I_{4, 2}=\frac14 B(3/2, 3/2)=\frac14\Gamma(3/2)^2/\Gamma(3)=\pi/32$. The values of $I_{d, k}$ needed for chains and ladders are below, with rows labeled by $d$ and columns by $k$. Blank entries have $k>d$.
\begin{equation}
	\label{eq:s:integraltable}
	\begin{array}{c|ccccc}
		d\backslash k&0&1&2&3&4\\\hline
		0&\pi/4&&&&\\
		1&1/2&1/2&&&\\
		2&\pi/8&1/4&\pi/8&&\\
		3&1/3&1/6&1/6&1/3&\\
		4&3\pi/32&1/8&\pi/32&1/8&3\pi/32
	\end{array}
\end{equation}

Return to equation~\eqref{eq:s:conjugatedstar}. Each sine term puts one $Z$ on its neighbor and one on the spin $i$ from which we started, which we call the center. For $k=|T_i|$, moving $X_i$ to the right through $Z_i^k$ multiplies the coefficient by $(-1)^k$, and $X_i\ket{s}=\ket{s}$. Thus $(-\mathrm{i})^k$ becomes $\mathrm{i}^k$. Since $Z_i^2=I$, the center itself flips only when $k$ is odd. Write $F(i, T_i)$ for the resulting flip set and $c_F$ for the total amplitude of $Z_F\ket{s}$. The expansion sums over all subsets of spins, including the empty set,
\begin{equation}
	\label{eq:s:flipset}
	\begin{aligned}
		F(i, T_i)&=\begin{cases}
			T_i, & |T_i|\text{ even}, \\
			T_i\cup\{i\}, & |T_i|\text{ odd},
		\end{cases} \\
		K\ket{s}&=\sum_F c_F Z_F\ket{s}, \qquad
		c_F=\sum_{i, T_i:F(i, T_i)=F}\mathrm{i}^{|T_i|}I_{d_i, |T_i|}\prod_{j\in T_i}\epsilon_{ij}.
	\end{aligned}
\end{equation}
Different choices can reach the same $F$, so those amplitudes add before squaring. Every flip set reached by a term has even size. For a nonempty even $F$, a center outside $F$ must choose all of $F$, while a center in $F$ must choose the other spins in $F$. These choices give a real and an imaginary contribution, respectively. The empty set contributes only the expectation $\langle K\rangle_s$. Each term of $H_Z\ket{s}$ flips a distinct pair, with signed real amplitude $\epsilon_{ij}$, so $\langle H_Z\rangle_s=0$ and $v_H=m$. This yields the components of main-text Methods equation~(A12),
\begin{equation}
	\label{eq:s:groupedstars}
	\begin{aligned}
		c_F
		&=\mathrm{i}^{|F|}\sum_{\substack{i\notin F\\F\subseteq\mathcal N_i}}
		I_{d_i, |F|}\prod_{j\in F}\epsilon_{ij} \\
		&\quad+\mathrm{i}^{|F|-1}\sum_{\substack{i\in F\\F\setminus\{i\}\subseteq\mathcal N_i}}
		I_{d_i, |F|-1}\prod_{j\in F\setminus\{i\}}\epsilon_{ij}, \qquad (|F|>0\text{ even}), \\
		c_\varnothing&=\sum_i I_{d_i, 0}, \qquad c_F=0\quad (|F|\text{ odd}), \\
		v_K&=\sum_{F\ne\varnothing}|c_F|^2, \qquad v_H=m .
	\end{aligned}
\end{equation}

For the pair $F=\{j, k\}$, a center at either endpoint chooses one sine term on the bond between them. A center $i$ outside the pair must neighbor both endpoints and choose two sine terms. The sketch highlights the selected bonds in the two endpoint choices and in one common-neighbor choice. The dashed bond in the last drawing can be present or absent. Open circles mark the center.
\begin{center}
	\includegraphics[width=0.78\linewidth]{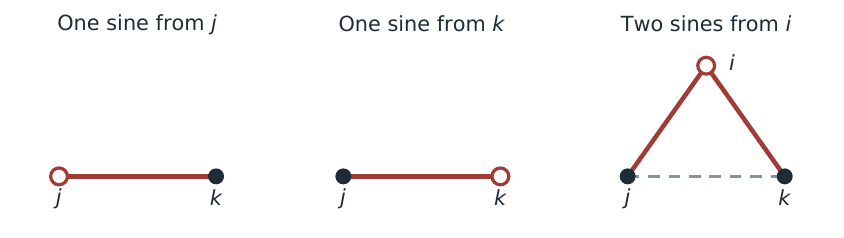}
\end{center}
Let $b_{jk}$ denote the imaginary contribution when $\{j, k\}$ is a physical bond, with value zero otherwise. Equation~\eqref{eq:s:groupedstars} gives
\begin{equation}
	\label{eq:s:edgeamplitude}
	\begin{aligned}
		c_{\{j, k\}}&=b_{jk}-\sum_{i\in\mathcal N_j\cap\mathcal N_k}\epsilon_{ij}\epsilon_{ik} I_{d_i, 2}, \\
		b_{jk}&=\begin{cases}
			\mathrm{i}\epsilon_{jk}(I_{d_j, 1}+I_{d_k, 1}), & \{j, k\}\in E, \\
			0, & \{j, k\}\notin E .
		\end{cases}
	\end{aligned}
\end{equation}
The covariance in equation~\eqref{eq:s:timeprojection} comes from the overlap of $H_Z\ket{s}$ with $K\ket{s}$. It selects the real pair amplitude on each physical bond and multiplies it by the sign of that bond. In the sketch this requires the dashed bond to be present, completing a triangle. Denote its sign product by $\chi_{ijk}=\epsilon_{ij}\epsilon_{jk}\epsilon_{ki}$. Each unordered triangle contributes once for each choice of center, giving
\begin{equation}
	\label{eq:s:signedtrianglecovariance}
	\gamma=-\sum_{\triangle(i, j, k)}\chi_{ijk}\left(I_{d_i, 2}+I_{d_j, 2}+I_{d_k, 2}\right),
\end{equation}
where the sum counts each triangle once. Substituting $\beta_*=-\gamma/m$ gives main-text equation~(16) for $m>0$. With positive bonds each triangle contributes with the same sign, so the linear shift coefficient $\beta_*$ vanishes exactly when there are no triangles. With signed bonds, contributions from different triangles can cancel.

The height of the minimum depends on the full variance. In particular, a time shift adds only the real amplitude $\beta\epsilon_{jk}$ to an edge pair. The imaginary part $\operatorname{Im}c_{\{j, k\}}$, with $\operatorname{Im}$ denoting imaginary part, remains $\epsilon_{jk}(1/d_j+1/d_k)/2$ by equations~\eqref{eq:s:edgeamplitude} and~\eqref{eq:s:betaintegrals}. The squared imaginary parts alone give
\begin{equation}
	\label{eq:s:strictfieldbound}
	\frac4{\ln 2}v_{\min}\ge\frac1{\ln 2}\sum_{\{j, k\}\in E}\left(\frac1{d_j}+\frac1{d_k}\right)^2>0\qquad(m>0).
\end{equation}
For one bond, $c_{\{1, 2\}}=\mathrm{i}\epsilon_{12}$ and $v_{\min}=v_K=1$, saturating the bound. With no bonds the field only multiplies $\ket{s}$ by a phase, so the magic stays zero.

\subsection{The coefficient for a triangle with signed bonds}

Consider the signed triangles of main-text Fig.~1c. Write $\chi=\chi_{ijk}$ for their sign product. For any edge $\{i, j\}$, both endpoints have degree two and the third vertex $k$ is the sole common neighbor. The two endpoint terms in equation~\eqref{eq:s:edgeamplitude} give $\mathrm{i}\epsilon_{ij}/2$, and the common neighbor gives $-\epsilon_{ik}\epsilon_{jk}\pi/8$. Since $\epsilon_{ik}\epsilon_{jk}=\chi\epsilon_{ij}$, the time shift changes the pair amplitude to $\epsilon_{ij}[\mathrm{i}/2+\beta-\chi\pi/8]$. There are three pair states and no larger nonempty even flip sets. Squaring these amplitudes and using equation~\eqref{eq:s:fieldtangentlaw} gives
\begin{equation}
	\label{eq:s:triangleevaluated}
	\begin{aligned}
		c_\varnothing&=3\pi/8, \qquad v_K=3\left(\frac14+\frac{\pi^2}{64}\right), \qquad v_H=3, \\
		\gamma&=-3\chi\pi/8, \qquad \beta_*=\chi\pi/8, \qquad v_{\min}=3/4, \\
		M_2(\tau_0+\beta\lambda, \lambda)&=\frac{\lambda^2}{\ln 2}\left[3+12\left(\beta-\frac{\chi\pi}{8}\right)^2\right]+O_N(\lambda^3).
	\end{aligned}
\end{equation}
To first order in the field the two minima shift in opposite directions. Their heights, and the magic at the common observation time $\tau_0$, agree to quadratic order. For $\lambda>0$ the frustrated triangle ($\chi=+1$ by the sign rule in Section~\ref{sec:s:signs}) shifts to later time. The horizontal coordinate of Fig.~1c is $x=(\tau-\tau_0)/\lambda$, so its limiting curves use $x=\beta$ in equation~\eqref{eq:s:triangleevaluated}.

\subsection{Time shifts on periodic lattices}

For the real input $\ket{s}$, reversing all bond signs complex conjugates the zero-field state and preserves the magic, as shown in Section~\ref{sec:s:signs}. Reversing all signs also reverses each triangle contribution to the shift, since a triangle has three bonds. For the lattices below, $m>0$, every spin has the same number $d\ge2$ of neighbors and every triangle has the same sign product $\chi$. Write $n_\triangle$ for the number of triangles. Equations~\eqref{eq:s:timeprojection} and~\eqref{eq:s:signedtrianglecovariance} reduce the shift to a count and a single integral,
\begin{equation}
	\label{eq:s:latticeshift}
	\beta_*=\frac{3\chi n_\triangle}{m}I_{d, 2}, \qquad
	I_{4, 2}=\frac{\pi}{32}, \qquad I_{6, 2}=\frac{\pi}{64}, \qquad I_{8, 2}=\frac{5\pi}{512}.
\end{equation}
The integrals follow from equation~\eqref{eq:s:betaintegrals}. A periodic cell is a finite portion of the lattice whose opposite boundaries are identified. Choose it large enough to retain $d$ distinct neighbors per spin and to give only triangles inherited from the infinite lattice. This includes a triangle split across a boundary of the drawn cell. A short periodic direction can also create extra triangles, such as the row of three mutually bonded sites in a square lattice only three sites across. Such triangles change the count.

First take only nearest-neighbor bonds. Count every bond at its two endpoints to get $m=Nd/2$, and count every triangle at its three vertices. On the triangular lattice, six triangles meet at each site. On the kagome lattice, triangles meet at corners and each spin belongs to two triangles. On the pyrochlore lattice, each spin lies at a corner shared by one tetrahedron from each of two orientations. Each tetrahedron supplies four triangular faces and there are $N/2$ tetrahedra, since each of the $N$ sites is counted twice among their four corners. These faces exhaust the triangles. Two edges in one tetrahedron place all three vertices there. A triangle using edges of three different tetrahedra would require the three tetrahedra to meet pairwise, but each contact must join opposite orientations. The sketch marks a site with an open circle and highlights the bonds meeting it in each geometry. In the tetrahedra, a rear edge is dashed for visibility.
\begin{center}
	\includegraphics[width=0.77\linewidth]{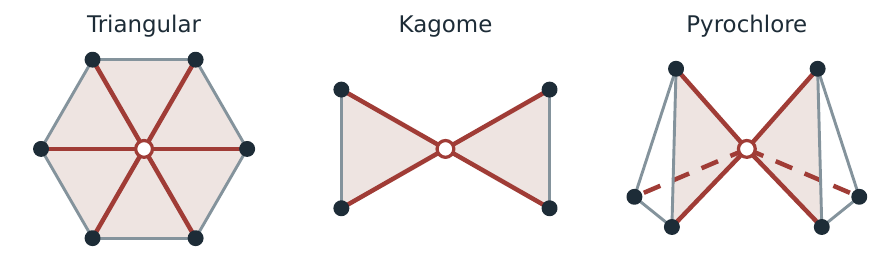}
	
	\begin{tabular}{lccc}
		Lattice & Neighbors per spin $d$ & Bonds per spin $m/N$ & Triangles per spin $n_\triangle/N$ \\
		\hline
		Triangular & $6$ & $3$ & $2$ \\
		Kagome & $4$ & $2$ & $2/3$ \\
		Pyrochlore & $6$ & $3$ & $2$
	\end{tabular}
\end{center}
All three have $\beta_*=\chi\pi/32$, with $\chi=+1$ for uniform antiferromagnetic bonds and $\chi=-1$ for uniform ferromagnetic bonds. The counts are proportional to $N$, so the ratio in equation~\eqref{eq:s:latticeshift} is already independent of the cell size under the conditions above.

For a square lattice with both diagonals of each elementary square included, every site has eight neighbors and $m=4N$. Every bond changes each coordinate by at most one, so the three vertices of any triangle take at most two adjacent values of each coordinate and therefore occupy one elementary square. There is one elementary square per spin, counting by the lower-left corner. Each square makes four triples, each with two nearest-neighbor bonds and one diagonal, so $n_\triangle=4N$. If the common nearest-neighbor sign is $\epsilon_1$ and the common diagonal sign is $\epsilon_2$, the product is $\epsilon_1^2\epsilon_2=\epsilon_2$ and $\beta_*=15\pi\epsilon_2/512$. With nearest-neighbor bonds alone, every step along the square or simple cubic lattice changes one coordinate by one. Three steps cannot close on the infinite lattice, since each step changes the parity of the coordinate sum. Cells that add no triangles then give $\beta_*=0$.

\subsection{Finite-size chain and ladder coefficients}

We now evaluate the size-dependent coefficients for the $X$-polarized chain and ladder of main-text equation~(10) and Section~\ref{sec:s:transfers}. The coefficient of $\lambda^2$ in $M_2$ is $4v_K/\ln 2$ at $\tau_0$ and $4(v_K-\gamma^2/m)/\ln 2$ at the shifted minimum by equations~\eqref{eq:s:fieldtangentlaw} and~\eqref{eq:s:timeprojection}. We first count the triangles to get $\gamma$, then group the amplitudes that reach the same flip set to get $v_K$.

\paragraph{Open $J_1$--$J_2$ chain.}
The nearest-neighbor coupling is $J_1=J$ and the next-nearest-neighbor coupling is $J_2=\eta J$ with $\eta=\pm1$. An open chain with $N\ge2$ has $N-1$ nearest-neighbor and $N-2$ next-nearest-neighbor bonds, so $m=2N-3$. For $N=2$ use the single-bond example after equation~\eqref{eq:s:strictfieldbound}, with $v_K=1$ and $\gamma=0$. For $N=3$ use the triangle result in equation~\eqref{eq:s:triangleevaluated} with $\chi=\eta$. For $N\ge4$ the two end spins belong to one triangle each, the next spin from each end to two, and the other $N-4$ spins to three each. Their respective degrees are two, three and four. With $g_N$ the sum of their triangle contributions before multiplying by the common sign product $\eta$, equations~\eqref{eq:s:integraltable} and~\eqref{eq:s:signedtrianglecovariance} give
\begin{equation}
	\label{eq:s:openchaincovariance}
	\gamma=-\eta g_N, \qquad
	g_N=2\frac{\pi}{8}+4\frac16+3(N-4)\frac{\pi}{32}=\frac23+\frac{(3N-4)\pi}{32}, \qquad
	\beta_*=\frac{\eta g_N}{2N-3}.
\end{equation}

The exact symmetry in Section~\ref{sec:s:signs} also relates the chains in a field. Applying $X$ on every second site takes $H_Z$ at $\eta$ to minus $H_Z$ at $-\eta$ and leaves $V_X$ and $\ket{s}$ unchanged. Complex conjugation of the time evolution in the computational basis then reverses the sign of the transformed Hamiltonian. Both operations preserve magic, giving $M_2(\tau, \lambda;\eta)=M_2(\tau, -\lambda;-\eta)$ for open or even periodic chains. In particular, the fixed-time coefficient $v_K$ for the open chain is the same for either sign.

Each center has at most four neighbors, so equation~\eqref{eq:s:flipset} only produces nonempty sets of two or four spins. For $N\ge7$ the sum of squared amplitudes is
\begin{equation}
	\label{eq:s:openchainvariance}
	v_K=\frac{7N}{32}+\frac{31}{72}+\frac{\pi}{24}+\frac{(19N-36)\pi^2}{1024}.
\end{equation}
The contributions below separate the real and imaginary parts from equation~\eqref{eq:s:groupedstars}. The periodic column applies to the chain with $N\ge9$, whose counts are derived after the open chain.
\begin{equation}
	\label{eq:s:chainvariancedecomposition}
	\begin{array}{c|cc}
		\text{Contribution}&\text{Open}, \ N\ge7&\text{Periodic}, \ N\ge9\\\hline
		\sum_{|F|=2}(\operatorname{Im}c_F)^2 &(4N+9)/32&N/8\\
		\sum_{|F|=2}(\operatorname{Re}c_F)^2 &1/6+\pi/24+5N\pi^2/512&10N\pi^2/1024\\
		\sum_{|F|=4}(\operatorname{Im}c_F)^2 &(27N-5)/288&3N/32\\
		\sum_{|F|=4}(\operatorname{Re}c_F)^2 &9(N-4)\pi^2/1024&9N\pi^2/1024
	\end{array}
\end{equation}
The imaginary pair terms are on the bonds, as in equation~\eqref{eq:s:edgeamplitude}. The two end nearest-neighbor bonds, two end next-nearest-neighbor bonds and four other bonds incident on degree-three sites have magnitudes $5/12$, $3/8$ and $7/24$, respectively. The remaining $2N-11$ bonds have magnitude $1/4$. Squaring and weighting by these counts gives the first open-chain entry.

For the real pair terms, choose positive signs using the chain symmetry. Put $w_i=I_{d_i, 2}$ for the contribution of a center $i$ and $n_{ij}=|\mathcal N_i\cap\mathcal N_j|$ for the number of neighbors shared by two centers. Write $\binom{n}{2}=n(n-1)/2$ for the number of unordered pairs among $n$ elements. A single center can reach $\binom{d_i}{2}$ pairs. Two different centers can both reach each of the $\binom{n_{ij}}{2}$ pairs in their common neighbor set. Expanding the square of the real part in equation~\eqref{eq:s:edgeamplitude} thus gives
\begin{equation}
	\label{eq:s:commonneighbornorm}
	\sum_{|F|=2}(\operatorname{Re}c_F)^2
	=\sum_i\binom{d_i}{2}w_i^2+2\sum_{i<j}\binom{n_{ij}}2 w_iw_j .
\end{equation}
Let $p_0=\pi/32$ and $r_0=1/6$. The two end centers have weight $4p_0$, the next two have $r_0$, and the others have $p_0$. The first sum in equation~\eqref{eq:s:commonneighbornorm} is $(6N+8)p_0^2+6r_0^2$. Only centers one or three sites apart can share two neighbors. At separation one, both shared neighbors exist for centers $i, i+1$ with $2\le i\le N-2$. At separation three, they exist for centers $i, i+3$ with $1\le i\le N-3$. The products $w_iw_j$ sum to $(N-5)p_0^2+2p_0r_0$ and $(N+1)p_0^2+2p_0r_0$ in the two classes. The total is $10Np_0^2+8p_0r_0+6r_0^2$, the second entry of equation~\eqref{eq:s:chainvariancedecomposition}.

A four-spin set has an imaginary term when one of its spins chooses the other three as neighbors. Four consecutive sites allow either of the middle two as center. Each also chooses one next-nearest-neighbor bond, so their signs agree for both $\eta$. The two sets at the ends have magnitude $1/3+1/8=11/24$, since one center has degree three. The $N-5$ other consecutive sets have magnitude $1/4$. The remaining $2(N-4)$ sets come from degree-four centers that omit one of their immediate neighbors. This leaves a gap on one side of the center, so no other spin can reach all three others in the set. Each has magnitude $1/8$. For the real four-spin terms, each of the $N-4$ degree-four centers chooses all its neighbors, excludes itself from the flipped set and gives a distinct set with amplitude $3\pi/32$. These are the last two open entries of equation~\eqref{eq:s:chainvariancedecomposition}. The four entries sum to equation~\eqref{eq:s:openchainvariance}. For shorter chains, the end regions overlap. Using equation~\eqref{eq:s:groupedstars} with the actual neighbors gives
\begin{equation}
	\label{eq:s:shortopenchain}
	\begin{array}{c|c}
		N&v_K\text{ for either }\eta\\\hline
		4&53/36+\pi^2/16\\
		5&55/36+5\pi/48+47\pi^2/1024\\
		6&259/144+\pi/48+5\pi^2/64
	\end{array}
\end{equation}

Use the short-chain variances in equation~\eqref{eq:s:shortopenchain} with the covariance in equation~\eqref{eq:s:openchaincovariance} to find the corresponding minimum heights.

\paragraph{Periodic $J_1$--$J_2$ chain.}
For $N\ge5$ the periodic chain has four distinct neighbors per spin and $m=2N$. To see when the open-chain interior counts apply around the whole ring, consider the separation of a pair, the shorter distance along the nearest-neighbor ring. For $N\ge9$, each separation $1, 2, 3, 4$ gives $N$ distinct pairs. The numbers of common centers are $2, 1, 2, 1$ and the products of the two signs through each center are respectively $\eta, 1, \eta, 1$. For example, a separation-three pair has two paths, one taking a nearest-neighbor step first and the other a next-nearest-neighbor step first. Both products are $\eta$, so the amplitudes add. The sum of their squares over all separations gives $(2^2+1^2+2^2+1^2)N(\pi/32)^2$ in equation~\eqref{eq:s:chainvariancedecomposition}. Each bond has imaginary magnitude $1/4$. For the four-spin sets, the two centers of each of the $N$ consecutive sets again have the same sign and give magnitude $1/4$ together. The other $2N$ imaginary sets have one center and magnitude $1/8$. Each spin also supplies one distinct real four-spin set. These counts apply to both signs even for odd $N\ge9$.

For $N\ge9$ there are $N$ consecutive triangles, each with product $\eta$, and each of their vertices has the same weight $I_{4, 2}$. Together with the periodic column of equation~\eqref{eq:s:chainvariancedecomposition}, this gives
\begin{equation}
	\label{eq:s:periodicchaincoefficients}
	\begin{aligned}
		m&=2N, \qquad v_K=N\left(\frac7{32}+\frac{19\pi^2}{1024}\right), \\
		\gamma&=-\eta\frac{3\pi N}{32}, \qquad \beta_*=\eta\frac{3\pi}{64}, \qquad
		\frac{v_{\min}}{N}=\frac7{32}+\frac{29\pi^2}{2048}.
	\end{aligned}
\end{equation}

Shorter rings merge some paths through periodicity. At $N=8$, the separation-four pairs each have two common centers. The general count of $N$ pairs with real amplitude of magnitude $\pi/32$ becomes $N/2$ pairs with magnitude $2(\pi/32)$. This adds $N\pi^2/1024$ to $v_K$. At $N=7$, four steps along the ring are the same displacement as three in the reverse direction. Each separation-three pair therefore acquires a third path, made of two next-nearest-neighbor steps with sign product $+1$. Its real amplitude is $-(2\eta+1)I_{4, 2}$. No separate class of separation-four pairs remains, so the real pair sum becomes $[4+1+(2\eta+1)^2]N(\pi/32)^2$ in place of $10N(\pi/32)^2$, and the two signs give different $v_K$. The separation-three pairs are not bonds, so they do not affect $\gamma$. At $N=6$ each spin is bonded to every spin except the opposite one, and the two triples of alternate sites are extra triangles with sign product $\eta^3=\eta$, giving eight triangles. At $N=5$ every pair is bonded, and the ten triangles split into five consecutive triples with product $\eta$ and five triples of the form $\{a, a+1, a+3\}$ with product $\eta^2=1$. Denote $\gamma$ at $\eta=\pm1$ by $\gamma_\pm$. Evaluating equations~\eqref{eq:s:groupedstars} and~\eqref{eq:s:signedtrianglecovariance} on each finite ring gives
\begin{equation}
	\label{eq:s:shortperiodicchain}
	\begin{array}{c|cc|cc}
		N&v_K(\eta=+1)&v_K(\eta=-1)&-\gamma_+/\pi&\gamma_-/\pi\\\hline
		5&15/8+135\pi^2/1024&5/8+55\pi^2/1024&15/16&0\\
		6&3/2+51\pi^2/256&3/2+51\pi^2/256&3/4&3/4\\
		7&49/32+161\pi^2/1024&49/32+105\pi^2/1024&21/32&21/32\\
		8&7/4+5\pi^2/32&7/4+5\pi^2/32&3/4&3/4
	\end{array}
\end{equation}
The triangle count in equation~\eqref{eq:s:periodicchaincoefficients} already holds at $N=7, 8$, so those two sizes have the same shift $\eta3\pi/64$ as the larger rings. Their heights use the finite variances in equation~\eqref{eq:s:shortperiodicchain}. The local counts give equal quadratic heights between signs for $N\ge9$, including odd rings. For open and even periodic chains, the exact joint reversal of field and $\eta$ derived above relates the full response curves.

\paragraph{Two-leg ladder.}
Let $L$ be the number of rungs, each joining the two legs, with $N=2L$ spins. All bonds are positive. For open boundaries and $L\ge3$, the four end spins have two neighbors and the others have three. There are $m=3L-2$ bonds and no triangles, giving $\gamma=\beta_*=0$. For imaginary pair terms the two end rungs give magnitude $1/2$ and the four end leg bonds give $5/12$. The other bonds give $1/3$. The real pairs are the two diagonals of each square and the pairs two rungs apart on one leg. A diagonal has two centers. In an end square their degrees are two and three, while in an interior square both are three. The pairs on one leg have one center of degree three. Finally, each degree-three center gives a distinct imaginary four-spin set consisting of the center and its three neighbors, with amplitude $-\mathrm{i}/3$. Equations~\eqref{eq:s:integraltable} and~\eqref{eq:s:groupedstars} then give
\begin{equation}
	\label{eq:s:openladdercoefficient}
	\begin{aligned}
		\sum_{|F|=2}(\operatorname{Im}c_F)^2&=\frac L3+\frac{11}{36}, \\
		\sum_{|F|=2}(\operatorname{Re}c_F)^2
		&=4\left(\frac\pi8+\frac16\right)^2+\frac{2(L-3)}9+\frac{L-2}{18}, \\
		\sum_{|F|=4}|c_F|^2&=\frac{2(L-2)}9, \\
		v_K&=\frac{5L}6-\frac{29}{36}+\frac\pi6+\frac{\pi^2}{16}.
	\end{aligned}
\end{equation}
For $L=1$ there is one bond and $v_K=1$. At $L=2$ there is one square. The squared imaginary parts of the four edge amplitudes sum to one. The two diagonal pairs each have real amplitude $-2I_{2, 2}$, so $v_K=1+\pi^2/8$.

Periodic ladders have distinct bonds for $L\ge3$ and are triangle-free for $L\ge4$. With $L\ge5$, every spin has degree three. The imaginary pair sum is $L/3$, the real pair sum is $2L/9+L/18$ from the diagonals and same-leg pairs, and the imaginary four-spin sum is $2L/9$. Thus
\begin{equation}
	\label{eq:s:periodicladdercoefficient}
	m=3L, \qquad v_K=5L/6, \qquad \gamma=\beta_*=0\qquad(L\ge5).
\end{equation}
At $L=4$, the opposite pairs on a leg each have two common centers. Their squared amplitudes add $2/9$ to $5L/6$, giving $v_K=32/9$ with $m=12$ and $\gamma=0$. At $L=3$ each leg is a triangle. In equation~\eqref{eq:s:groupedstars} the nine bonds contribute squared imaginary parts $9(1/3)^2=1$, the six leg bonds also have real part $-1/6$ from the third spin of their leg, the six pairs on opposite legs at different rungs have real part $-1/3$ from two centers, and the six four-spin sets add $6/9$. The total is $v_K=1+1/6+2/3+2/3=5/2$, with $m=9$. Equation~\eqref{eq:s:signedtrianglecovariance} gives $\gamma=-1$ from the two leg triangles, so $\beta_*=1/9$ and $v_{\min}=43/18$.

An open ladder or a periodic ladder with even $L$ is bipartite, meaning its spins can be split into two groups so that each bond joins different groups. Applying $X$ on one group changes the sign of every bond while preserving $V_X$ and $\ket{s}$. As for the chain, complex conjugation then restores the bond signs and reverses the field. The ladder magic is therefore even in $\lambda$ at fixed time for these boundaries. For a periodic ladder with odd $L\ge5$, equation~\eqref{eq:s:periodicladdercoefficient} still gives zero linear shift by the absence of triangles.

\paragraph{Comparison with the finite systems and the large-size coefficients.}
For the $64$-spin chains in main-text Fig.~4a, equations~\eqref{eq:s:openchaincovariance} and~\eqref{eq:s:periodicchaincoefficients} give $\beta_*/\eta\approx0.152988$ for open and $0.147262$ for periodic boundaries. The exact symmetry pairs the minimum at $\eta=+1$ and field $\lambda$ with that at $\eta=-1$ and field $-\lambda$. At the same field, half the difference of the two minimum times selects the part that changes sign under field reversal. Its leading term is $\beta_*\lambda$ with $\beta_*$ for $\eta=+1$. Their mean displacement from $\tau_0$ has no linear term. For the $32$-rung ladders in Fig.~4b, equations~\eqref{eq:s:openladdercoefficient} and~\eqref{eq:s:periodicladdercoefficient} give a nonzero quadratic height with no linear shift.

Define $C_N^{\mathrm{fixed}}=4v_K/N$ at $\tau_0$ and $C_N^{\mathrm{adjusted}}=4v_{\min}/N$ at the shifted minimum. In either case the corresponding $C_N$ gives $M_2/N=C_N\lambda^2/\ln 2+O_N(\lambda^3)$. Taking the large-size limit of the coefficients in equations~\eqref{eq:s:openchainvariance}, \eqref{eq:s:openchaincovariance}, \eqref{eq:s:periodicchaincoefficients}, \eqref{eq:s:openladdercoefficient} and~\eqref{eq:s:periodicladdercoefficient} gives
\begin{equation}
	\label{eq:s:fieldbulkcoefficients}
	\begin{array}{l|cc}
		\text{Geometry, open or periodic}&\displaystyle\lim_{N\to\infty} C_N^{\mathrm{fixed}}&\displaystyle\lim_{N\to\infty} C_N^{\mathrm{adjusted}}\\\hline
		J_1\text{--}J_2\text{ chain}&7/8+19\pi^2/256&7/8+29\pi^2/512\\
		\text{Two-leg ladder}&5/3&5/3
	\end{array}
\end{equation}
Equation~\eqref{eq:s:fieldbulkcoefficients} takes the small-field expansion at each fixed $N$ before the large-size limit. Taking $N\to\infty$ at nonzero field would require separate control of the remainders. We checked the finite formulas independently by evaluating $K$ from the energy gaps of the single flips in equation~\eqref{eq:s:interactionpicture}, in the computational basis, and then forming $v_K$ and $\gamma$. This covers both signs of the chain through sixteen spins and both boundary conditions of the ladder through eight rungs.

In Section~\ref{sec:s:response} we keep the same field Hamiltonian and change the initial state. There $T=\tau_0$ denotes the upper limit of the time integrals, and $U_0$ without an argument is $U_0(\tau_0)$.

\section{The initial state changes the leading power of the field}
\label{sec:s:response}

Section~\ref{sec:s:fields} used the $X$-polarized initial state $\ket{+}^{\otimes N}$. For that state the bound in equation~\eqref{eq:s:strictfieldbound} keeps the quadratic coefficient positive. We work in the same setting. The bond set $E$ has $m=|E|$ bonds, each of magnitude $J$ and sign $\epsilon_{ij}=\pm1$. The field has the same signed strength $h$ along $x$ at every spin. The dimensionless time and field are $\tau=Jt$ and $\lambda=h/J$. For an initial state $\ket{s}$, a Hermitian operator $B$ and a pure state $\ket{\psi}$, the notation of that section and of equation~\eqref{eq:s:purity_normalization} is
\begin{equation}
	\label{eq:s:responsenotation}
	\begin{aligned}
		&H/J=H_Z+\lambda V_X, \qquad H_Z=\sum_{\{i, j\}\in E}\epsilon_{ij}Z_iZ_j, \qquad V_X=\sum_{i=1}^NX_i, \\
		&U(\tau, \lambda)=e^{-\mathrm{i}\tau(H_Z+\lambda V_X)}=U_0(\tau)U_I(\tau, \lambda), \qquad U_0(\tau)=U(\tau, 0), \\
		&V_I(u)=U_0(u)^\dagger V_XU_0(u), \qquad K=\int_0^{\tau_0}V_I(u)\,du, \qquad \tau_0=\pi/4, \\
		&\langle B\rangle_s=\langle s|B|s\rangle, \qquad \Delta B=B-\langle B\rangle_sI, \qquad \Var_sB=\langle(\Delta B)^2\rangle_s, \\
		&v_K=\Var_sK, \qquad v_H=\Var_sH_Z, \qquad \gamma=\operatorname{Re}\langle s|\Delta H_Z\Delta K|s\rangle, \\
		&\Ptwo(\psi)=2^{-N}\sum_Q|\langle\psi|Q|\psi\rangle|^4, \qquad M_2(\psi)=-\log_2\Ptwo(\psi).
	\end{aligned}
\end{equation}
The factor $U_I$ is the evolution with the bond rotation undone, and $K$ is the field it accumulates up to $\tau_0$. At $\tau_0$ the bond evolution $U_0(\tau_0)$ is a Clifford operation in the sense of Section~\ref{sec:s:weights}, which also defines pure stabilizer states. The sum in $\Ptwo$ runs over the $4^N$ Pauli strings $Q$. A remainder $O_N(z^r)$ is a scalar, state or operator whose magnitude or norm is at most a constant times $|z|^r$ near $z=0$, with the constant allowed to depend on $N$. The expansion in equation~\eqref{eq:s:fieldtangentlaw} holds for any pure stabilizer initial state. For stabilizer states other than $\ket{+}^{\otimes N}$ the variance $v_K$ can vanish, which removes the $\lambda^2$ term of $M_2$ at $\tau_0$. If $v_H$ is zero as well, as for the computational-basis states below, we have $\Delta H_Z\ket{s}=0$ and $\gamma=0$. Equation~\eqref{eq:s:timeprojection} then shows that the $\lambda^2$ term is absent for any time shift. Since the full Hamiltonian is kept, every phase below comes from the energies of the states the field reaches, as in equation~\eqref{eq:s:fullphysicalcounterexample}. For an initial state in the computational basis we now find the leading nonzero order in the field.

\subsection{Second-order paths on a four-regular graph with positive bonds}
\label{sec:s:quarticpaths}

We take a four-regular graph, in which every spin has four distinct neighbors, with $\epsilon_{ij}=+1$ on all bonds. The periodic $J_1$--$J_2$ chain of main-text equation~(10) with $J_2=J_1$ and $N\ge5$ is an example. Periodic square lattices and the kagome lattice drawn in Section~S5.D, whose corner-sharing triangles give each spin four neighbors, also qualify once they are large enough for these four neighbors to be distinct. The Hamiltonian has no single-spin $Z_i$ terms. The initial state is $\ket{\boldsymbol0}=\ket0^{\otimes N}$, where $\boldsymbol0$ is the all-zero bit string, and a flipped spin is in state $\ket1$. We write $\ket{i}$ for the configuration in which only spin $i$ is flipped and $\ket{ij}$ for the one with spins $i$ and $j$ flipped. More generally, $\ket{A}$ has the spins of a set $A$ flipped. Each such configuration is an eigenstate of $H_Z$ with eigenvalue $\mathcal E_A$. The edge boundary $\partial A$ is the set of bonds with exactly one end in $A$. On $\ket{A}$ the operator $Z_k$ has eigenvalue $z_k=-1$ for $k\in A$ and $z_k=+1$ otherwise, so a bond term $Z_kZ_l$ contributes $z_kz_l$, which is $-1$ exactly on the bonds of $\partial A$. Summing the $m$ bond eigenvalues and counting the boundary bonds of one or two flipped spins gives
\begin{equation}
	\label{eq:s:flippedenergies}
	\begin{aligned}
		\mathcal E_A&=\sum_{\{k, l\}\in E}z_kz_l=(m-|\partial A|)-|\partial A|=m-2|\partial A|, \qquad m=2N, \\
		|\partial\{i\}|&=4, \qquad |\partial\{i, j\}|=\begin{cases}6, &\{i, j\}\in E, \\8, &\{i, j\}\notin E, \end{cases}\\
		\mathcal E_{\{i\}}-m&=-8, \qquad \mathcal E_{\{i, j\}}-m=\begin{cases}-12, &\{i, j\}\in E, \\-16, &\{i, j\}\notin E.\end{cases}
	\end{aligned}
\end{equation}
Here $m=|E|=2N$, since the $N$ spins have four bond ends each and every bond has two ends. A single flip cuts all four bonds of the flipped spin. Two flipped spins have four bonds each, eight in all. For neighbors, the bond joining them is counted twice among these eight, has both ends flipped and does not cross the boundary. Subtracting it twice leaves six.

\begin{figure}[!htb]
	\centering
	\includegraphics[width=0.94\linewidth]{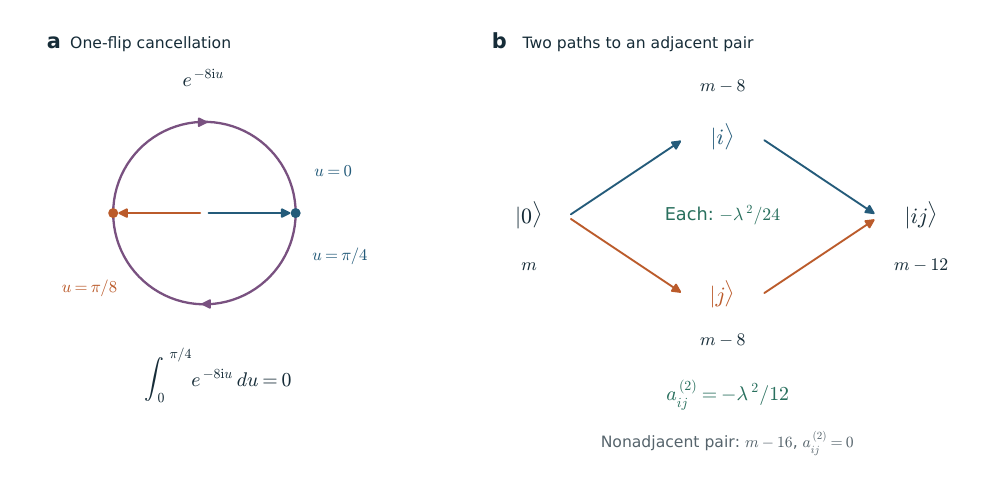}
	\caption{\textbf{Cancellation of single flips and the surviving paths to adjacent pairs.} The initial state is $\ket{\boldsymbol0}=\ket{0}^{\otimes N}$, drawn as $\ket{0}$ in panel b, on a four-regular graph with all bonds $+J$, no single-spin $Z_i$ terms and a uniform transverse field. Each level in panel b is labeled by its eigenvalue of $H_Z$, and $m=|E|$ is the eigenvalue of the initial state. Here $\tau=Jt$, $\lambda=h/J$ and $\tau_0=\pi/4$. \textbf{a}, A single flip lowers the eigenvalue of $H_Z$ by eight. Its phase $e^{-8\mathrm{i}u}$ goes once around the unit circle as the time $u$ of the flip runs from zero to $\pi/4$, passing $-1$ at $u=\pi/8$, so the first-order time integral vanishes. \textbf{b}, For an adjacent pair, both time-ordered paths pass through the eigenvalue $m-8$ and end at $m-12$. Relative to the zero-field phase $e^{-\mathrm{i}m\tau_0}$ of the initial state, each path contributes $-\lambda^2/24$. The two paths add up to the second-order amplitude $a_{ij}^{(2)}=-\lambda^2/12$, the coefficient of each $\ket{ij}$ in equation~\eqref{eq:s:returnpaths}. A nonadjacent pair ends at $m-16$, and its second-order amplitude vanishes.} \label{fig:s:paths}
\end{figure}

Write $\ket{\psi(T, \lambda)}=U(T, \lambda)\ket{\boldsymbol0}=U_0(T)U_I(T, \lambda)\ket{\boldsymbol0}$ for the evolved state, with $T=\tau_0=\pi/4$ as set at the end of Section~\ref{sec:s:fields}. The operator $U_I$ describes the evolution in the interaction picture, in which the bond evolution $U_0$ has been undone. Integrating its equation of motion in equation~\eqref{eq:s:interactionpicture} from $U_I(0, \lambda)=I$ leads to the first line below. Inserting the first-order solution $U_I(v, \lambda)=I-\mathrm{i}\lambda\int_0^v du\,V_I(u)+O_N(\lambda^2)$ into the integral gives the second line, the Dyson series of $U_I$ in powers of $\lambda$ up to second order. In the second-order term the later time $v$ stands to the left of the earlier time $u$. Since $U_0(u)\ket{B}=e^{-\mathrm{i}\mathcal E_Bu}\ket{B}$, the field $V_I(u)=U_0(u)^\dagger V_XU_0(u)$ carries the phase of the energy change between configurations,
\begin{equation}
	\label{eq:s:dysonexpansion}
	\begin{aligned}
		U_I(T, \lambda)&=I-\mathrm{i}\lambda\int_0^T dv\,V_I(v)U_I(v, \lambda) \\
		&=I-\mathrm{i}\lambda\int_0^T du\,V_I(u)-\lambda^2\int_0^T dv\int_0^v du\,V_I(v)V_I(u)+O_N(\lambda^3), \\
		\langle A|V_I(u)|B\rangle&=e^{\mathrm{i}(\mathcal E_A-\mathcal E_B)u}\langle A|V_X|B\rangle .
	\end{aligned}
\end{equation}
The matrix element $\langle A|V_X|B\rangle$ is one when the sets $A$ and $B$ differ by a single spin and zero otherwise. The gap of a flip is the change it causes in the eigenvalue of $H_Z$, written $\Delta E$ in main-text Methods Sec.~A\,7. A single flip with gap $\omega$ gives the elementary integral $\mathcal F(\omega)$. A path whose first flip, at time $u$, has gap $\omega_1$ and whose second flip, at the later time $v$, has gap $\omega_2$ gives $\mathcal G(\omega_2, \omega_1)$. In $\mathcal G$ the inner integral over $u$ is done first,
\begin{equation}
	\label{eq:s:dysonintegrals}
	\begin{aligned}
		\mathcal F(\omega)&=\int_0^T e^{\mathrm{i}\omega u}\,du
		=\begin{cases}(e^{\mathrm{i}\omega T}-1)/(\mathrm{i}\omega), &\omega\ne0, \\T, &\omega=0, \end{cases}\\
		\mathcal G(\omega_2, \omega_1)&=\int_0^T dv\,e^{\mathrm{i}\omega_2v}\int_0^v du\,e^{\mathrm{i}\omega_1u}
		=\int_0^T dv\,e^{\mathrm{i}\omega_2v}\,\frac{e^{\mathrm{i}\omega_1v}-1}{\mathrm{i}\omega_1} \\
		&=\frac{\mathcal F(\omega_1+\omega_2)-\mathcal F(\omega_2)}{\mathrm{i}\omega_1}\qquad(\omega_1\ne0).
	\end{aligned}
\end{equation}

At first order the amplitude of $\ket{i}$ in $U_I\ket{\boldsymbol0}$ is $-\mathrm{i}\lambda\int_0^T du\,\langle i|V_I(u)|\boldsymbol0\rangle=-\mathrm{i}\lambda\mathcal F(-8)$, since flipping spin $i$ has the gap $-8$ of equation~\eqref{eq:s:flippedenergies}. It vanishes because $e^{-8\mathrm{i}T}=1$ (Fig.~\ref{fig:s:paths}a). Every single flip has this gap, so $K\ket{\boldsymbol0}=0$, with no component along $\ket{\boldsymbol0}$ that would add a first-order phase. Since $V_X\ket{\boldsymbol0}=\sum_i\ket{i}$ is nonzero, the cancellation comes from the time integral over the whole interval.

At second order a path flips one spin and then a second one. For the path $\boldsymbol0\to i\to ij$ the first gap is $\omega_1=\mathcal E_{\{i\}}-m=-8$ and the second is $\omega_2=\mathcal E_{\{i, j\}}-\mathcal E_{\{i\}}$. Along the path the two matrix elements of equation~\eqref{eq:s:dysonexpansion} give the integrand $e^{\mathrm{i}\omega_2v}e^{\mathrm{i}\omega_1u}$, so the path adds $-\lambda^2\mathcal G(\omega_2, \omega_1)$ to $\langle ij|U_I(T, \lambda)|\boldsymbol0\rangle$. Returning from the interaction picture multiplies the amplitude of $\ket{ij}$ by $e^{-\mathrm{i}\mathcal E_{\{i, j\}}T}$. Relative to the zero-field phase $e^{-\mathrm{i}mT}$ of $\ket{\boldsymbol0}$, this factor is $e^{-\mathrm{i}(\mathcal E_{\{i, j\}}-m)T}$. As in main-text Methods Sec.~A\,7, we write $a_{ij}^{(2)}$ for the term of order $\lambda^2$ in $e^{\mathrm{i}mT}\langle ij|\psi(T, \lambda)\rangle$. For an adjacent pair, equation~\eqref{eq:s:flippedenergies} gives $\omega_2=(m-12)-(m-8)=-4$ and the factor $e^{12\mathrm{i}T}$. At $T=\pi/4$ we have $e^{\pm4\mathrm{i}T}=e^{\pm\mathrm{i}\pi}=-1$ and $e^{\pm12\mathrm{i}T}=e^{\pm3\mathrm{i}\pi}=-1$. Equation~\eqref{eq:s:dysonintegrals} then yields the contribution of this path to $a_{ij}^{(2)}$,
\begin{equation}
	\label{eq:s:adjacentdysonpath}
	\begin{aligned}
		\mathcal F(-4)&=\frac{e^{-4\mathrm{i}T}-1}{-4\mathrm{i}}=\frac{-2}{-4\mathrm{i}}=-\frac{\mathrm{i}}{2}, \qquad
		\mathcal F(-12)=\frac{e^{-12\mathrm{i}T}-1}{-12\mathrm{i}}=\frac{-2}{-12\mathrm{i}}=-\frac{\mathrm{i}}{6}, \\
		\mathcal G(-4, -8)&=\frac{\mathcal F(-12)-\mathcal F(-4)}{-8\mathrm{i}}
		=\frac{-\mathrm{i}/6+\mathrm{i}/2}{-8\mathrm{i}}=\frac{\mathrm{i}/3}{-8\mathrm{i}}=-\frac1{24}, \\
		a_{ij}^{(2)}\big|_{\boldsymbol0\to i\to ij}
		&=e^{12\mathrm{i}T}\left[-\lambda^2\mathcal G(-4, -8)\right]
		=(-1)\frac{\lambda^2}{24}=-\frac{\lambda^2}{24}.
	\end{aligned}
\end{equation}
The other time order, $\boldsymbol0\to j\to ij$, has the same gaps and so the same amplitude, since spin $j$ also has four bonds. Together they give $a_{ij}^{(2)}=-\lambda^2/12$ for each bond (Fig.~\ref{fig:s:paths}b). For a nonadjacent pair the second flip cuts four new bonds, so $\omega_2=(m-16)-(m-8)=-8$ in either time order. The integrand $e^{-8\mathrm{i}v}e^{-8\mathrm{i}u}$ is then symmetric under exchange of $u$ and $v$. The square $0\le u, v\le T$ splits into the triangles $u<v$ and $u>v$, with equal integrals, so the time-ordered integral is half the square of the one-flip integral, $\mathcal G(-8, -8)=\mathcal F(-8)^2/2=0$. The closed form in equation~\eqref{eq:s:dysonintegrals} agrees, since $\mathcal F(-16)=\mathcal F(-8)=0$.

The remaining second-order paths flip the same spin twice and return to $\ket{\boldsymbol0}$. There are $N$ of them, one for each spin, with $\omega_1=-8$ and $\omega_2=8$. Each contributes $-\lambda^2\mathcal G(8, -8)$ to the amplitude of $\ket{\boldsymbol0}$, with no extra phase relative to $e^{-\mathrm{i}mT}$ because it ends on $\ket{\boldsymbol0}$. With $\mathcal F(0)=T$ and $\mathcal F(8)=0$, collecting all second-order terms gives
\begin{equation}
	\label{eq:s:returnpaths}
	\begin{aligned}
		\mathcal G(8, -8)&=\frac{\mathcal F(0)-\mathcal F(8)}{-8\mathrm{i}}=\frac{T}{-8\mathrm{i}}=\frac{\mathrm{i}T}{8}, \qquad
		-N\lambda^2\mathcal G(8, -8)=-\frac{\mathrm{i}NT}{8}\lambda^2, \\
		e^{\mathrm{i}mT}\ket{\psi(T, \lambda)}
		&=\left(1-\frac{\mathrm{i}NT}{8}\lambda^2\right)\ket{\boldsymbol0}
		-\frac{\lambda^2}{12}\sum_{\{i, j\}\in E}\ket{ij}
		+O_N(\lambda^3).
	\end{aligned}
\end{equation}
To this order the amplitude of $\ket{\boldsymbol0}$ acquires the phase $\exp(-\mathrm{i}NT\lambda^2/8)$ and keeps its modulus. Once this phase is removed, normalization changes the modulus of the amplitude only at order $\lambda^4$, to $\sqrt{1-p}=1-p/2+O(p^2)$, where $p$ is the probability outside the initial state,
\begin{equation}
	\label{eq:s:quarticdeparture}
	p=\sum_{x\ne\boldsymbol0}|\langle x|\psi(T, \lambda)\rangle|^2
	=\sum_{\{i, j\}\in E}\left|a_{ij}^{(2)}\right|^2+O_N(\lambda^6)
	=m\left(\frac{\lambda^2}{12}\right)^2+O_N(\lambda^6)
	=\frac{m}{144}\lambda^4+O_N(\lambda^6).
\end{equation}
Each power of $\lambda$ comes with one $V_X$, which flips one spin. Amplitudes of configurations with an even number of flipped spins thus contain only even powers of $\lambda$. Those with an odd number contain only odd powers. The single flips cancel at first order, so here the odd amplitudes start at order $\lambda^3$ and enter $p$ at order $\lambda^6$. Nonadjacent pairs and configurations with four or more flipped spins first appear at order $\lambda^4$ and contribute to $p$ only from order $\lambda^8$. With the phase of its $\ket{\boldsymbol0}$ amplitude removed, the state already has the form of equation~\eqref{eq:s:departurestate} with reference state $\ket{\boldsymbol0}$. Equation~\eqref{eq:s:departurepurity} and the bound on the remaining Pauli strings that follows it give $M_2=4p/\ln2+O_N(p^2)$. With $p$ from equation~\eqref{eq:s:quarticdeparture}, this is main-text equation~(17),
\begin{equation}
	\label{eq:s:quarticmagic}
	\begin{aligned}
		M_2(T, \lambda)&=\frac{4}{\ln2}\,\frac{m}{144}\lambda^4+O_N(\lambda^6) \\
		&=\frac{m}{36\ln2}\lambda^4+O_N(\lambda^6)
		=\frac{N}{18\ln2}\lambda^4+O_N(\lambda^6).
	\end{aligned}
\end{equation}

Write $\partial_\lambda$ for the derivative with respect to $\lambda$ at fixed $T$ and $\ket{\psi}=\ket{\psi(T, \lambda)}$. For a pure state, the quantum Fisher information for the field is four times the squared norm of the part of $\ket{\partial_\lambda\psi}$ orthogonal to $\ket{\psi}$~\cite{BraunsteinCaves1994}. At zero field, equation~\eqref{eq:s:interactionpicture} gives $\ket{\psi}=U_0(T)\ket{\boldsymbol0}$ and $\ket{\partial_\lambda\psi}=U_0(T)(-\mathrm{i}K)\ket{\boldsymbol0}$. The unitary $U_0(T)$ does not depend on $\lambda$ and drops out of both inner products, so
\begin{equation}
	\label{eq:s:fieldfisher}
	\begin{aligned}
		F_Q^{(\lambda)}
		&=4\left(\langle\partial_\lambda\psi|\partial_\lambda\psi\rangle
		-|\langle\psi|\partial_\lambda\psi\rangle|^2\right), \\
		F_Q^{(\lambda)}\big|_{T, 0}&=4\left(\langle K^2\rangle_{\boldsymbol0}-\langle K\rangle_{\boldsymbol0}^2\right)=4\Var_{\boldsymbol0}K=0.
	\end{aligned}
\end{equation}
Without a time shift, equation~\eqref{eq:s:fieldtangentlaw} makes the coefficient of $\lambda^2$ in $M_2$ equal to $F_Q^{(\lambda)}/\ln2$. Both vanish here. Equation~\eqref{eq:s:fieldfisher} gives only the sensitivity to $\lambda$ at zero field and at time $T$. The initial state is an eigenstate of $H_Z$ and has zero magic at all times without the field, so the zero-field magic has no isolated minimum that could be displaced.

A symmetry argument shows that $M_2$ is even in $\lambda$ at fixed time, to all orders. Let $P=\prod_iZ_i$, a Pauli string and therefore a Clifford operator. Conjugation by $P$ reverses each $X_i$ and keeps each $Z_i$, giving $P(H_Z+\lambda V_X)P=H_Z-\lambda V_X$. The string $P$ also leaves $\ket{\boldsymbol0}$ unchanged. The state at field $-\lambda$ is $P$ times the state at field $\lambda$. By Clifford invariance, $M_2(\tau, \lambda)=M_2(\tau, -\lambda)$ at every fixed $\tau$. The same holds for any initial state that is invariant under $P$ up to a phase. The relation need not hold for $\ket{+}^{\otimes N}$ or for an arbitrary initially magical state. The argument also fails when the final time is moved to $T+\beta\lambda$, since reversing $\lambda$ then moves the final time to $T-\beta\lambda$.

Such a shift lets the field act for an extra time $\beta\lambda$ after the phase $e^{-8\mathrm{i}u}$ has returned to one. For every spin this adds the single-flip amplitude $-\mathrm{i}\lambda\int_T^{T+\beta\lambda}e^{-8\mathrm{i}u}\,du=-\mathrm{i}\beta\lambda^2+O(\lambda^3)$. These single flips are orthogonal to the pair states. Their probability adds to $p$. The extra bond rotation $e^{-\mathrm{i}\beta\lambda H_Z}$ is diagonal in the computational basis and leaves $p$ unchanged. A pair path with only its second flip in the extra time starts from the single-flip amplitude at $T$, which has no first-order part. The pair amplitudes keep their modulus $\lambda^2/12$ up to corrections of order $\lambda^4$, the order of two flips within the extra time. The probability outside $\ket{\boldsymbol0}$ grows by $N\beta^2\lambda^4+O_N(\lambda^5)$, where the remainder can now contain odd powers because the symmetry under $P$ no longer applies. The coefficient of $\lambda^4$ in $M_2$ becomes $4(m/144+N\beta^2)/\ln2$, which is smallest without a shift. For a shift of order $\lambda^2$, the change in $p$ is of order $\lambda^6$.

\subsection{When the cancellation fails}

Keep the initial state $\ket{\boldsymbol0}$ but allow any signed graph with at most one bond per pair of distinct spins, as in equation~\eqref{eq:s:fieldmodel}. With $\mathcal N_i$ the set of neighbors of spin $i$, define the signed degree $s_i=\sum_{j\in\mathcal N_i}\epsilon_{ij}$. Flipping spin $i$ changes the eigenvalue of each bond term $\epsilon_{ij}Z_iZ_j$ at that spin from $\epsilon_{ij}$ to $-\epsilon_{ij}$. A single flip therefore has the gap $\mathcal E_{\{i\}}-\mathcal E_\varnothing=-2s_i$, where $\mathcal E_\varnothing$ is the eigenvalue of $\ket{\boldsymbol0}$. By equation~\eqref{eq:s:dysonexpansion}, $\langle i|V_I(u)|\boldsymbol0\rangle=e^{-2\mathrm{i}s_iu}$, and integrating up to $T$ gives $K\ket{\boldsymbol0}$ below. Because $V_X$ has no diagonal matrix elements, $\langle K\rangle_{\boldsymbol0}=0$, and the variance of $K$ is the squared norm of $K\ket{\boldsymbol0}$. With $|e^{\mathrm{i}\omega T}-1|^2=4\sin^2(\omega T/2)$ and $T=\pi/4$, the variance is then exactly
\begin{equation}
	\label{eq:s:signeddegreevariance}
	\begin{aligned}
		K\ket{\boldsymbol0}&=\sum_i\mathcal F(-2s_i)\ket{i}, \qquad
		\Var_{\boldsymbol0}K=\sum_i|\mathcal F(-2s_i)|^2, \qquad
		|\mathcal F(\omega)|^2=\frac{4\sin^2(\omega T/2)}{\omega^2}\quad(\omega\ne0), \\
		|\mathcal F(-2s_i)|^2&=\begin{cases}\sin^2(\pi s_i/4)/s_i^2, &s_i\ne0, \\
			\pi^2/16, &s_i=0.
		\end{cases}
	\end{aligned}
\end{equation}
The first-order cancellation depends only on the single-flip gaps $-2s_i$. The contribution of spin $i$ vanishes exactly when $s_i$ is a nonzero multiple of four. A spin with signed degree four contributes zero, as in Section~\ref{sec:s:quarticpaths}. For signed degrees three and two the values are $\sin^2(3\pi/4)/9=1/18$ and $\sin^2(\pi/2)/4=1/4$. For other signed graphs with a vanishing first order, the two-flip gaps must be recomputed before a quartic coefficient is used. The variance $v_H=\Var_{\boldsymbol0}H_Z$ and the covariance $\gamma$ of equation~\eqref{eq:s:timeprojection} vanish for $\ket{\boldsymbol0}$, an eigenstate of $H_Z$. When the first order survives, equation~\eqref{eq:s:fieldtangentlaw} gives $M_2=4\lambda^2\Var_{\boldsymbol0}K/\ln2+O_N(\lambda^3)$ for any time shift $\beta$. In the periodic $J_1$--$J_2$ chain with $J_2=-J_1$, each spin has two positive and two negative bonds, so $s_i=0$ for all $i$. Each single flip has zero gap and contributes $\mathcal F(0)^2=T^2$, giving $\Var_{\boldsymbol0}K=NT^2=N\pi^2/16$. For $N\ge5$ the magic is
\begin{equation}
	\label{eq:s:negativechainzeroinput}
	M_2(T, \lambda)=\frac{N\pi^2}{4\ln2}\lambda^2+O_N(\lambda^4).
\end{equation}
The remainder is of order $\lambda^4$ because the symmetry under $P$ removes the odd powers.

An open $J_1$--$J_2$ chain with $J_2=J_1$ and $N\ge4$ has two end spins with two neighbors, the two spins next to them with three neighbors and $N-4$ spins with four. With all bonds positive, each signed degree equals the number of neighbors. Equation~\eqref{eq:s:signeddegreevariance} gives $1/4$ for each end spin, $1/18$ for each of the two spins next to them and zero for the others. The boundary contribution and the magic follow in closed form,
\begin{equation}
	\label{eq:s:zeroinputboundary}
	\Var_{\boldsymbol0}K
	=2\left(\frac14\right)+2\left(\frac1{18}\right)=\frac{11}{18}, \qquad
	M_2(T, \lambda)=\frac{22}{9\ln2}\lambda^2+O_N(\lambda^4).
\end{equation}
The pattern of neighbor numbers is already $(2, 3, 3, 2)$ at $N=4$. Since $v_H=0$, a time shift of order $\lambda$ cannot change this quadratic coefficient. The coefficient does not depend on $N$ and vanishes per spin for large $N$. The quartic coefficient of the periodic chain with positive bonds in equation~\eqref{eq:s:quarticmagic} grows in proportion to $N$. Both coefficients are taken at fixed $N$, with the weak-field limit before any large-size limit. We computed the exact evolution of chains with $N=4$ and $7$, with fields of both signs, and summed over all $4^N$ Pauli strings. This reproduces the boundary coefficient to within $1.1\times10^{-10}$.

\subsection{An initially magical product state can respond linearly}

Consider two spins with $H_Z=Z_1Z_2$ and $V_X=X_1+X_2$, and the product initial state
\begin{equation}
	\label{eq:s:magicalinput}
	\ket{\phi_0}=\ket0\otimes
	\left[\cos(\pi/12)\ket0+\mathrm{i}\sin(\pi/12)\ket1\right].
\end{equation}
The Bloch components of the second spin are the expectations of its three Pauli operators, $\langle X\rangle=0$, $b=\langle Y\rangle=1/2$ and $c=\langle Z\rangle=\sqrt3/2$. A stabilizer state of one spin is an eigenstate of $\pm X$, $\pm Y$ or $\pm Z$, with its Bloch vector along a coordinate axis. The Bloch vector of the second spin lies off the axes, so $\ket{\phi_0}$ is not a stabilizer state. Since the bond evolution $U_0(T)$ is Clifford, the evolved state $\ket{\psi(T, \lambda)}=U(T, \lambda)\ket{\phi_0}$ has the same magic as $U_0(T)^\dagger\ket{\psi(T, \lambda)}=U_I(T, \lambda)\ket{\phi_0}$. Write $\langle Q\rangle$ for the expectation of a Pauli string $Q$ in $U_I(T, \lambda)\ket{\phi_0}$ and $\Ptwo(\lambda)$ for its stabilizer purity. At $\lambda=0$ the expectation reduces to $\langle Q\rangle_{\phi_0}=\langle\phi_0|Q|\phi_0\rangle$. Each spin has the other as its only neighbor, with $\epsilon_{12}=+1$. The first line of equation~\eqref{eq:s:conjugatedstar}, applied to $X_1$ and to $X_2$, gives $V_I(u)$ below. With $\int_0^{\pi/4}\cos(2u)\,du=\int_0^{\pi/4}\sin(2u)\,du=1/2$, the integral of $V_I(u)$ from zero to $T$ is $K$. Inserting $U_I=I-\mathrm{i}\lambda K+O(\lambda^2)$ into $\langle\phi_0|U_I^\dagger QU_I|\phi_0\rangle$ and keeping the term linear in $\lambda$ gives the first derivative,
\begin{equation}
	\label{eq:s:twospinK}
	\begin{aligned}
		V_I(u)&=(X_1+X_2)\cos(2u)-(Y_1Z_2+Z_1Y_2)\sin(2u), \qquad
		K=\frac12(X_1+X_2-Y_1Z_2-Z_1Y_2), \\
		\partial_\lambda\langle Q\rangle\big|_{\lambda=0}
		&=\mathrm{i}\langle[K, Q]\rangle_{\phi_0}.
	\end{aligned}
\end{equation}
Only the six Pauli strings in the following table have nonzero expectation in $\ket{\phi_0}$. The derivative of $\langle Q\rangle^4$ is $4\langle Q\rangle^3\partial_\lambda\langle Q\rangle$, so all other strings contribute nothing to the first derivative of the purity. The two strings in each column differ by a factor $Z_1$, and $\langle\phi_0|Z_1=\langle\phi_0|$. In the commutator with $K$, terms that commute with $Z_1$ let this factor move to $\langle\phi_0|$, where it is absorbed. Terms that anticommute with $Z_1$ leave a factor $X_1$ or $Y_1$ with zero expectation. Multiplying by $Z_1$ leaves the expectation and the derivative unchanged.
\begin{equation}
	\label{eq:s:magicalpauliderivatives}
	\begin{array}{c|ccc}
		Q&I, \ Z_1&Y_2, \ Z_1Y_2&Z_2, \ Z_1Z_2\\\hline
		\langle Q\rangle_{\phi_0}&1&b&c\\
		\partial_\lambda\langle Q\rangle|_{\lambda=0}&0&-c&b
	\end{array}
\end{equation}
For example, $[X_2, Y_2]=2\mathrm{i}Z_2$ gives $\mathrm{i}\langle[X_2/2, Y_2]\rangle_{\phi_0}=-\langle Z_2\rangle_{\phi_0}=-c$, while the other terms of $K$ either commute with $Y_2$ or leave a factor $X_1$, $Y_1$ or $X_2$, whose expectation in $\ket{\phi_0}$ vanishes. The two strings in each column contribute equally, and the Pauli sum in equation~\eqref{eq:s:purity_normalization} carries the factor $2^{-2}$,
\begin{equation}
	\label{eq:s:magicallinearcoefficient}
	\begin{aligned}
		\Ptwo(0)&=\frac{2(1+b^4+c^4)}{4}=\frac{13}{16}, \qquad
		\partial_\lambda\Ptwo\big|_{\lambda=0}=\frac{2\cdot4}{4}\left[b^3(-c)+c^3b\right]=2bc(c^2-b^2)=\frac{\sqrt3}{4}, \\
		M_2(T, 0)&=\log_2\frac{16}{13}, \qquad
		\partial_\lambda M_2(T, \lambda)\big|_{\lambda=0}=-\frac{\partial_\lambda\Ptwo|_{\lambda=0}}{\Ptwo(0)\ln2}=-\frac{4\sqrt3}{13\ln2}.
	\end{aligned}
\end{equation}
For a stabilizer initial state, Section~\ref{sec:s:fields} gives $M_2=4p/\ln2+O_N(p^2)$ with $p$ of order $\lambda^2$ or higher, leaving no linear term. The state $\ket{\phi_0}$ already carries magic, and its fractional expectations $b$ and $c$ give the fourth powers a nonzero first derivative. Central differences $[M_2(T, \delta)-M_2(T, -\delta)]/(2\delta)$ of the exact two-spin magic, with several steps $\delta$ combined to cancel the errors of order $\delta^2$ and $\delta^4$, agree with this slope to within $6\times10^{-13}$.

\subsection{A stationary stabilizer state}

For the singlet $\ket{\psi^-}=(\ket{01}-\ket{10})/\sqrt2$, direct action gives
\begin{equation}
	\label{eq:s:stationarysinglet}
	Z_1Z_2\ket{\psi^-}=-\ket{\psi^-}, \qquad
	(X_1+X_2)\ket{\psi^-}=0, \qquad
	e^{-\mathrm{i}\tau[Z_1Z_2+\lambda(X_1+X_2)]}\ket{\psi^-}
	=e^{\mathrm{i}\tau}\ket{\psi^-}.
\end{equation}
The singlet is a stabilizer state, the $+1$ eigenstate of $-X_1X_2$ and of $-Z_1Z_2$. Since the evolution only multiplies it by a phase, its magic vanishes for all fields and times.

\bibliography{refs}